\documentclass[11pt]{article}  
\usepackage[margin=0.85in]{geometry}
\usepackage[american]{babel}

\newenvironment{appendixformat}
{\newgeometry{margin=0.75in}\begingroup\fontsize{10}{12}\selectfont}
{\endgroup\restoregeometry}

\usepackage{mathtools} 

\usepackage{booktabs} 
\usepackage{tikz} 
\usepackage{pgf,tikz}
\usetikzlibrary{arrows,shapes.arrows,shapes.geometric,shapes.multipart,decorations.pathmorphing,positioning}
\usetikzlibrary{arrows.meta,shapes} 

\usepackage{algorithm}
\usepackage{algorithmic}
\usepackage{amsmath}
\usepackage{setspace}
\usepackage{amssymb}
\usepackage{amsthm}
\usepackage{amsfonts}
\usepackage{appendix}
\usepackage{xr}
\usepackage[labelformat=simple]{subcaption}

\usepackage{fontawesome}
\usepackage{dsfont}
\usepackage{xcolor}
\usepackage{array}
\usepackage{makecell}
\usepackage{natbib} 
\usepackage{verbatim}
\usepackage[mathscr]{euscript}

\usepackage{hyperref}
\usepackage{cleveref}
\hypersetup{
    colorlinks=true,
    linkcolor=blue,
    filecolor=magenta,      
    urlcolor=cyan,
    citecolor=violet
    }

\newtheorem{theorem}{Theorem}
\newtheorem{lemma}{Lemma}
\newtheorem{prop}{Proposition}

\crefname{prop}{proposition}{propositions}
\Crefname{prop}{Proposition}{Propositions}

\renewcommand{\arraystretch}{1.5}
\DeclareMathOperator*{\inprob}{\stackrel{P}{\longrightarrow}}

\DeclareMathOperator*{\indist}{\stackrel{d}{\longrightarrow}}

\DeclareMathOperator*{\bounded}{O_P}
\DeclareMathOperator*{\fasterthan}{o_P}
\DeclareMathOperator*{\fasterthandet}{o}

\newcommand\ci{\perp\!\!\!\perp}

\newcommand{\bs}[1]{\boldsymbol{#1}}
\newcommand{\s}[1]{\mathcal{#1}}
\renewcommand{\d}[1]{\mathbb{#1}}

\newcommand{\n}[1]{\mathrm{#1}}

\title{Robust and Adaptive Causal Inference Under Model Uncertainty}
\author{
\begin{tabular}{@{}p{0.475\textwidth}@{\hspace{0.02\textwidth}}p{0.475\textwidth}@{}}
\centering
Junhui Yang \\
Department of Mathematics, Statistics,\\ and Data Science \\
Loyola Marymount University \\
junhui.yang@lmu.edu
&
\centering
He Bai \\
Department of Mathematics and Statistics \\
University of Massachusetts Amherst \\
hbai@umass.edu
\tabularnewline[1.5em]
\centering
Rohit Bhattacharya \\
Department of Computer Science \\
Williams College \\
rb17@williams.edu
&
\centering
Ted Westling \\
Department of Mathematics and Statistics \\
University of Massachusetts Amherst \\
twestling@umass.edu
\end{tabular}%
}

\begin{document}
\maketitle
\begin{abstract}
In observational studies, analysts can often pose multiple plausible causal models for a single dataset. However, each model may rely on untestable assumptions, and it is often unknown which, if any, are correctly specified. Since inference based on a single model can be fragile, we develop inference procedures that combine evidence across multiple candidate causal models to achieve \emph{causal robustness}: the procedures are pointwise asymptotically valid provided that at least one of $K \geq 2$ candidate models is correct. For each of the models, our method relies on access to an identifying functional that equals the true causal effect of interest if the model is valid and an asymptotically linear estimator of the identifying functional. We first propose a family of sum--product statistics that yield pointwise asymptotically exact tests when exactly $J$ functionals are zero under the null, where $J$ is fixed and known. We then propose an adaptive test that estimates $J$ from the data and uses the corresponding statistic for testing. We provide conditions under which the adaptive test has asymptotically valid type I error control under fixed nulls, has power approaching one under fixed alternatives, and attains local power under $n^{-1/2}$ alternatives. We further show that inverting the adaptive test yields confidence sets that incorporate both statistical uncertainty and uncertainty about which candidate model(s) are correct.  We illustrate our methods using simulation studies and an analysis of the National Job Training Partnership Act Study.
\end{abstract}

\doublespacing

\section{Introduction}

\subsection{Motivation and literature review}

Drawing causal conclusions from data requires specifying a causal model. 
When the data come from an observational study, meaning that the treatment or exposure of interest was not assigned using a known process, the causal model typically contains assumptions that are not testable using the observed data alone. 
Classic examples include the conditional ignorability assumption in backdoor models and the exclusion restrictions in instrumental variable (IV) and front-door models \citep{angrist1996identification, pearl1995causal}.
As a result, drawing causal conclusions from observational data is inherently fragile. 
In many applications, several causal models are plausible based on the same observed data. Uncertainty about which of these models are valid motivates combining information across them to strengthen the reliability of causal conclusions, which is sometimes called \emph{causal triangulation} \citep{thurmond2001point, farmer2006developing, heesen2019vindicating, bhattacharya2026robust}.  

There are several existing lines of work related to causal triangulation. One strand considers causal inference when the  candidate causal models are of the same type, i.e., they all use similar identification strategies. For example, \textit{Intervention Do-calculus when the DAG is Absent} (IDA) and related methods estimate average treatment effects based on multiple candidate backdoor adjustment sets \citep{maathuis2009estimating, malinsky2017estimating, ghosh2025covariates}. Methods such as sisVIVE, modeIV, and MR-SPI address causal inference in the presence of multiple candidate instruments \citep{kang2016instrumental, hartford2021valid, yao2024deciphering}. These methods rely either on a \emph{majority condition} that more than half of the candidate instruments are valid or a \emph{plurality condition} that the valid instruments outnumber any group of invalid instruments with a common incorrect effect. These conditions do not require knowing which instruments are valid, but typically require more than one valid instrument.

Another line of work focuses on testing a causal null hypothesis in the presence of multiple plausible causal models, which need not be of the same type. Evidence factors methodology uses matching to test a causal null hypothesis in a manner that is valid if at least one candidate causal model is correct, without knowing which of the models is correct \citep{rosenbaum2010evidence, rosenbaum2011approximate, karmakar2019integrating, rosenbaum2021replication}. This methodology relies on models with non-overlapping sources of bias, and its validity is established by demonstrating that the distribution of the $p$-values from each factor dominates the uniform distribution under the null. These conditions can restrict applicability when candidate models share sources of bias or when the required joint distributional property is difficult to establish. 
\citet{yang2023statistical} addressed these limitations by developing a test based on asymptotically linear estimators. As with evidence factors, the test is pointwise asymptotically valid if at least one causal model of arbitrary type is valid (and additional statistical conditions hold), but does not require non-overlapping sources of bias or joint stochastic dominance of $p$-values. However, the test has low power when multiple functionals are close to zero, which in particular occurs when the true causal effect is small and more than one candidate model is correct.

\subsection{Contribution and organization of the article}

In this paper, we develop a test that retains the robustness of the test of \citet{yang2023statistical} without the restrictions of evidence factors methods, while greatly improving power to detect small causal effects.
The main advantages of our test are as follows:

\begin{itemize}
 \item[(i)] \textbf{Causal robustness.} Our test is asymptotically exact under fixed nulls if at least one of the prespecified causal models is correct.

 \item[(ii)] \textbf{Power gains with multiple valid models.} Our test has non-trivial power to detect alternatives approaching the null at the rate $n^{-1/2}$.

\item[(iii)] 
\textbf{Generality across classes of causal models.} The test can be applied to any finite prespecified collection of identifying functionals for a common causal effect, but does not place any limitations on the choice of functionals beyond that. The collection may include, for example, qualitatively distinct identifying functionals, such as the ones from backdoor, front-door, and instrumental variable models, or ones that are qualitatively similar, such as those from multiple candidate backdoor adjustment sets or multiple candidate instrumental variables.
 
 \item[(iv)] \textbf{Weaker assumptions for combining analyses.} The test requires at least one correct candidate causal model, without a majority or plurality requirement. It permits a common source of bias to invalidate several models and does not require joint stochastic dominance of their $p$-values. Pointwise asymptotic validity instead follows from asymptotic linearity of the estimators.

\end{itemize}

The remainder of the paper is organized as follows. Section~\ref{sec:setup} introduces notation and the problem setup. Section~\ref{sec:fixed_J} develops a family of fixed-$J$ tests that are pointwise asymptotically valid whenever exactly $J$ out of $K$ identified functionals are zero under the null, establishes their asymptotic properties, and constructs corresponding confidence sets. Section~\ref{sec:adaptive_test} introduces the adaptive test based on estimating the number of zero functionals, establishes its asymptotic properties, and extends the confidence set construction. Section~\ref{sec:simulations} illustrates the method using qualitatively distinct causal models, including backdoor, front-door, and IV models, as well as multiple-IV settings.  Section~\ref{sec:applications} presents empirical studies, and Section~\ref{sec:conclusion} concludes with future directions.

\section{Notation and problem setup}\label{sec:setup}

\subsection{Statistical and causal setting}

We suppose that the observed data consist of observations $O_1, \dotsc, O_n$, where each $O_i$ takes values in a sample space $\s{O}$. We assume that the data are drawn IID from an unknown distribution $P$ belonging to a statistical model $\s{M}$. We let $O$ denote a generic observation  drawn from $P$ and $\d{P}_n$ denote the empirical distribution of $O_1, \dotsc, O_n$. For any function $f : \s{O} \to \d{R}$, we let $\d{P}_nf := \frac{1}{n}\sum_{i=1}^n f(O_i)$, and if $f$ is $P$-integrable we let $Pf := \int f \, dP$. We use $\bounded$ to denote boundedness in $P$-probability, $\fasterthan$ and $\inprob$ to denote convergence in $P$-probability, and $\indist$ to denote convergence in distribution under $P$.

We consider a \emph{causal parameter} $\theta^c \in \d{R}$ to be the primary object of scientific interest. Our focus in this article is on testing the causal null hypothesis $H_0: \theta^c = 0$ versus $H_A: \theta^c \neq 0$. We also develop a procedure for constructing confidence sets for $\theta^c$. In what follows, we provide a minimal overview of concepts related to causal identification that are necessary for understanding our work. A technical treatment of these concepts is provided in the Supplementary Material.

A causal parameter $\theta^c$ is defined as a functional of a \emph{causal} data-generating distribution rather than the distribution of the observed data.  Since $\theta^c$ is not generally a functional of $P$, additional assumptions are needed to connect it to the observed-data distribution before statistical inference can proceed. This process is called \emph{identification} of the causal parameter. The premise of this article is that in many cases, there are multiple plausible identification strategies. We suppose that there are $K \geq 2$ candidate identification strategies. For each $k \in \{1, \dotsc, K\}$, we let $\s{M}_k^c$ be a causal model encoding causal assumptions often including independences, invariances, inequalities, and homogeneities. For each $k$, we then assume there exists an identifying functional $\psi_{k} : \s{M} \to \d{R}$ such that if the conditions of $\s{M}_k^c$ hold, then $\psi_k(P) = \theta^c$. Hence, if the causal assumptions of $\s{M}_k^c$ hold, then the observed data $O_1, \dotsc, O_n$, which are drawn IID from $P$, can be used to draw inference on $\theta^c$ via the observed-data parameter $\psi_{k,P} := \psi_k(P)$.

If the conditions of causal model $k$ hold so that $\psi_{k,P} = \theta^c$, then  $\psi_{k,P}=0$ if and only if $H_0$ is true. However, if the conditions of causal model $k$ do not hold, then $\psi_{k,P}$ may not equal $\theta^c$, so it may be that $\psi_{k,P} \neq 0$ under $H_0$ or $\psi_{k,P} = 0$ under $H_A$. It is therefore useful to define $\s{Z}_P = \{k : \psi_{k,P}= 0\}$ as the indices of the zero functionals and 
\begin{equation}
    J_P := \sum_{k=1}^K \mathbf{1}\left( \psi_{k,P} = 0\right) = |\s{Z}_P|
\end{equation}
as the number of identifying functionals that equal zero under the observed-data distribution $P$. We emphasize that $J_P$ is defined purely in terms of the identifying functionals, regardless of whether the corresponding causal models are correct.

As discussed in the introduction, our goal is to develop inference procedures for $\theta^c$ that are robust to reliance on any single causal model $\s{M}_k^c$ while maintaining power to detect small effects. In particular, we aim to provide pointwise asymptotically valid inference for $\theta^c$ whenever the conditions of at least one model $\s{M}_k^c$ hold, and to gain power when the conditions of multiple models hold, without requiring any knowledge of which models are correct. The methods and theory that follow impose varying assumptions on $J_P$; these assumptions are stated explicitly in each case.

\subsection{Asymptotically linear estimators}

We assume that for each $\psi_{k,P}$, we have access to an estimator $\psi_{k,n}$ that is asymptotically linear under statistical conditions $\s{D}_k$, meaning that if the conditions in $\s{D}_k$ hold, then
\begin{equation}
    \psi_{k,n} - \psi_{k,P} = \mathbb{P}_n \phi_{k,P} + o_P(n^{-1/2}).\label{eq:asy_lin}
\end{equation}
Here, $\phi_{k,P}$ is the influence function of $\psi_{k,n}$, which is assumed to satisfy $P\phi_{k,P} = 0$ and $P(\phi_{k,P}^2) \in (0,\infty)$. Such an estimator is usually constructed using efficiency theory for the functional $\psi_{k,P}$ \citep{bickel1993efficient, tsiatis2006semiparametric} and one of several general-purpose estimation techniques such as the one-step construction \citep{van2000asymptotic}, targeted minimum loss-based estimation \citep{van2011targeted}, estimating equations \citep{newey1994large}, or double/debiased machine learning \citep{chernozhukov2018double}. The statistical conditions $\mathcal{D}_k$ depend on the functional $\psi_{k,P}$, statistical model, and estimator, and typically include convergence rates and complexity constraints for nuisance estimators, regularity conditions on $P$, and semiparametric or parametric modeling assumptions \citep{kennedy2016semiparametric}. Here, we are agnostic to the specific technique used to construct each $\psi_{k,n}$ as long as~\eqref{eq:asy_lin} holds. In addition, we do not require that $\phi_{k,P}$ is a gradient of the functional $P \mapsto \psi_{k,P}$. We also note that the requirement that $P(\phi_{k,P}^2) \in (0, \infty)$ excludes estimators whose influence functions are zero under the null \citep{luedtke2019omnibus, westling2022nonparametric}.

If~\eqref{eq:asy_lin} holds, then $n^{1/2}\left[\psi_{k,n} - \psi_{k,P}\right] \indist N(0, \sigma_{k,P}^2)$, where $\sigma_{k,P}^2 := P(\phi_{k,P}^2)$. We define $\bs{\psi}_P := (\psi_{1,P}, \dotsc, \psi_{K,P})'$,  $\bs{\psi}_n := (\psi_{1,n}, \dotsc, \psi_{K,n})'$, and  $\bs{\phi}_P := (\phi_{1,P}, \dotsc, \phi_{K,P})'$. If~\eqref{eq:asy_lin} holds for each $k \in \{1, \dotsc, K\}$, then $\bs{\psi}_n - \bs{\psi}_P = \mathbb{P}_n \bs{\phi}_P + o_P(n^{-1/2})$, and by the multivariate central limit theorem, $n^{1/2}\left[\bs{\psi}_n - \bs{\psi}_P\right] \indist N_K(\bs{0}, \bs{\Sigma}_P)$ for $\bs{\Sigma}_P = P(\bs{\phi}_P \bs{\phi}_P')$. We let $\bs D_P:=\mathrm{diag}(\sigma_{1,P},\dotsc,\sigma_{K,P})$ and $\bs\Omega_P:=\bs D_P^{-1}\bs\Sigma_P\bs D_P^{-1}$ be the correlation matrix corresponding to $\bs\Sigma_P$.

We assume that we have access to an estimator $\bs\Sigma_n$ of $\bs\Sigma_P$. 
For example,  the influence function-based covariance estimator is given by $\Sigma_{n,jk} := \d{P}_n(  \phi_{j,n} \phi_{k,n})$ for each $j,k \in \{1,\dotsc, K\}$ for some influence function estimators $\phi_{1,n}, \dotsc, \phi_{K,n}$. Here, we are again agnostic to the specific form of $\bs\Sigma_n$, though in many of our results we will require that $\bs\Sigma_n \inprob \bs\Sigma_P$.  Consistency of the influence function-based covariance estimator holds under consistency of $\phi_{k,n}$ and a Glivenko-Cantelli assumption (see, e.g., Proposition~3.2 of \citealp{tang2024consistency}).

\section{Inference with fixed $J$}\label{sec:fixed_J}
\subsection{Fixed-$J$ hypothesis tests}\label{subsec:fixed_J_test}
We recall our causal null hypothesis of interest $H_0: \theta^c = 0$, and that $J_P$ is the number of $\psi_{k,P}$ equal to zero. \citet{yang2023statistical} constructed a test of $H_0$ that has pointwise asymptotically valid type I error rate as long as $J_P \geq 1$ under $H_0$. This happens in particular when at least one causal model is correct. The basic idea in \citet{yang2023statistical} was that if $H_0$ is true and at least one model is correct, then $\prod_{k=1}^K \psi_{k,P} = 0$, and to then define a test statistic based on $\prod_{k=1}^K \psi_{k,n}$. The resulting hypothesis test has pointwise asymptotically valid type I error rate if at least one causal model is correctly specified and~\eqref{eq:asy_lin} holds for each $k$. However, when more than one model is correct, the test proposed in \citet{yang2023statistical} is conservative under $H_0$. \citet{yang2023statistical} showed in numerical studies that this can result in low power under alternatives when more than one causal model is correct. An incorrectly specified model may also yield a zero
functional, even under an alternative; we discuss the
implications of this possibility below.

In this section, we extend the methods of \citet{yang2023statistical} to develop a test of $H_0$ that has pointwise asymptotically valid type I error rate when more than one functional is zero under $H_0$, which happens when more than one of the causal models is correct. Define $\bs\theta_P:=(\theta_{1,P},\dotsc,\theta_{K,P})'$ where $\theta_{k,P}:=\psi_{k,P}/\sigma_{k,P}$. For any $J \in \{1, \dotsc, K\}$, we define  $h^{(J)} : \d{R}^K \to [0,\infty)$ as
\begin{equation}
h^{(J)}(\bs x):=\sum_{S\in\mathcal C_{J}} \prod_{k\in S} x_k^2,
\end{equation} 
where $\mathcal{C}_J$ is the set of subsets of $\{1, \dotsc, K\}$ of size $K - J + 1$. We then define
\begin{equation}
\psi_P^{(J)} := h^{(J)}(\bs\theta_P) = 
\sum_{S \in \mathcal{C}_J}
   \prod_{k \in S} \left[\frac{\psi_{k,P}}{\sigma_{k,P}}\right]^2.
\end{equation}
The key property of $\psi_P^{(J)}$ is that if $J_P \geq J$, then each subset of $\{\psi_{1,P}, \dotsc, \psi_{K,P}\}$ of size $K-J+1$ must contain at least one element with $\psi_{k,P}=0$, so that $\psi_P^{(J)} = 0$. Therefore, if at least $J$ of the causal models are correct, then $\psi_P^{(J)}=0$ under $H_0$. Hence, $\psi_P^{(J)}$ is a generalization of the product functional $\prod_{k=1}^K \psi_{k,P}$, which is zero whenever $J_P \geq 1$. We note that $\psi_P^{(J)}$ standardizes each functional by the limiting standard deviation $\sigma_{k,P} \in (0,\infty)$ and squares the products, which is different from the unstandardized and unsquared product considered in \citet{yang2023statistical}.  We standardize $\psi_{k,P}$ by $\sigma_{k,P}$ to put the terms in each product on a common scale, since there is no guarantee that the functionals are of comparable magnitudes. We further square each standardized term to ensure that each term in the sum is nonnegative, which avoids sign cancellations across summands when $J>1$.

We define $\bs\theta_n:=(\theta_{1,n},\dotsc,\theta_{K,n})'$ where $\theta_{k,n}:=\psi_{k,n}/\sigma_{k,n}$ and $\sigma_{k,n}^2 := \bs\Sigma_{n,kk}$. We then define 
\begin{equation}
T_n^{(J)}
:= nh^{(J)}(\bs\theta_n) = n\sum_{S\in\mathcal C_J}
\prod_{k\in S}\left[ \frac{\psi_{k,n}}{\sigma_{k,n}}\right]^2
\end{equation}
as the fixed-$J$ test statistic. We will use the asymptotic distribution of $T_{n}^{(J)}$ when $J = J_P$ to estimate a critical value. To derive the asymptotic distribution, we first present a result summarizing important properties of $h^{(J)}$ and its first two derivatives.
\begin{lemma}
\label{lem:gradient_Hessian_properties}
Let $\bs\theta \in \d{R}^K$, and define $\s{Z}_{\bs\theta} := \{ k : \theta_k = 0\}$, $\s{Z}_{\bs\theta}^c :=\{ k : \theta_k \neq 0\}$, and $J_{\bs\theta} := |\s{Z}_{\bs\theta}|$. If $J>J_{\bs\theta}$, then $h^{(J)}(\bs\theta)>0$. If $J\leq J_{\bs\theta}$, then $h^{(J)}(\bs\theta)=0$ and $\nabla h^{(J)}(\bs\theta)=\bs 0$. If $J<J_{\bs\theta}$, then $\nabla^2h^{(J)}(\bs\theta) =\bs 0$. If $J=J_{\bs\theta}$, then $\nabla^2h^{(J)}(\bs\theta) = 2 \left[\prod_{j\in \mathcal Z_{\bs\theta}^c}\theta_{j}^2\right] \n{diag}(\bs\gamma)$ for $\gamma_k = \mathbf{1}(\theta_k = 0)$.

\end{lemma}
By this result, if $J = J_P$, then the gradient of $h^{(J)}$ is zero at $\bs\theta_P$, i.e., $\nabla h^{(J)}(\bs\theta_P) = 0$, but the Hessian matrix $\bs H^{(J)}(\bs\theta_P) = \nabla^2 h^{(J)}(\bs\theta_P)$ is non-zero. Hence, a second-order delta method can be used to establish the asymptotic distribution of $T_{n}^{(J)}$. Specifically, under regularity conditions, we will have
\begin{equation}\label{def:null_distribution}
T_n^{(J)} = nh^{(J)}(\bs\theta_n) \indist
\frac{1}{2} \sum_{k = 1}^{K} \lambda_{k,P}^{(J)}\chi_{1,k}^2,
\end{equation}
where  $\chi_{1,1}^2,\dotsc,\chi_{1,K}^2$ are independent $\chi_1^2$ variables, and
$\lambda_{1,P}^{(J)},\dotsc,\lambda_{K,P}^{(J)}$ are the eigenvalues of $\bs{A}_P^{(J)} := \bs\Omega_{P}^{1/2} \bs{H}^{(J)}(\bs\theta_P) \bs\Omega_P^{1/2}$.

Let $c_{J,P,1-\alpha}$ denote the $(1-\alpha)$ quantile of $\frac{1}{2} \sum_{k = 1}^{K} \lambda_{k,P}^{(J)}\chi_{1,k}^2$. Because this distribution depends on the unknown eigenvalues, the corresponding critical value is not available in practice. We construct a plug-in estimate of the critical value. We let $\bs D_n:=\mathrm{diag}(\sigma_{1,n},\dotsc,\sigma_{K,n})$, and $\bs\Omega_n:=\bs D_n^{-1}\bs\Sigma_n\bs D_n^{-1}$. We then evaluate the Hessian at the estimated standardized functionals, $\bs H^{(J)}(\bs\theta_n):=\nabla^2 h^{(J)}(\bs\theta_n)$, construct $\bs A_n^{(J)}:=\bs\Omega_n^{1/2}\bs H^{(J)}(\bs\theta_n)\bs\Omega_n^{1/2}$,
and let $\lambda_{1,n}^{(J)},\dotsc,\lambda_{K,n}^{(J)}$ denote the eigenvalues of $\bs A_n^{(J)}$. We then define the plug-in critical value $c_{J,n,1-\alpha}$ as the $(1-\alpha)$ quantile of $\frac{1}{2}\sum_{k=1}^K \lambda_{k,n}^{(J)}\chi_{1,k}^2$. This quantile can be approximated arbitrarily well in a computationally efficient manner using Davies' algorithm \citep{davies1980distribution}, which is implemented in \texttt{R} in the package \texttt{CompQuadForm} \citep{CompQuadForm}. The general formula for the Hessian $\bs{H}^{(J)}(\bs\theta)$ (i.e., not just when $J = J_P$) is provided in the proof of Lemma~\ref{lem:gradient_Hessian_properties}. The next result shows that this plug-in critical value is consistent for the true critical value as long as $\bs\psi_n$ and $\bs\Sigma_n$ are consistent.
\begin{lemma}[Consistency of the plug-in critical value]
\label{lem:critical_value_consistency}
Suppose $\bs\psi_n\inprob \bs\psi_P$ and $\bs\Sigma_n\inprob \bs\Sigma_P$. Then, for each fixed
$q\in(0,1)$, $c_{J,n,q}\inprob c_{J,P,q}$.
\end{lemma}

We can now formally define our fixed-$J$ asymptotic test: we reject $H_0 : \theta^c = 0$ at level $\alpha \in (0, 1)$ if $T_n^{(J)}>c_{J,n,1-\alpha}$. We refer to this as the \emph{fixed-$J$ test} because it requires specification of the number $J$ of zero functionals under the null.

In some situations, an alternative Hessian estimator yields better finite-sample properties. When $J_P = J$, $J$ elements of $\bs\theta_P$ equal zero. However, all elements of $\bs\theta_n$ are generally
nonzero due to sampling variability. Evaluating the Hessian at these estimates can introduce terms that are absent  under the true null configuration and thereby distort the estimated critical value. Shrinking some elements of $\bs\theta_n$ to zero can mitigate this issue. Let $\mathcal I_{n,J}$ denote the indices of the
$J$ elements of $\bs\theta_n$ that are smallest in absolute value (with ties broken randomly), and define
$\widetilde\theta_{k,n}^{(J)} :=\theta_{k,n}\mathbf{1}\{k\notin\mathcal I_{n,J}\}$ as a shrinkage estimator that sets the $J$ smallest elements of $\bs\theta_{n}$ to zero. An alternative Hessian estimator is then given by $\widetilde{\bs H}_n^{(J)} :=\bs H^{(J)}(\widetilde{\bs\theta}_n^{(J)})$. This Hessian estimator can be used in place of $\bs{H}^{(J)}(\bs\theta_n)$ in $\bs{A}_n^{(J)}$ when estimating the critical value $c_{J,P,1-\alpha}$.

\subsection{Asymptotic properties of the fixed-$J$ tests}\label{subsec:asymp_size_power}

We now study the asymptotic behavior of the fixed-$J$ tests. We begin by characterizing the behavior under $H_0$.
\begin{theorem}[Asymptotic size of the fixed-$J$ test under fixed nulls]\label{thm:fixed_test_size}
Suppose that~\eqref{eq:asy_lin} holds for each $k$ and $\bs\Sigma_n \inprob \bs\Sigma_P$.
If $J = J_P$, then $\lim_{n\to\infty} P \left(T_n^{(J)} > c_{J,n,1-\alpha}\right) = \alpha$. 
\end{theorem}

Theorem~\ref{thm:fixed_test_size} shows that the fixed-$J$ test is pointwise asymptotically exact for fixed null distributions when $J = J_P$, i.e., when the number of zero functionals is correctly specified. This is a result of the non-degenerate chi-squared mixture limit distribution $\frac{1}{2}\sum_{k=1}^K \lambda_{k,P}^{(J)}\chi_{1,k}^2$ of the test statistic $T_n^{(J)}$ and the consistent plug-in critical value estimator $c_{J,n,1-\alpha}$ as established by Lemma~\ref{lem:critical_value_consistency}. Under $H_0$, each correctly specified causal model yields a zero functional, so having at least $J$ correctly specified models implies $J_P\ge J$. Incorrectly specified models may also yield zero functionals. 
Hence, Theorem~\ref{thm:fixed_test_size} shows that if exactly $J$ identifying functionals are zero
under $H_0$, the estimators are asymptotically linear, and the covariance estimator is consistent, then the fixed-$J$ test has asymptotic size $\alpha$ under each fixed $H_0$.

We note that Theorem~\ref{thm:fixed_test_size} does not require that $\bs\Sigma_P$ is positive definite: the fixed-$J = J_P$ test is still pointwise asymptotically exact even if two or more of the influence functions are linearly dependent. The limit distribution of $T_n^{(J)}$ when $J = J_P$ is a weighted chi-square distribution of the form $\frac{1}{2}\sum_{k=1}^K \lambda_{k,P}^{(J)}\chi_{1,k}^2$. When $\bs\Sigma_P$ is singular, some of the weights $\lambda_{k,P}^{(J)}$ may be zero, but at least one is positive as long as $J = J_P$ and $\sigma_{k,P} \in (0, \infty)$ for all $k$. In addition, the critical value estimator $c_{J,n,1-\alpha}$ is consistent when $\bs\Sigma_P$ is singular. This may be useful because it can be difficult to anticipate when the asymptotic covariance may be singular.

If $\mathcal{M}_k^c$ is a correct causal model, then $\psi_{k,P} \neq 0$ if and only if $\theta^c \neq 0$. However, if $\mathcal{M}_k^c$ is invalid, then $\psi_{k,P}$ does not necessarily have any correspondence with $\theta^c$, and hence $\psi_{k,P}$ may equal $0$ even if $\theta^c \neq 0$. Hence, it is possible that $J_P > 0$ under $H_A$. In this case, Theorem~\ref{thm:fixed_test_size} shows that fixed-$J = J_P$ tests have trivial asymptotic power. It is unclear that anything can be done about this possibility within our framework without additional information about which causal model(s) are correct.  The \emph{faithfulness} assumption in the graphical models literature states that (conditional) independence between variables under $P$ can always be attributed to the structure of the causal graph \citep{spirtes2000causation}. In some cases, if faithfulness holds, then $\theta^c \neq 0$ implies $\psi_{k,P} \neq 0$, even when $\s{M}_k^c$ is false. 

When $1\leq J<J_P$, both $n^{J_P-J}T_n^{(J)}$ and $n^{J_P-J}c_{J,n,1-\alpha}$ converge in distribution to non-degenerate limits that are functions of a common multivariate normal random variable. It is possible to show in this case that the type I error rate $P\left(T_n^{(J)} > c_{J,n,1-\alpha}\right) = P\left(n^{J_P-J} T_n^{(J)} > n^{J_P-J}c_{J,n,1-\alpha}\right)$ converges to a constant less than $\alpha$ for a range of $\alpha$ near zero. Therefore,  fixed-$J$ tests with $J$ less than the true number of zero functionals can be asymptotically conservative under the null. While conservativeness is not a problem under the null, it has implications for power under local alternatives, as we discuss more below.

The next result provides conditions under which the power of the fixed-$J$ test goes to one under fixed alternatives.

\begin{theorem}[Asymptotic power of the fixed-$J$ test under fixed alternatives]\label{thm:fixed_test_power}
If $J_P < J$, 
$\psi_{k,n}\inprob \psi_{k,P}$ and $\sigma_{k,n} \inprob \sigma_{k,P}\in(0,\infty)$ for each $k$, and $c_{J,n, 1-\alpha} = \bounded(1)$, then $\lim_{n\to\infty} P \left(T^{(J)}_{n}  >c_{J,n, 1-\alpha}\right) = 1$.
 \end{theorem}

Theorem~\ref{thm:fixed_test_power} shows that the rejection rate of a fixed-$J$ test with $J$ larger than the true number of zero functionals $J_P$ converges to 1. This result has two important implications. First, when $H_0$ is true, so that $J_P > 0$, then Theorem~\ref{thm:fixed_test_power} shows that fixed-$J$ tests with $J>J_P$ have asymptotically invalid size---in fact, the type I error rate converges to one. In particular, this demonstrates the danger of over-shooting the number of correct causal models in testing the causal null hypothesis. We address this issue in the next section by introducing an adaptive test that consistently estimates the number of zero functionals.
Second, under $H_A$, all fixed-$J$ tests have power converging to one at any fixed alternative where $J_P=0$, i.e., all functionals $\psi_{1,P}, \dotsc, \psi_{K,P}$ are nonzero. 

We also note that the conditions of Theorem~\ref{thm:fixed_test_power} are weaker than those of Theorem~\ref{thm:fixed_test_size}. In particular, Theorem~\ref{thm:fixed_test_power} only requires that the estimators $\psi_{k,n}$ are consistent rather than asymptotically linear. Consistency often holds under much weaker statistical conditions than asymptotic linearity. For example, estimators based on semiparametric efficiency theory can be consistent under ``double robust" conditions requiring that at least one nuisance estimator is consistent, while asymptotic linearity may require that all nuisance estimators are consistent and have fast enough rates of convergence.

We next study the local power of the fixed-$J$ tests in order to determine whether the fixed-$J$ tests have non-trivial power for small effect sizes. We consider a null distribution $P$ with $J_P \geq 1$ of $\psi_{1,P}, \dotsc, \psi_{K,P}$ equal to zero. We let $\s{Z} = \{k : \psi_{k,P}= 0\}$ be the indices of the zero functionals and $\bs\Sigma_{\s{Z},P}$ denote the $J_P \times J_P$ submatrix of $\bs\Sigma_P$ corresponding to rows and columns with indices in $\s{Z}$. For the purposes of this result, we assume that for each sample size $n$, the observed data $O_{n1}, \dotsc, O_{nn}$ are drawn IID from $P_n$, where $\{P_n : n \geq 1\} \subset \s{M}$ is a sequence of local alternatives converging to $P$. We assume this is a differentiable in quadratic mean sequence with measurable score function $h$, meaning that
\begin{equation}
\lim_{n\to \infty} \int \left\{ n^{1/2}\left[ \left(dP_n / d\omega_n\right)^{1/2} - \left(dP / d\omega_n \right)^{1/2} \right] - \tfrac{1}{2} h \left(dP / d\omega_n\right)^{1/2} \right\}^2  \, d\omega_n = 0,\label{eq:dqm}
\end{equation}
where $\omega_n$ is any measure dominating both $P_n$ and $P$. The score function $h$ then necessarily satisfies $P h = 0$ and $P h^2 < \infty$ (see, e.g., Lemma~3.11.11 of \citealp{van2023weak}). We define $\delta_k := P( \phi_{k,P} h) / \sigma_{k,P}$ and $\bs\delta = (\delta_1, \dotsc, \delta_K)$. 
If $\psi_k : \s{M} \to \d{R}$ is differentiable along the path $\{P_n : n \geq 1\}$ with gradient $\phi_{k,P}$, then  $\psi_{k,P_n}/\sigma_{k,P} = \theta_{k,P} + n^{-1/2} \delta_k + o(n^{-1/2})$. 
Thus, for coordinates $k\in\mathcal Z$ for which $\psi_{k,P} = 0$, $n^{1/2} \psi_{k,P_n}/\sigma_{k,P} = \delta_k + o(1)$, so $\delta_k$ measures the local signal strength for the $k$th standardized functional. 

\begin{theorem}[Local power of fixed-$J=J_P$ test]\label{thm:fixed_local_power}
Suppose $J = J_P \geq 1$, $P_n$ is a sequence of local alternatives satisfying~\eqref{eq:dqm} with at least one $\delta_k \neq 0$ for $k\in \mathcal{Z}$,~\eqref{eq:asy_lin} holds for each $k$,  and $\bs\Sigma_n \inprob \bs\Sigma_P$, where $\bs\Sigma_{\s{Z}, P}$ is positive-definite. Then $\lim_{n\to\infty} P_{n}\left(T_{n}^{(J)} > c_{J, n, 1-\alpha}\right) > \alpha$.
\end{theorem}

Theorem~\ref{thm:fixed_local_power} shows that the fixed-$J=J_P$ test has non-trivial asymptotic power when the signal approaches zero at the $n^{-1/2}$-rate. The precise value of the local asymptotic power established in the proof of Theorem~\ref{thm:fixed_local_power} is 
\begin{equation}P\left(  \frac{1}{2} \sum_{k=1}^{J_P} \lambda_{k,P}^{(J_P)} \chi_{1,k}^2\left(\kappa_{k,P}^{(J_P)} \right) > c_{J_P, P, 1-\alpha}\right),
\label{eq:local_power}
\end{equation}
where $\chi_{1,k}^2\left(\kappa_{k,P}^{(J_P)} \right)$ are independent non-central chi-squared distributions with one degree of freedom and non-centrality parameter $\kappa_{k,P}^{(J_P)}  := 2\tau_P d_k^2 / \lambda_{k,P}^{(J_P)}$, where $\tau_P := \prod_{k \in \s{Z}^c} \theta_{k,P}^2$ and $\bs d = \bs P_{\s{Z}}' \bs \delta_{\s{Z}}$ for $\bs P_{\s{Z}}$ the eigenvectors of $\bs\Omega_{P,\mathcal Z\mathcal Z}$. The local asymptotic power is increasing in $|d_k|$ when the other components of $\bs d$ are held fixed.
We note that the random variable on the left hand side of the probability in~\eqref{eq:local_power} is equal in distribution to $\tau_P\|\bs Z_\mathcal Z+\bs\delta_{\mathcal Z}\|^2$ and $c_{J_P, P, 1-\alpha}$ is equal to the $(1-\alpha)$ quantile of $\tau_P\|\bs Z_\mathcal Z\|^2$, where $\bs Z_\mathcal Z\sim N(\bs 0,\bs\Omega_{P,\mathcal Z \mathcal Z})$. Hence, an alternative representation of~\eqref{eq:local_power} is
\(
    P\left( \|\bs Z_\mathcal Z+\bs\delta_{\mathcal Z}\|^2 > \bar{c}_{J_P, P, 1-\alpha}\right)
    \) 
for $\bar{c}_{J_P, P, 1-\alpha}$ the $(1-\alpha)$ quantile of $\|\bs Z_\mathcal Z\|^2$. This representation makes it clear that the local asymptotic power does not depend on the values of $\psi_{k,P}$ for $k \notin \s{Z}$ or $\sigma_{jk,P}$ for $j$ or $k \notin \s{Z}$.  We  emphasize that $\delta_k$ measures the local signal strength for the $k$th \emph{standardized} functional $\psi_{k,P_n}/\sigma_{k,P}$. If the asymptotic standard deviation $\sigma_{k,P}$ of the estimator $\psi_{k,n}$ is very large, e.g., greater than $n^{1/2}$, large signals $\psi_{k,P_n}$ may be required to achieve reasonable power. Weak instrumental variables in particular tend to have large variance.

Fixed-$J$ tests for $1\leq J < J_P$ can have local asymptotic power less than $\alpha$ for some values of $\alpha$ and small enough signals $\delta$. This is a result of the conservative nature of these tests under the null, i.e.\ $\delta = 0$, and continuity as $\delta$ increases away from zero. Hence, when $J < J_P$, the fixed-$J$ tests need not have nontrivial asymptotic power against alternatives approaching the null at the rate $n^{-1/2}$. This can result in poor finite-sample power for small effect sizes. We will see this phenomenon clearly illustrated in numerical studies.

Finally, we compare the local asymptotic power of the fixed-$J=J_P$ test to that of a single, correctly-specified causal model. The main purpose of considering multiple causal models is to improve robustness. A natural question is whether this improved robustness always comes at the cost of power compared to the idealized procedure where an oracle chooses a correct causal model and bases inference only on that model. We can address this question by comparing the local asymptotic power of our test with $K >1$ causal models and $J=J_P$ to the oracle test with $K = J = J_P = 1$. We first note that if $J = J_P = 1$, so that there is exactly one zero functional, then the local asymptotic power of the fixed-$J = 1$ test does not depend on $K$. Hence, a fixed-$J = 1$ test with $K > 1$ and $J_P = 1$ has the same local asymptotic power as the $K =1 $ oracle test. Proposition~\ref{prop:compare_local_power} in Supplementary Material shows that even when $J =J_P > 1$, there are scenarios where the local asymptotic power of the $J=J_P$ test is at least as large as that of the single oracle test. In particular, if the local signals of the correctly specified causal models are large enough relative to the local signal of the single oracle model, then including multiple causal models can actually increase the local asymptotic power. However, this is not always the case, and depends both on the asymptotic variances $\sigma_{k,P}^2$ and the eigenstructure of the asymptotic correlation matrix of the estimators corresponding to the correctly-specified models. 

The preceding results assume that $K$, the number of candidate causal models, is fixed. In some applications, however, it is natural to consider a large number of causal models, in which case a more appropriate asymptotic analysis would allow $K$ to grow with $n$. We expect that Berry--Esseen type bounds (e.g., \citealp{bentkus2003dependence}) can be used to show that the above results hold if $K = K_n =\fasterthandet(n^{2/7})$ under stronger moment conditions. However, this is a strong requirement; for example, if $n =1000$ then $n^{2/7} \approx 7.2$.  Characterizing weaker conditions for $K$ and $J_P$ growing with $n$ under which our methods maintain type I error control and power against fixed and local alternatives or modifying the methods to have better properties for large $K$ is an important direction for future work.

\subsection{Confidence sets}\label{sec:fixed_ci}

The fixed-$J$ test can be inverted to construct confidence sets for the
causal effect. For $a \in \d{R}$, define $\psi_{k,P}(a):=\psi_{k,P}-a$, $\psi_{k,n}(a):=\psi_{k,n}-a$,
and the corresponding standardized estimates $\theta_{k,n}(a):=\frac{\psi_{k,n}-a}{\sigma_{k,n}}$.
The fixed-$J$ test of $H_0:\theta^c=a$ is then computed by applying the same
test statistic to the shifted estimates, $T_n^{(J)}(a)
= n h^{(J)}\{\bs\theta_n(a)\}$.
The inverted fixed-$J$ confidence set is then given by
\begin{equation}
    C_{J,n,1-\alpha} :=
\left\{
a\in\mathbb R:
T_n^{(J)}(a)\le c_{J,n,1-\alpha}(a)
\right\},
\end{equation}
where $c_{J,n,1-\alpha}(a)$ is the plug-in critical value defined analogously to $c_{J,n,1-\alpha}$. In practice, this set can be approximated by varying $a$ over a fine grid, where the range of the grid covers the union of the individual model-specific confidence intervals. 
A minor modification of Theorem~\ref{thm:fixed_test_size} to handle $a \neq 0$ implies that if exactly $J \geq 1$ functionals equal the true causal effect,
then $\lim_{n\to \infty} P( \theta^c \in C_{J,n,1-\alpha})  = 1-\alpha$, so the inverted fixed-$J$ confidence set has pointwise asymptotically exact coverage.

We note that $C_{J,n,1-\alpha}$ is not necessarily an interval. For example, if $K = 2$,  $J = 1$, and the two methods produce disjoint confidence intervals, then  $C_{J,n,1-\alpha}$ can be a union of two disjoint intervals. 
In some cases, $C_{J,n,1-\alpha}$ may contain intervals on both sides of zero.
If zero is excluded, then the fixed-$J$ test rejects $H_0:\theta^c=0$, giving
evidence against the causal null. However, if the confidence set contains both
positive and negative values, then the sign of the effect is not identified
without additional information about which candidate model(s) are correct. This
is different from majority or plurality-type procedures, which attempt to select the region
containing the largest number of estimates \citep{kang2016instrumental, hartford2021valid, yao2024deciphering}. The inverted fixed-$J$ confidence
set does not attempt to identify which models are correct; it reports the
values of $a$ that are not rejected by the test. When $J=1$, it is straightforward to see that $T_n^{(1)}(\psi_{k,n}) = 0$ for every $k$, which implies that $C_{1,n,1-\alpha}$ contains the point estimate from each causal model.   This property does not hold in general for $J>1$;
in this case $C_{J,n,1-\alpha}$ does not necessarily contain every point estimate $\psi_{k,n}$.

\section{Adaptive inference}\label{sec:adaptive_test}
\subsection{Estimating the number of zero functionals}\label{sec:JP_est}
The fixed-$J$ test is pointwise asymptotically exact and has nontrivial power against local alternatives when $J = J_P$, so ideally, we would always use the fixed-$J=J_P$ statistic. However,  this is not possible because in practice $J_P$ is unknown. Here, we propose an approach to estimating $J_P$ from the data by maximizing a specific criterion function. We define
\begin{equation}\label{eq:gamma_k}
\gamma_{k, P}^{(J)}
= \frac{2 \psi_{k,P}}{\sigma_{k,P}^2} \sum_{S \in \mathcal{C}_{J, -k}} \prod_{j \in S} \left[ \frac{\psi_{j,P}}{\sigma_{j,P}} \right]^2
\end{equation}
for $\mathcal{C}_{J, -k}$  the collection of subsets of $\{1, \dotsc, K\}$ of size $K-J$ that exclude $k$, and where $\prod_{j \in \emptyset} x_j := 1$ for the case $J = K$. We then define $\bs{\gamma}^{(J)}_{P}=\left(\gamma_{1,P}^{(J)},\dotsc,\gamma_{K,P}^{(J)}\right)$ and $\bs{\gamma}^{(J)}_{n}$ as the estimate obtained by substituting $\psi_{k,n}$ and $\sigma_{k,n}$ in~\eqref{eq:gamma_k}.
Next, we define
\begin{equation}
    T_{n,2}^{(J)}:= n^{1/2}\left[\bs{\gamma}_{n}^{(J)'}
\bs{\Sigma_n}
\bs{\gamma}_{n}^{(J)}\right]^{-1/2}
\sum_{S \in \mathcal{C}_J}
   \prod_{k \in S}\left[\frac{\psi_{k,n}}{\sigma_{k,n}}\right]^2.
\end{equation}
The next lemma shows that the stochastic order of $T_{n,2}^{(J)}$ depends on $J_P$, which we will use to define an adaptive test. We say $A_n \asymp_P B_n$ if $A_n / B_n = \bounded(1)$ and $B_n / A_n = \bounded(1)$.
\begin{lemma}[Stochastic order of $T_{n,2}^{(J)}$]\label{lem:order_Tn2}
Suppose that~\eqref{eq:asy_lin} holds for each $k$ and $\bs\Sigma_n \inprob \bs\Sigma_P$, where $\bs{\Sigma}_P$ is positive definite. Then $T_{n,2}^{(J)} \asymp_P 1$ if $1\leq J\leq J_P$, and $T_{n,2}^{(J)} \asymp_P n^{1/2}$ if $J_P < J \leq K$.
\end{lemma}
Lemma~\ref{lem:order_Tn2} shows that if $1 \leq J_P < K$, then $T_{n,2}^{(J)}$ exhibits a single jump in stochastic order as $J$ crosses $J_P$. Therefore, with probability tending to one, the largest absolute gap between successive $\log |T_{n,2}^{(J)}|$ 
occurs between $J=J_P$ and $J=J_P+1$. This motivates defining
\begin{equation}
    \Delta_n^{(J)} := \left|\log \left|T_{n,2}^{(J)}\right|-\log \left|T_{n,2}^{(J+1)}\right|\right|
\text{ and }
J_{n}^{\Delta} := \arg\max_{J\in\{1,\dotsc,K-1\}}\Delta_n^{(J)}.
\end{equation}
If $1 \leq J_P < K$ then $J_{n}^{\Delta}$ is consistent for $J_P$.
If $J_P=K$, then $T_{n,2}^{(J)}\asymp_P 1$ for all $J$, and no jump occurs. However, if $J_P = K$, then all $\psi_{k,P}$ are equal to each other. Hence, we add a preliminary step testing the equality null $H_0^{\mathrm{eq}}: \psi_{1,P}=\psi_{2,P}=\cdots=\psi_{K,P}$ prior to using the gap statistics. Let $\bs C$ be the $(K-1)\times K$  contrast matrix defined block-wise as $\bs C = \left(\bs{I}_{K-1}, \, {-\bs{1}_{K-1}}\right)$, where $\bs{I}_{K-1}$ is the $(K-1) \times (K-1)$ identity matrix and $\bs{1}_{K-1}$ is a length $K-1$ vector of 1's. Then $\bs C\bs 1_K=\bs 0$,
so that $H_0^{\mathrm{eq}}$ is equivalent to $\bs C\bs\psi_P=\bs0$. Define the Wald statistic
\begin{equation}
    W_n
:=
n\left[\bs C\bs\psi_n\right]'
\left[\bs C\bs\Sigma_n\bs C'\right]^{-1}
\left[\bs C\bs\psi_n\right].
\end{equation}
We then define a test of $H_0^{\mathrm{eq}}$ that rejects when $W_n>q_{K-1,1-\gamma_n}$,
where $q_{K-1,1-\gamma_n}$ is the $(1-\gamma_n)$ quantile of the $\chi^2_{K-1}$ distribution. 

Putting these steps together, we define our estimator of $J_P$ as
\begin{equation}\label{eq:Jnstar_def}
    J_n^* := \begin{cases} 
    K,& W_n\leq q_{K-1,1-\gamma_n},\\
     J_n^{\Delta}, & W_n>q_{K-1,1-\gamma_n}.
     \end{cases}
\end{equation}
The next result establishes consistency of $J_n^*$ for $J_P$.
\begin{theorem}[Adaptive selector behavior]\label{thm:adaptive_selector}
Suppose that~\eqref{eq:asy_lin} holds for each $k$, $\bs\Sigma_n \inprob \bs\Sigma_P$ where $\bs \Sigma_P$ is positive definite, 
and $\log(\gamma_n)=o(n)$. Then if $1 \leq J_P < K$, $P(J_n^* = J_P) \longrightarrow 1$. If $J_P = K$ and $\gamma_n  = \gamma > 0$ is fixed, then $P(J_n^* = K) \longrightarrow 1- \gamma$, and if $\gamma_n  \longrightarrow 0$, then $P(J_n^* = K) \longrightarrow 1$.
\end{theorem}
Theorem~\ref{thm:adaptive_selector} shows that $J_n^*$ is consistent for $J_P$ when at least one functional equals zero and the equality test level satisfies $\gamma_n \longrightarrow 0$. Taking $\gamma_{n}\longrightarrow 0$ ensures that the probability of falsely rejecting $H_0^{\mathrm{eq}}$, and thereby setting $J_n^* < K$ when $J_P = K$, vanishes.
Requiring $\log(\gamma_n)=o(n)$ ensures that $H_0^{\mathrm{eq}}$ is rejected when it is false with probability tending to one, so that $P(J_n^* < K) \longrightarrow 1$ when $1 \leq J_P < K$.   
We note that we use the equality test to determine whether to set $J_n^* = K$ rather than testing the stronger null $H_0^K: \psi_{k, P} =0$ for all $k$. The result of this choice is that we are more likely to set $J_n^* = K$ under alternatives when all $K$ models are correct. This is especially important for retaining good power under local alternatives, but there is a tradeoff with type I error rate. Finally, we note that Theorem~\ref{thm:adaptive_selector} only covers the case $J_P \ge 1$. Properties of the adaptive test when $J_P = 0$ are established in Section~\ref{sec:adaptive_theory} below.

\subsection{Adaptive test and its asymptotic properties}\label{sec:adaptive_theory}

Having defined $J_n^*$ in~\eqref{eq:Jnstar_def}, we define our adaptive test to reject $H_0$ at level $\alpha$ when $T^{(J_n^*)}_{n}>c_{J_n^*,n,1-\alpha}$. In words, we use the fixed-$J$ test defined in Section~\ref{sec:fixed_J} with $J = J_n^*$. In this section, we show that this test has the same asymptotic properties as the fixed-$J=J_P$ test established in Section~\ref{subsec:asymp_size_power}. We first provide conditions under which  the adaptive test retains pointwise asymptotic type I error control.
\begin{theorem}[Asymptotic size of adaptive test under fixed nulls]\label{thm:adaptive_size}
Suppose that~\eqref{eq:asy_lin} holds for each $k$, $\bs\Sigma_n \inprob \bs\Sigma_P$ where $\bs \Sigma_P$ is positive definite, 
and $\log(\gamma_n)=o(n)$. Then if $1 \leq J_P < K$, $P \left(T^{(J_n^*)}_{n} > c_{J_n^*,n,1-\alpha}\right) \longrightarrow \alpha$, and if $J_P = K$, then $P \left(T^{(J_n^*)}_{n} > c_{J_n^*,n,1-\alpha}\right) \leq \gamma_n + \alpha + \fasterthandet(1)$. If $\gamma_n \longrightarrow 0$, then $P \left(T^{(J_n^*)}_{n} > c_{J_n^*,n,1-\alpha}\right) \longrightarrow \alpha$.
\end{theorem}
Theorem~\ref{thm:adaptive_size} shows that if the estimators are asymptotically linear and the level $\gamma_n$ of the equality test satisfies $\gamma_n \longrightarrow 0$ and $\log(\gamma_n)=o(n)$, then the adaptive test is asymptotically exact under fixed null distributions. If $\gamma_n$ is fixed at $\gamma$, then the type I error rate may be inflated when $J_P = K$ because $P(J_n^* \neq K) \longrightarrow \gamma$ in this case. 

Next we provide conditions under which the adaptive test is consistent against fixed alternatives.
\begin{theorem}[Asymptotic power of adaptive test under fixed alternatives]\label{thm:adaptive_power}
If $\psi_{k,n}\inprob \psi_{k,P} \neq 0$ for each $k$ and $\bs\Sigma_n\inprob \bs\Sigma_P$, where $\bs{\Sigma}_P$ is positive definite, then $P \left(T^{(J_n^*)}_{n} >c_{J^*_n,n,1-\alpha}\right) \longrightarrow 1$.
\end{theorem}
If $\psi_{k,n}\inprob \psi_{k,P} \neq 0$ for each $k$, then $J_P = 0$, so by Lemma~\ref{lem:order_Tn2}, $T_{n,2}^{(J)}\asymp_P n^{1/2}$ for all $J$. Hence, in this case, $J_n^*$ is not consistent for $J_P = 0$. However, by Theorem~\ref{thm:fixed_test_power}, every fixed-$J$ test rejects with probability converging to 1 when $J_P = 0$, which implies that the adaptive test has power tending to 1 as well. 

Finally, we study the local asymptotic power of the adaptive test. 
\begin{theorem}[Local asymptotic power of the adaptive test]\label{thm:adaptive_local_power}
If the conditions of Theorem~\ref{thm:fixed_local_power} hold, $\bs\Sigma_P$ is positive definite, $\gamma_n \longrightarrow 0$, and $\log(\gamma_n)=o(n)$, then \[\lim_{n\to\infty} P_{n}\left(T_{n}^{(J_n^*)} > c_{J_n^*, n, 1-\alpha}\right) = \lim_{n\to\infty} P_{n}\left(T_{n}^{(J_P)} > c_{J_P, n, 1-\alpha}\right)> \alpha.\]
\end{theorem}
Theorem~\ref{thm:adaptive_local_power} shows that the adaptive test has non-trivial power against alternatives approaching the null at the $n^{-1/2}$ rate. In particular, the local asymptotic power is the same as that of the fixed $J=J_P$ test. This is precisely the sense in which the test is adaptive.

\begin{figure}[h!]
    \centering
    \includegraphics[scale=0.7]{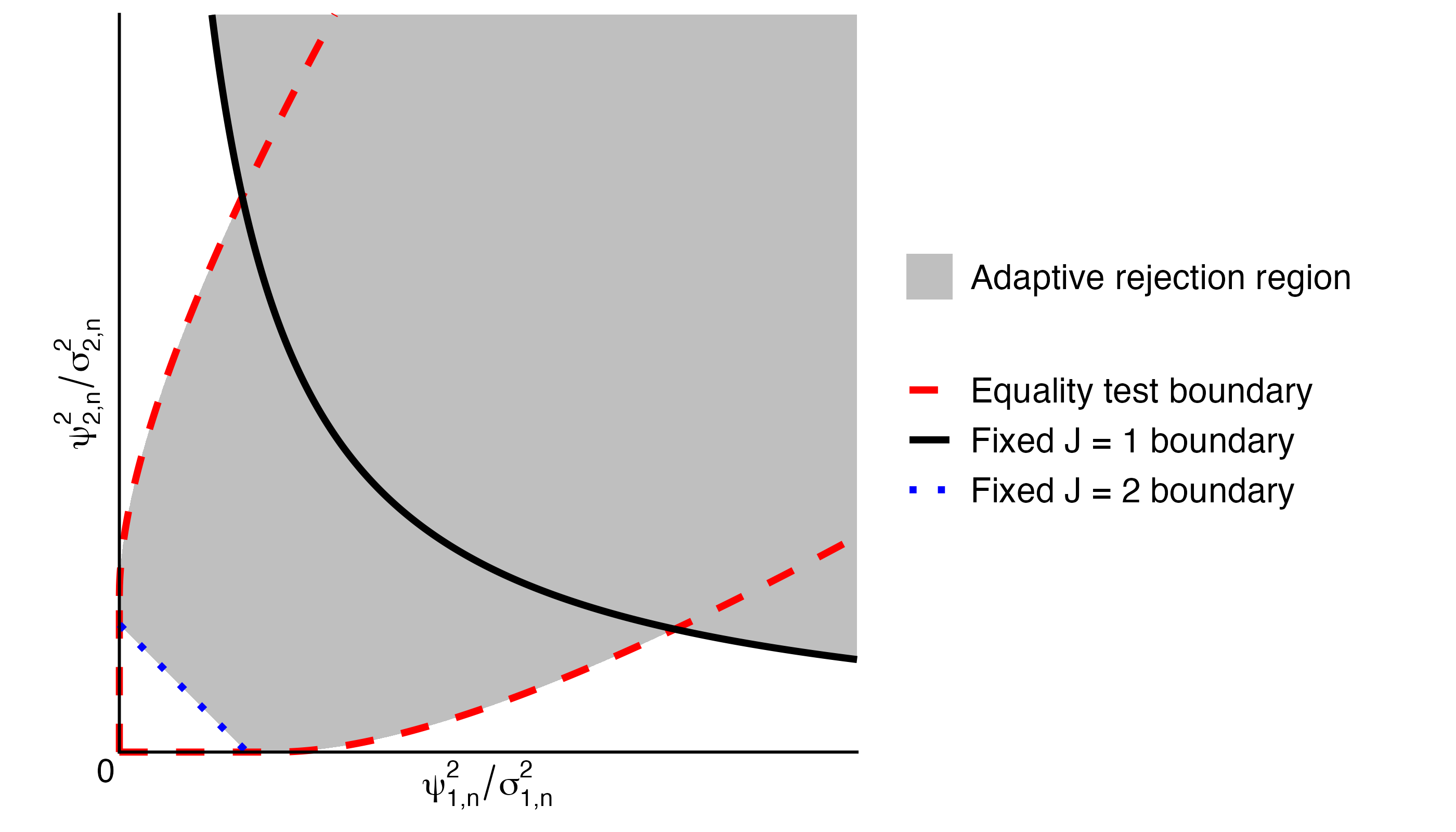}
    \caption{Illustration of the rejection region for the fixed-$J$ and adaptive tests as a function of $\psi_{1,n}^2/\sigma_{1,n}^2$ and $\psi_{2,n}^2/\sigma_{2,n}^2$ for $K = 2$.}
    \label{fig:rejection_region}
\end{figure}

In order to provide some additional intuition for the adaptive test, Figure~\ref{fig:rejection_region} illustrates various rejection regions for the case $K=2$. The axes represent the observed values of the statistics $[\psi_{1,n} / \sigma_{1,n}]^2$ and $[\psi_{2,n} / \sigma_{2,n}]^2$. The estimated asymptotic correlation is 0.2 in this illustration. The fixed-$J = 1$ test rejects when $[\psi_{1,n} / \sigma_{1,n}]^2 [\psi_{2,n} / \sigma_{2,n}]^2  > c_{1, n, 1-\alpha} / n$. This is the region above the solid black line.  The fixed-$J = 2$ test rejects when $[\psi_{1,n} / \sigma_{1,n}]^2 + [\psi_{2,n} / \sigma_{2,n}]^2  > c_{2, n, 1-\alpha} / n$. This is the region above the short-dashed blue line. The test of $H_0^{\n{eq}}: \psi_{1,P} = \psi_{2,P}$ rejects at level $\gamma_n = 1/\sqrt{n}$, and hence we set $J_n^* = 1$, when $([\psi_{1,n} / \sigma_{1,n}]^2, [\psi_{2,n} / \sigma_{2,n}]^2)$ lies outside the long-dashed red lines. When the estimates are between the long-dashed red lines, we fail to reject $H_0^{\n{eq}}$ at level $\gamma_n$ and we set $J_n^* = 2$. The adaptive test rejects when either $H_0^{\n{eq}}$ and the fixed-$J=1$ test are rejected or $H_0^{\n{eq}}$ is not rejected and the fixed-$J=2$ test is rejected. This is shown as the gray region. We note that when $K = 2$ the estimator $J_n^\Delta$ does not play a role. When $K > 2$ the rejection region for the adaptive test becomes substantially more difficult to visualize because $J_n^\Delta$ is a complicated function of the statistics.

Intuitively, the adaptive test rejects either when the test statistics are similar enough and at least one provides evidence against the null or when both provide evidence against the null. Under $H_0^c$, if at least one causal model is correct, then $J_P = 1$ or $J_P = 2$. If $J_P = 1$, then exactly one of $\psi_{1,n}$ or $\psi_{2,n}$ grows large relative to its estimated standard deviation. Hence, with probability tending to one,  $([\psi_{1,n} / \sigma_{1,n}]^2, [\psi_{2,n} / \sigma_{2,n}]^2)$ lies outside the long-dashed red lines, and the adaptive test rejects only if the statistics lie in the fixed-$J = 1$ rejection region. If $J_P = 2$, then with probability tending to one the statistics lie inside the equality test boundary, so the adaptive test rejects only if   the statistics lie in the fixed-$J = 2$ rejection region. In either case, the type I error is asymptotically controlled under each fixed null distribution.

Our adaptive test uses the data to choose $J_n^*$, then uses the fixed-$J = J_n^*$ test. While Theorem~\ref{thm:adaptive_size} shows that this approach achieves pointwise asymptotic type I error control, in small samples it can be anti-conservative for at least two reasons. First, although $J_n^*$ is consistent for $J_P$ by Theorem~\ref{thm:adaptive_selector}, in finite samples it can over-estimate $J_P$. This is especially likely when there is a group of more than $J_P$ incorrect models whose standardized functional values $\psi_{k,P} / \sigma_{k,P}$ are close to each other and close (but not equal to) zero. Second, since $J_n^*$ and the testing procedure use the same data, they may be dependent, which can inflate the type I error rate in finite samples. This second issue can be resolved using sample splitting, but the first cannot. We note that while these issues also arise in post-selection inference problems, the parameter or null hypothesis of interest in many post-selection inference  problems depends on the selected model, while the null hypothesis in our context is fixed a priori.

\subsection{Adaptive confidence sets}\label{sec:ci}

As with the fixed-$J$ tests, we can construct a confidence set by inverting the adaptive test. For each $a \in \d{R}$, we can define $J_n^*(a)$ by replacing $\psi_{k,n}$ with $\psi_{k,n} - a$ throughout Section~\ref{sec:JP_est}. The adaptive confidence set is
\begin{equation}
C_{\mathrm{ad},n,1-\alpha}
=
\left\{
a\in\mathbb R:
T_n^{(J_n^*(a))}(a)\le c_{J_n^*(a),n,1-\alpha}(a)
\right\},
\end{equation}
where $T_n^{(J)}(a)$ and $c_{J,n,1-\alpha}(a)$ were defined in Section~\ref{sec:fixed_ci}. A modification of Theorem~\ref{thm:adaptive_size} to handle $a \neq 0$ implies that the adaptive confidence set has pointwise asymptotically exact coverage.
The adaptive confidence set inherits the general features of the fixed-$J$ confidence sets discussed in Section~\ref{sec:fixed_ci}: we approximate it numerically on a grid, it need not be an interval, and it may exclude zero but contain values on both sides of zero. 
The adaptive set tends to choose smaller values of $J_n^*(a)$ when $a$ is in a region with little model agreement and larger values of $J_n^*(a)$ when $a$ is close to several model estimates. We illustrate the fixed-$J$ and adaptive confidence sets in Section~\ref{sec:applications} and Supplementary Material.

\section{Numerical studies} \label{sec:simulations}

\subsection{Backdoor, front-door, and IV models}\label{sec:sim_back_front_iv}

Our method can be applied to any collection of causal models for which asymptotically linear estimators of each $\psi_{k, P}$ are available. 
In this section, we consider two explicit examples: (i) three qualitatively distinct causal models, namely backdoor, front-door, and IV, and (ii) multiple IV models. We assess the performance of our proposed test through numerical studies in these two settings.

We first consider $K = 3$ causal models: the backdoor, front-door, and IV models. We denote these models by $\mathcal{M}_1$, $\mathcal{M}_2$, and $\mathcal{M}_3$, respectively. 
Here, $\theta^c$ is the average treatment effect (ATE). Precise identification conditions and identifying 
functionals are provided in the Supplementary Material. We note that minimal IV model assumptions only yield identification of the ATE among compliers.  We require that complier status is independent of treatment effect in the assumptions of $\s{M}_3$ to ensure that the ATE among compliers equals the ATE. 

For $\mathcal{M}_1$, we use the augmented inverse probability weighted (AIPW) estimator \citep{bang2005doubly} of the backdoor functional $\psi_{1,P}$. The AIPW estimator is asymptotically linear under standard rate and complexity conditions on estimators of the outcome regression and propensity score.
For $\mathcal{M}_2$, we use the augmented primal IPW estimator \citep{fulcher2020robust,bhattacharya2022semiparametric} of the front-door functional $\psi_{2,P}$. This estimator is also asymptotically linear under rate and complexity conditions on the nuisance estimators.
For $\mathcal{M}_3$, we use an empirical plug-in estimator of the IV functional $\psi_{3,P}$.  
Additional details regarding these estimators are provided in the Supplementary Material.

\begin{figure}[h!]
    \centering
 \includegraphics[width=0.95\textwidth]{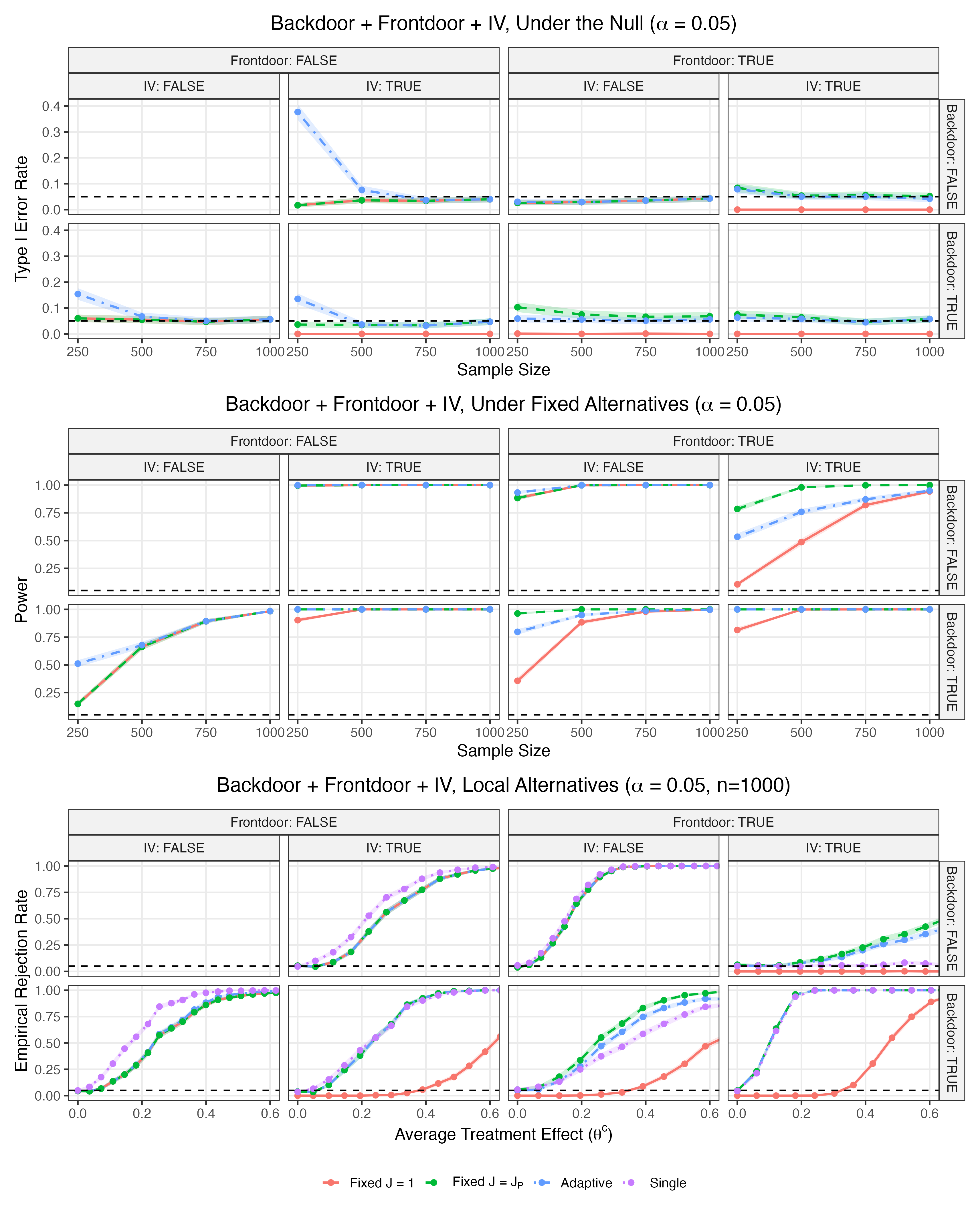}
     \caption{Size (top) and power (middle) of the tests as a function of sample size when at least one of the backdoor, front-door, and IV models is correct. Local power (bottom) at small effect sizes for $n = 1000$. Panel labels indicate which model(s) are correct (TRUE) and incorrect (FALSE). Shaded regions represent 95\% CIs accounting for Monte Carlo error.}
    \label{plot:bfi_simulations}
\end{figure}

We assess the performance of our methods under the null, fixed alternatives, and local alternatives approaching a null at the rate $n^{-1/2}$. We consider settings where the assumptions of all causal models hold, where the assumptions of two of the models hold, and where the assumptions of just one model hold. For each data-generating distribution, we simulate 1000 datasets for each sample size $n\in \{250, 500, 750, 1000\}$. For each simulated dataset, we use the fixed-$J = 1$ test, fixed $J = J_P$ test, and adaptive test with $\alpha = 0.05$. We estimate outcome regression and propensity score functions using correctly-specified generalized additive models. The full details of the data-generating processes are provided in the Supplementary Material.

The top panel of Figure~\ref{plot:bfi_simulations} displays the type I error rate of the tests as a function of sample size. The validity of the three causal models varies over the eight panels; no results are displayed for the upper-left panel because we require that at least one model is valid.  The results are consistent with our  expectations based on the theory of Sections~\ref{subsec:asymp_size_power} and~\ref{sec:adaptive_theory}: the fixed-$J =J_P$ and adaptive tests have pointwise asymptotically exact type I error rates in every setting, and the fixed-$J = 1$ test is conservative when $J_P \geq 2$. The adaptive test is anti-conservative in some cases when $n = 250$. As discussed in Section~\ref{sec:adaptive_theory}, this is likely due to overestimation of $J_n^*$ in smaller samples.

The middle panel of Figure~\ref{plot:bfi_simulations} displays the power of the tests under fixed alternatives. The results are again consistent with our theoretical expectations: the power converges to 1 for all tests in all cases because the identified functionals in wrong models are not zero. The power of the fixed-$J=1$ test is smaller than that of the $J=J_P$ and adaptive tests when $J_P \geq 2$. In some cases the power of the adaptive test is larger than that of the $J=J_P$ test and in other cases it is smaller.

The bottom panel of Figure~\ref{plot:bfi_simulations} compares the power of the fixed-$J =1$ and $J=J_P$ tests, the adaptive test, and an oracle test based on a single correct model with $n = 1000$ as a function of the value $\theta^c$ of the true ATE. The true functional $\psi_{k,P}$ for incorrect models was fixed away from zero. Every test has non-trivial power for large enough effect sizes. We note that the $x$-axis here is not standardized by the asymptotic variance; how quickly the power increases as a function of $\theta^c$ depends on the asymptotic covariance of the estimators corresponding to the true model(s).  As expected based on the theory of Sections~\ref{subsec:asymp_size_power} and~\ref{sec:adaptive_theory}, the fixed-$J=J_P$, adaptive, and single oracle tests have power greater than 0.05 for all non-zero effect sizes in every setting. However, the fixed-$J=1$ test has power less than 0.05 for small enough ATEs when $J_P > 1$. Also as expected based on the theory of  Section~\ref{sec:adaptive_theory}, the adaptive test has nearly identical power for ATEs close to zero as the fixed-$J=J_P$ test. Finally, the oracle test based on a single correct model can have higher, similar, or lower power than the fixed-$J=J_P$ and adaptive tests depending on the setting. Theoretically, we expect that for large enough sample sizes all lines would converge for small effect sizes when exactly one model is true. However, in Figure~\ref{plot:bfi_simulations} we see that when only the backdoor or IV model is true, the single oracle test has larger power than the fixed-$J=J_P$ and adaptive tests. In settings where more than one model is true, whether the fixed-$J=J_P$ and adaptive tests have larger power than the single oracle test depends on the relative sizes of the variances of the estimators.

\subsection{Multiple IV models}\label{sec:sim_multiple_iv}

We next assess the performance of our proposed test using multiple IV models. We adapt the Mendelian randomization (MR) simulation study of \citet{yao2024deciphering},  in which the treatment $A$ represents a protein
biomarker, the outcome $Y$ represents a disease-related trait, and the $K$ candidate IVs $Z_1, \dotsc, Z_K$ are genetic variants. We consider $K\in\{4,7,10\}$ candidate IVs, $J_P$ of which are valid and the remaining $K-J_P$ of which are invalid due to directly affecting $Y$. We consider $J_P\in\{1,2,3,4\}$ for $K=4$, $J_P\in\{1,3,5,7\}$ for $K=7$, and $J_P\in\{1,3,6,10\}$ for $K=10$. Details of the data-generating process, including the true causal DAG used to generate the data, are provided in the Supplementary Material. 

For each $(K,J_P)$ combination and
$n\in\{250,500,1000,2500,5000\}$, we conduct 1000 simulation
replications under (1) the null, (2) fixed alternatives, and (3) local alternatives. We compare the fixed-$J=1$ test, the
fixed-$J=J_P$ test, the adaptive test, and a single-IV
oracle test based on the known valid instrument $Z_1$. In addition, we compare our methods to the two-sample MR-SPI method proposed by \citet{yao2024deciphering}. For each method, we report the
empirical rejection rate at the nominal level $\alpha=0.05$.

The MR-SPI method uses genome-wide association study (GWAS) summary statistics, with the SNP--exposure associations estimated in one sample and the SNP--outcome associations estimated in an independent
sample. This method provides asymptotic type I error control under a plurality condition. When MR-SPI returns multiple confidence intervals,
we reject the null only if none of them contains zero. 
To accommodate this two-sample design, each replication
includes two independent samples, Sample 1 and Sample 2,
with sizes $n_1=n_2=n$. Thus, $n$ denotes the size of each
sample. For MR-SPI, we estimate the SNP--exposure associations
from Sample 1 and the SNP--outcome associations from Sample 2. For our adaptive procedure, we use Sample 1 for selection
and Sample 2 for testing. The fixed-$J$ tests and the
single-IV oracle test are also evaluated on Sample 2. In addition, we use the Hessian estimator $\widetilde{\bs H}_{n_2}^{(J)}$ constructed based on the shrinkage estimator $\widetilde{\bs\theta}_{n_2}^{(J)}$ using the data from Sample 2 when estimating the critical value. We refer the reader to Section~\ref{subsec:fixed_J_test} for additional details.

Overall, our adaptive test is pointwise asymptotically valid in more situations than MR-SPI, because it requires only one valid instrument rather than a plurality
of valid instruments. However, when the plurality condition holds,
MR-SPI often has null rejection rates closer to the nominal
level than our adaptive test. In settings where
MR-SPI controls size well, its power is generally comparable
to or higher than that of our adaptive test.

\begin{figure}[!htbp]
    \centering
    \includegraphics[width=0.95\linewidth]
    {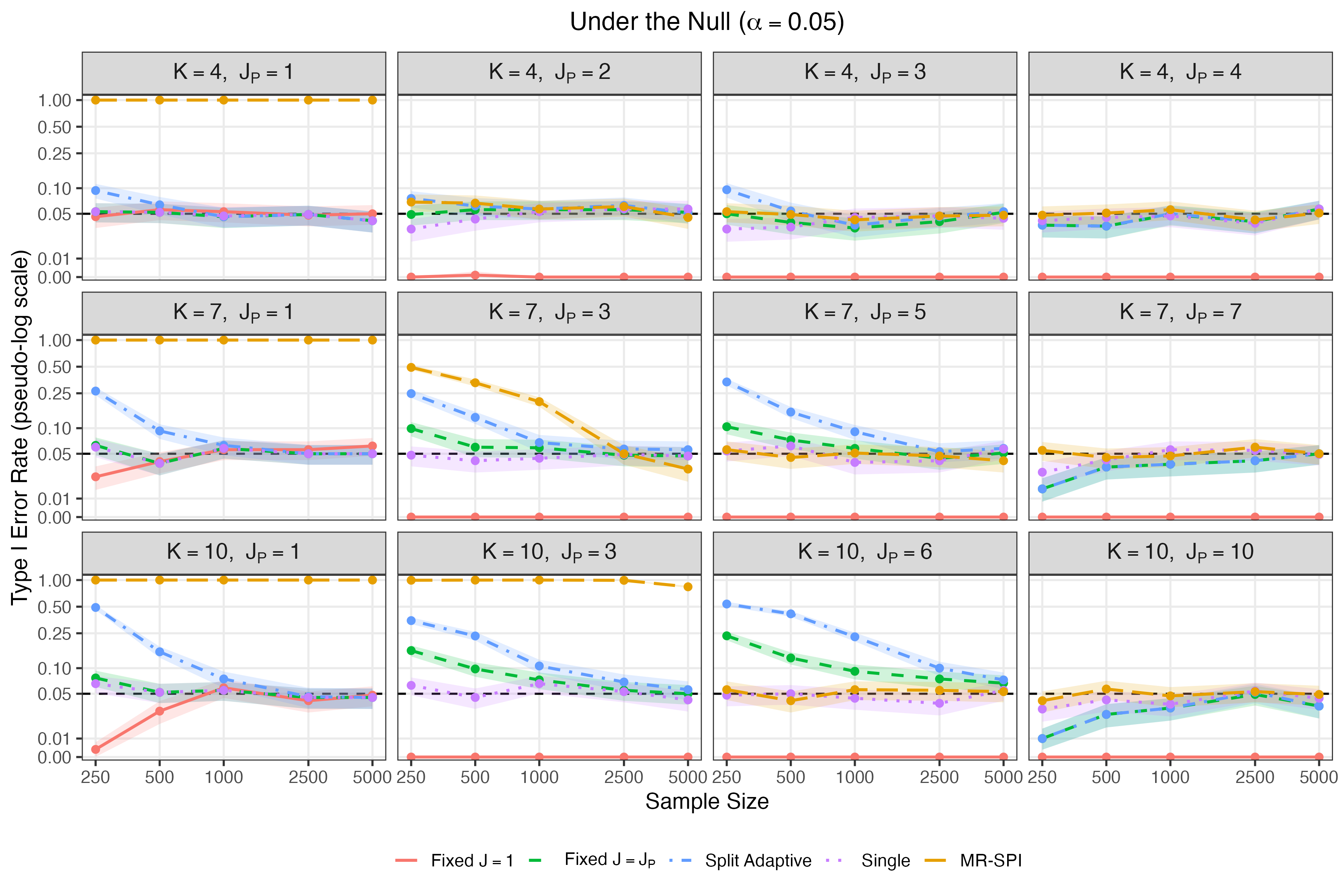}
    \caption{Size of the tests as a function of sample size. The horizontal axis is logarithmic, and the vertical axis uses
the pseudo-log transformation to improve resolution near the nominal level.}
    \label{fig:multiple_iv_null}
\end{figure}

\begin{figure}[!htbp]
    \centering
    \includegraphics[width=0.95\linewidth]
    {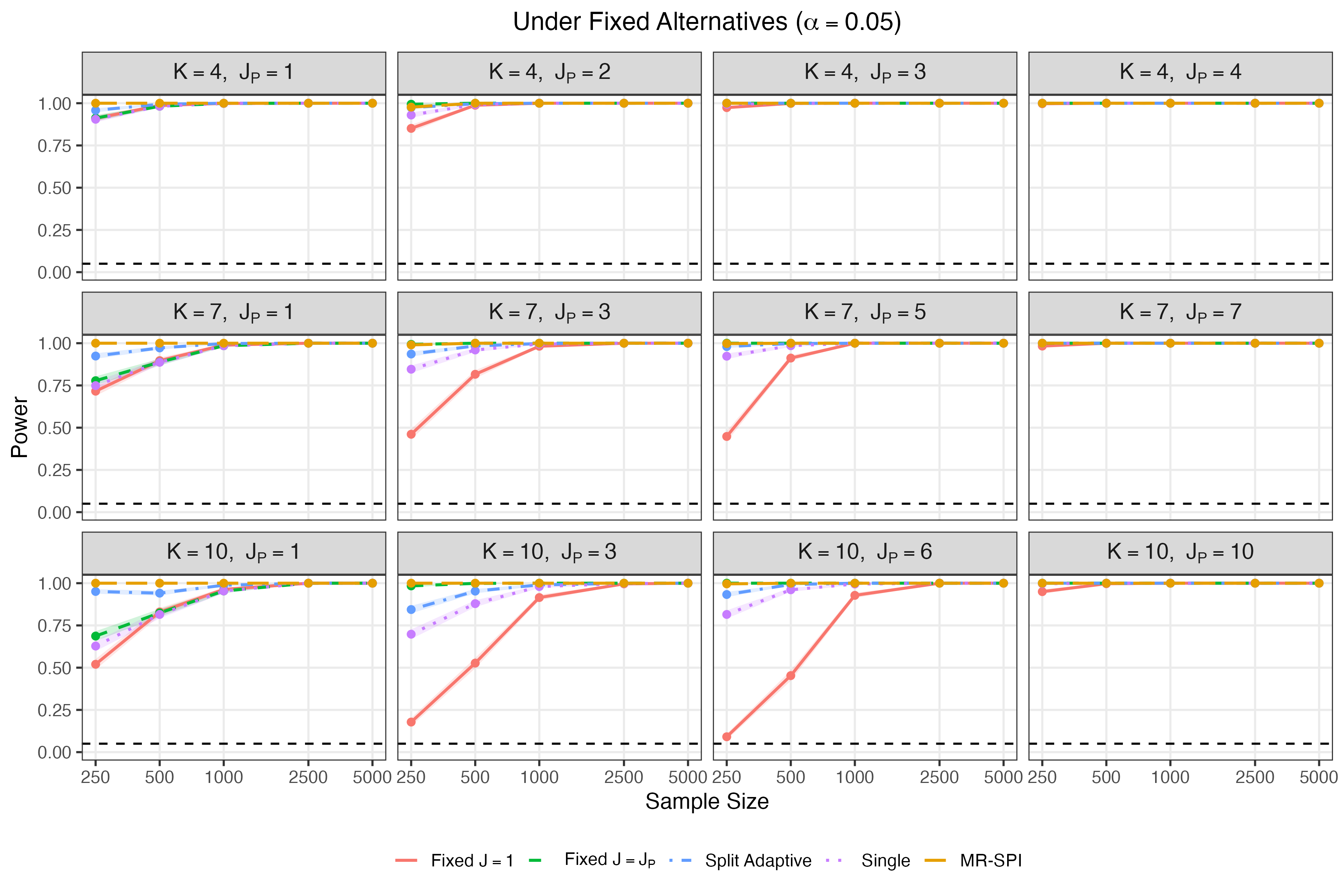}
    \caption{Power of the tests as a function of sample size. }
    \label{fig:multiple_iv_fix_alt}
\end{figure}

\begin{figure}[!htbp]
    \centering
    \includegraphics[width=0.95\linewidth]
    {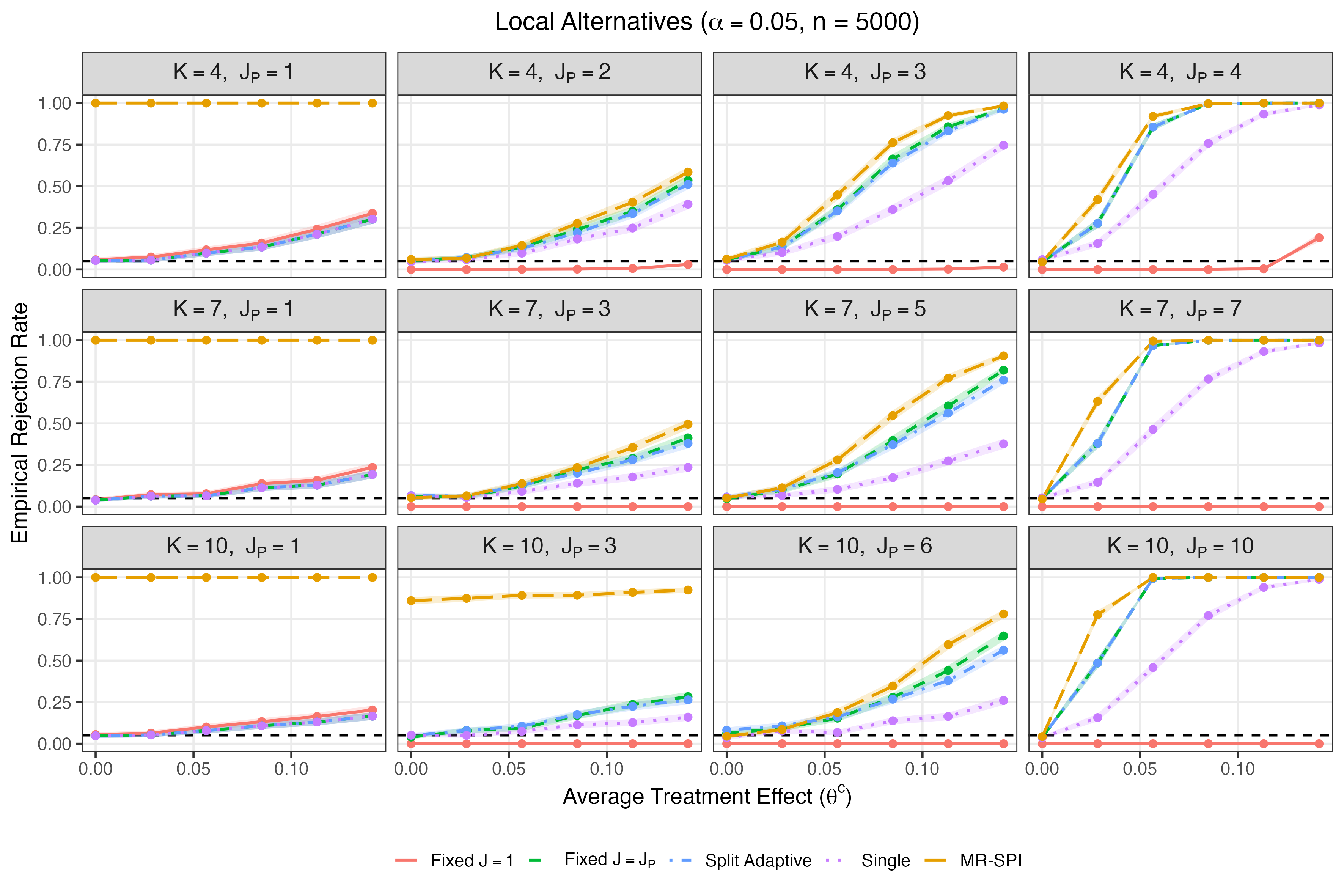}
    \caption{Local power of the tests at small effect sizes. }
    \label{fig:multiple_iv_local_alt}
\end{figure}

Figure~\ref{fig:multiple_iv_null} presents the simulation results under the null. To make deviations from $\alpha=0.05$ easier to discern, the vertical axis uses a
pseudo-log scale that expands small rejection probabilities
and compresses larger values, with tick labels on the
original probability scale. The adaptive test can be
anti-conservative in finite samples when $J_P<K$, but its
rejection rate approaches the nominal level as the sample
size increases. Larger values of $K$ generally require
larger samples for this approximation to be accurate.
MR-SPI also exhibits greater finite-sample size distortion
as $K$ increases. When $J_P=1$, all functionals are distinct,
so the plurality condition is not satisfied and its
asymptotic validity guarantee does not apply. Even when
the plurality condition holds, substantial size distortion
can occur, as observed for $(K,J_P)=(7,3)$ and $(10,3)$.
For $(K,J_P)=(10,6)$, MR-SPI controls size well, whereas the adaptive test remains anti-conservative at the sample sizes considered.
Under the fixed alternative, Figure~\ref{fig:multiple_iv_fix_alt} shows that the power of all methods approaches one as the sample size increases. When the plurality condition holds, MR-SPI has
power comparable to or higher than that of the adaptive test.

Figure~\ref{fig:multiple_iv_local_alt} presents empirical rejection rates as a function of the causal effect under $n^{-1/2}$ local alternatives. At effect size zero, the adaptive test has rejection probability approximately equal to $\alpha$, whereas the fixed-$J=1$ test is conservative when $J_P>1$. As the effect size increases, the power of the adaptive test increases. For a given $K$ and nonzero effect, local power also generally increases with $J_P$. For small nonzero effects, its local power closely matches that of the fixed-$J=J_P$ benchmark and exceeds that of the single-IV oracle test when $J_P>1$. In settings where MR-SPI controls size well, it achieves
higher local power than the adaptive test. When $J_P=1$, the fixed-$J=J_P$ statistic is asymptotically equivalent to a constant multiple of the oracle Wald statistic, so its local power coincides with that of the single oracle test. 

The local power of the single-IV oracle test also increases with $J_P$, even though the same valid instrument, $Z_1$, is used in every setting. This occurs because changing $J_P$ changes the data-generating process and hence the variance of the estimator based on $Z_1$. For example,
when $K=10$, the number of invalid IVs decreases from
9 to 7, 4, and 0 as $J_P$ increases from 1 to 3, 6,
and 10. Their direct effects on the outcome contribute
unexplained variation to the single-IV analysis.
Because these IVs are independent of $Z_1$, these direct
effects do not bias the oracle estimator, but they
increase its variance. Consequently, the same causal
effect can yield different power across configurations
because its standardized magnitude changes with $J_P$.

\section{Effect of access to JTPA services on women's earnings}\label{sec:applications}
We use data from the National Job Training Partnership Act (JTPA) Study \citep{doolittle1993design, bloom1992national}
to assess the effect of access to job training and employment services on
adult women's earnings. Between 1987 and 1989, the JTPA study randomly assigned
eligible applicants at 16 U.S. sites to one of two groups. The treatment
group was offered access to JTPA services, including occupational training
and job search assistance, while the control group was barred from
receiving these services for 18 months. At four of the 16 sites, the study
also recruited eligible nonparticipants as a nonexperimental comparison
group. We restrict our analysis to these four sites and use the
experimental treatment group and the nonexperimental comparison group
as observational data to which we apply our methods. We use the
experimental treatment and control groups to establish an experimental
benchmark. This allows us to assess whether our methods can detect an
effect of program access using only the observational data and to compare
our findings with those from the randomized experiment.

Our sample consists of 3,257 women aged 22--54
\citep{glynnkashin2017jtpa}. Appendix~B of \citet{glynn2018front}
describes the sample restrictions and the construction of the earnings
measure. Of the 1,699 women offered access to JTPA services,
934 (55\%) enrolled and 765 did not. The sample also includes
852 eligible nonparticipants and 706 randomized controls. Following
\citet{glynn2018front}, we consider both backdoor and front-door
models, with enrollment serving as the mediator in the latter.

Let $Y$ denote total earnings in U.S. dollars over the 18 months
following random assignment for individuals in the experimental groups
or eligibility screening for eligible nonparticipants. Let $A$ indicate
whether a woman was offered access to JTPA services and $M$ indicate
whether she subsequently enrolled. Our causal effect of interest is the average treatment
effect on the treated (ATT), defined as
$\theta^c = E\{Y(1)-Y(0)\mid A=1\}$, where $Y(a)$ denotes the potential
outcome under assignment to access status $a$. Thus, $\theta^c$ represents the average
effect of offering access to JTPA services on 18-month earnings among
women who were offered access, regardless of whether they subsequently
enrolled. Our goal is to test $H_0:\theta^c=0$ versus
$H_A:\theta^c\neq 0$.

We consider six candidate causal models by pairing each of these two
identification strategies with three covariate adjustment sets:
(i) study site alone, (ii) race and study site, and (iii) race, study
site, age, and earnings in the month of random assignment or eligibility
screening (month~0). We refer to the last adjustment set as \emph{All}.
We estimate the nuisance functions using generalized additive models.
For each backdoor model, we estimate the ATT using the augmented inverse
probability weighted (AIPW) estimator, and for each front-door model,
we use the augmented primal inverse
probability weighted (APIPW) estimator. Appendix~\ref{app:jtpa_att} gives the ATT versions of
the estimators introduced in
Section~\ref{sec:sim_back_front_iv}.
We apply the test of \citet{yang2023statistical}, the fixed-$J=1$ test,
and the adaptive test to the six candidate models, with
$\gamma_n=1/n$ for the adaptive test.
For the experimental benchmark, we compare women offered access with
randomized controls using the AIPW estimator for the ATT, adjusting
for all four covariates.

\begin{table}[!htbp]
\centering
\setlength{\tabcolsep}{15pt}
\renewcommand{\arraystretch}{1.2}
\small
\begin{tabular}{|ccc|}
\hline
\multicolumn{3}{|c|}{\textbf{Individual tests}} \\
\hline
\textbf{Adjustment set} & \textbf{Backdoor} & \textbf{Front-door} \\
\hline
Site       & 0.0905 & 0.0006 \\
Race, Site & 0.2032 & 0.0005 \\
All        & $2.84\times10^{-36}$ & 0.0061 \\
\hline
\hline
\multicolumn{3}{|c|}{\textbf{Combined tests}} \\
\hline
\textbf{\citet{yang2023statistical}} 
& \textbf{Fixed $J=1$} & \textbf{Adaptive} \\
\hline
0.5510 & 0.5841 & 0.0090 \\
\hline
\hline
\multicolumn{3}{|c|}{\textbf{Experimental benchmark}} \\
\hline
\multicolumn{3}{|c|}{0.0207} \\
\hline
\end{tabular}
\vspace{1em}
\caption{$p$-values for testing the effect of access to JTPA 
services on women's 18-month earnings.}
\label{table:JTPA}
\end{table}

Table~\ref{table:JTPA} reports the $p$-values from the six individual
tests, the test of \citet{yang2023statistical}, the fixed-$J=1$ test,
and the adaptive test, along with the $p$-value from the experimental
benchmark. The two backdoor models adjusting for site alone and for
both race and site yield $p$-values above 0.05, while the remaining
four individual models yield $p$-values below 0.01.
Neither the test of \citet{yang2023statistical} nor the fixed-$J=1$
test rejects the null hypothesis at the 0.05 level. The test of
\citet{yang2023statistical} controls type I error pointwise asymptotically if at least one candidate model
is correct, but can be conservative when more than one model is
correct, which may reduce power against small effects.
The adaptive test $p$-value is statistically significant at the 0.05
level, providing evidence
of a nonzero effect of access to JTPA services on 18-month earnings
among women offered access. This finding is consistent with the
experimental analysis, which also rejects the null hypothesis at
the 0.05 level.

\begin{figure}[!htbp]
\centering
\includegraphics[width=0.85\textwidth]
{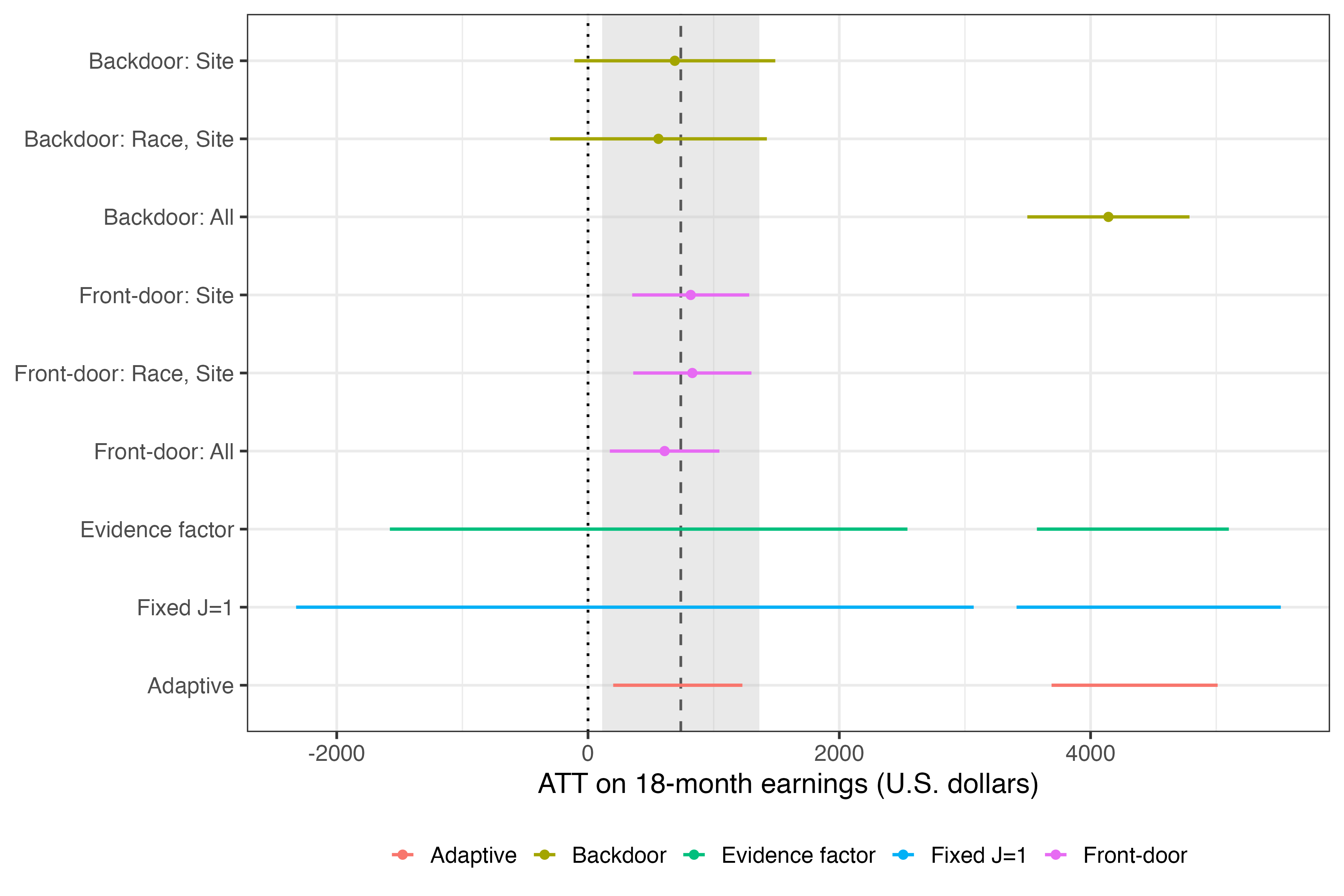}
\caption{95\% confidence intervals of the six individual tests and 95\% confidence sets of the  \citet{yang2023statistical}, the fixed-$J=1$
test, and the adaptive test. The dashed gray line and shaded gray band represent the
experimental estimate and its 95\% confidence interval, respectively.}
\label{fig:JTPA_CI}
\end{figure}

Figure~\ref{fig:JTPA_CI} displays 95\% confidence intervals from the
six individual analyses and 95\% confidence sets obtained by inverting
the three combined tests. Consistent with the hypothesis testing
results, the confidence intervals from the two backdoor models
adjusting for site alone and for both race and site contain zero,
while those from the remaining four individual models exclude zero.
The confidence sets obtained by inverting the test of
\citet{yang2023statistical} and the fixed-$J=1$ test both contain
zero in their lower intervals, whereas the confidence set obtained
by inverting the adaptive test lies entirely above zero.
The experimental confidence interval, represented by the shaded
gray band, also excludes zero.

The two backdoor models adjusting for site alone and for both race
and site, together with the three front-door models, yield similar
estimates, whereas the backdoor model adjusting for all
four covariates yields a substantially larger estimate, leading the confidence sets of the joint tests to consist of two intervals. One possible explanation for this discrepancy is the preprogram earnings dip. Individuals who
self-select into the applicant pool for job training
may have experienced a temporary decline in earnings
immediately before applying \citep{heckman1999pre}.
Consequently, applicants may have higher underlying
earnings potential than eligible nonparticipants with
the same observed baseline earnings. As argued by \citet{glynn2018front}, adjusting for baseline
earnings may therefore introduce positive bias in the
backdoor estimate, potentially explaining the substantially
larger estimate obtained with the full adjustment set.
It is also noteworthy that the
lower interval is narrower for the adaptive test than for the test of \citet{yang2023statistical} and the fixed-$J=1$ test,
as the adaptive test incorporates information from multiple models
that yield similar estimates. Thus, although the magnitude of the
effect remains uncertain in the observational study, the adaptive test provides evidence of
a positive effect of access to JTPA services on women's earnings,
which is consistent with the experimental benchmark.

\section{Conclusion}\label{sec:conclusion}

In many applications, it is natural to consider multiple plausible causal models for a single dataset. Each model typically imposes identifying assumptions about the data-generating process that are not testable, so it is often unclear which model, if any, is correctly specified. To address this model uncertainty, \citet{yang2023statistical} proposed a test  that remains pointwise asymptotically valid provided at least one candidate model is correct. By combining asymptotically linear estimators with ideas from evidence factors, the framework accommodates distinct causal models while requiring weaker assumptions for combining their evidence than those imposed by existing methods. A limitation, however, is that the test is conservative when multiple functionals are close to zero, which can reduce power for detecting small effects.

In this paper, we improved detection of small effects by developing a family of sum--product tests and an adaptive procedure that selects among them. Each sum--product test is pointwise asymptotically exact when the true number of zero functionals matches the number used in the test and has non-trivial power to detect alternatives approaching the null at rate $n^{-1/2}$. The adaptive procedure estimates the number of zero functionals and uses the corresponding test. Under technical conditions, the estimator of the number of zero functionals is consistent under the null. As a result, the adaptive test has asymptotically exact size under fixed nulls if at least one functional is zero and retains non-trivial power to detect  alternatives approaching the null at the $n^{-1/2}$ rate. Thus, adaptation preserves causal robustness
while improving power to detect small effects.  
We also constructed robust confidence sets that reflect both sampling variability and uncertainty about which candidate model is correct by inverting the adaptive test.

Improving power of the test can come at the expense of an inflated type I error rate. In numerical studies, we find that the sample size needed to achieve valid type I error generally increases with the number of candidate models and decreases with the number of true zero functionals. Our theory assumes that both these quantities are fixed. Extending our theory and methods to provide uniformly asymptotically valid type I error rate and to improve finite-sample type I error rate with a possibly growing number
of candidate models and zero functionals while retaining power to detect small effects is an important area of future work.

\newpage

\appendix
\begin{appendixformat}
\section*{Supplementary Material}
\section{Formal definition of causal models and identifying functionals}\label{appendix:formal_def}

We recall that the observed data consist of observations $O_1, \dotsc, O_n$, where each $O_i$ takes values in a sample space $\s{O}$. We assume that the data are drawn IID from an unknown distribution $P$ that lives in a model $\s{M}$. We let $O$ denote a generic observation unit drawn from $P$.

A causal parameter is defined as a functional of a \emph{causal} data-generating distribution. We let $O^c$ denote a causal data unit drawn from a causal data-generating distribution $P^c$, and we let $\s{O}^c$ denote the sample space of $O^c$. Typically, a causal data unit contains a mix of factual observed data and counterfactual unobserved data. The causal data distribution $P^c$ is assumed to lie in a global causal model $\s{M}^c$, which may be a nonparametric model.   The causal parameter of interest is then defined as a mapping $\theta^c : \s{M}^c \to \d{R}$. Usually, the causal data unit $O^c$ should be defined as a minimal extension of the observed data unit $O$ and $\s{M}^c$ as a maximal set of probability distributions such that the causal parameter of interest $\theta^c$ is well-defined.

Since $\theta^c$ is a functional of a distribution from which we do not have complete data, additional information is needed to connect $\theta^c$ to the distribution of the observed data $P$ before statistical inference can proceed. This process is called \emph{identification} of the causal parameter in causal inference. The premise of this article is that in many cases, there are multiple plausible identification strategies. We suppose that there are $K > 1$ candidate identification strategies. For each $k \in \{1, \dotsc, K\}$, identification strategy $k$ has three components: a causal data unit $O_{k}^c$ on a sample space $\s{O}_k^c$, a causal model $\s{M}_k^c$, and an identifying functional $\psi_{k}$. We address each in turn.

The causal data unit $O_{k}^c$ for identification strategy $k$  may simply equal $O^c$, or it may be different from $O^c$ if the identification strategy requires the existence of additional counterfactuals beyond those necessary for the definition of $\theta^c$. For example, while the definition of the average treatment effect in a single time-point, binary treatment setting only requires the existence of the counterfactual outcomes under assignment to treatment and control, the standard instrumental variable identification strategy requires the existence of counterfactual treatment values under assignment of the instrument and counterfactual outcomes under joint assignment of the instrument and treatment \citep{Hernan2020}. We assume that $O_{k}^c$ contains $O^c$ in the sense that there is a known function $\iota_k : \s{O}_{k}^c \to \s{O}^c$ and that the marginal distribution of $\iota_k(O_{k}^c)$ is $P^c$, i.e., $P_k^c \circ \iota_k^{-1} = P^c$. Here, $P_k^c \circ \iota_k^{-1}$ denotes the pushforward
of $P_k^c$ under $\iota_k$.

The causal model $\s{M}_k^c$ for identification strategy $k$ is a set of probability distributions in which $P_k^c$ is assumed to lie. The causal model encodes causal assumptions, often including independence, invariance, inequality, and homogeneity restrictions. We assume two things about $\s{M}_k^c$. First, we assume that $\theta^c$ is a well-defined functional on $\s{M}_k^c$, which requires that for every $Q \in \s{M}_k^c$, the marginal distribution of $\iota_k(O_{k}^c)$ under $Q$ lies in the global causal model $\s{M}^c$, i.e., $Q \circ \iota_k^{-1} \in \s{M}^c$. With a mild abuse of notation we can then treat $\theta^c$ as a functional on $\s{M}_k^c$ as well via $Q \mapsto \theta^c(Q \circ \iota_k^{-1})$.

Second, we assume that there exists a function $\xi_k : \s{O}_k^c \to \s{O}$ such that the distribution of $\xi_k(O_{k}^c)$ under $P_k^c$ equals the distribution $P$ of the observed data, i.e., $P_k^c \circ \xi_k^{-1} = P$.
This is often called a \emph{consistency} assumption in causal inference. Consistency ensures that the distribution of the observed data can be recovered from the distribution of the causal data.

Finally, the key element of an identification strategy is that it yields an identifying functional $\psi_k$. Formally, we assume there exists $\psi_k : \s{M} \to \d{R}$ such that $\theta^c(Q) = \psi_k(Q \circ \xi_k^{-1})$ for every $Q \in \s{M}_k^c$. As a result, $\theta^c(P_k^c) = \psi_k(P_k^c \circ \xi_k^{-1}) = \psi_k(P)$, so that the causal parameter of interest $\theta^c$ can be recovered from the distribution of the observed data. We then say that $\theta^c$ is \emph{identified} in the distribution of the observed data under $\s{M}_k^c$. We emphasize that the causal assumptions encoded in $\s{M}_k^c$ are crucial for achieving identification; if $\s{M}_k^c$ is insufficiently restricted, then there may be elements $Q \in \s{M}_k^c$ for which $\theta^c(Q) \neq  \psi_k(Q \circ \xi_k^{-1})$, so that the observed-data parameter $\psi_k$ does not necessarily give any information about the causal parameter $\theta^c$. If the conditions encoded in $\s{M}_k^c$ hold, then the observed data $O_1, \dotsc, O_n$ drawn IID from $P = P_k^c \circ \xi_k^{-1}$ can be used to draw statistical inference about $\theta^c$ via $\psi_k$. For ease of notation, in the rest of the paper we denote $\psi_{k,P} := \psi_k(P)$ for $P \in \s{M}$.
\newpage

\section{Proofs of theorems}\label{app:proof}

\begin{proof}[\bfseries{Proof of \Cref{lem:gradient_Hessian_properties}}]
Let $\mathcal Z_{\bs\theta}:=\{k:\theta_k=0\}$ and $J_{\bs\theta}:=|\mathcal Z_{\bs\theta}|$. Recall that $h^{(J)}(\bs\theta)
= \sum_{S\in\mathcal C_J}\prod_{j\in S}\theta_j^2$. Then, for each $k\in\{1,\dotsc,K\}$, the derivative is
\[
\frac{\partial}{\partial \theta_k}h^{(J)}(\bs \theta)
=
2\theta_k\sum_{\substack{S\in\mathcal C_J\\ k\in S}}\prod_{j\in S\setminus\{k\}}\theta_j^2
=
2\theta_k\sum_{S\in\mathcal C_{J,-k}}\prod_{j\in S}\theta_j^2,
\]
where $\mathcal C_{J,-k}$ is the collection of subsets of $\{1,\dotsc,K\}\setminus\{k\}$ of size $K-J$.
Turning to the Hessian, we separate two cases, $J<K$ and $J=K$. If $J<K$, then the diagonal entries of $\bs H^{(J)}(\bs\theta)$ are
\[
H_{kk}^{(J)}(\bs{\theta})
=
\frac{\partial^2}{\partial \theta_{k}^2}h^{(J)}(\bs\theta)
=
2\sum_{S\in\mathcal C_{J,-k}}\prod_{j\in S}\theta_{j}^2.
\] For the off-diagonal entries, if $K \geq 3$, then for $k\neq \ell$,
\[
H_{k\ell}^{(J)}(\bs{\theta})
=
\frac{\partial^2}{\partial \theta_{k}\partial \theta_{\ell}}h^{(J)}(\bs\theta)
=
4\theta_{k}\theta_{\ell}
\sum_{\substack{S\in\mathcal C_J\\ k,\ell\in S}}
\prod_{j\in S\setminus\{k,\ell\}}\theta_{j}^2.
\] If $K = 2$  and $J =1$, then $H_{12}^{(J)}(\bs{\theta}) = 4 \theta_1 \theta_2$. If $J=K$, then $h^{(K)}(\bs\theta)=\sum_{j=1}^K\theta_j^2$,
so $H_{kk}^{(K)}(\bs\theta)=2$ and $H_{k\ell}^{(K)}(\bs\theta)=0$ for $k\neq \ell$.

When $J>J_{\bs\theta}$, $K-J+1\le K-J_{\bs\theta}$, so there is at least one $S_0\in\mathcal C_J$ that consists entirely of indices from $\mathcal{Z}_{\bs\theta}^c$. We then have 
$h^{(J)}(\bs{\theta}) = \sum_{S \in \mathcal C_J} \prod_{j \in S} \theta_j^2 \geq  \prod_{j \in S_0} \theta_j^2 >0$. For the gradient, if $k\in\mathcal Z_{\bs\theta}$, then $\theta_k=0$, and hence $\frac{\partial}{\partial \theta_k}h^{(J)}(\bs\theta)=0$. If $k\in\mathcal Z_{\bs\theta}^c$, then $J>J_{\bs\theta}$ implies $K-J\le K-J_{\bs\theta}-1=|\mathcal Z_{\bs\theta}^c|-1$. Thus there exists at least one subset $S\in\mathcal C_{J,-k}$ consisting entirely of indices from $\mathcal Z_{\bs\theta}^c\setminus\{k\}$. Therefore $\sum_{S\in\mathcal C_{J,-k}}\prod_{j\in S}\theta_j^2>0$, and since $\theta_k\neq0$, $\frac{\partial}{\partial \theta_k}h^{(J)}(\bs\theta)\neq0$. Thus, when $J>J_{\bs\theta}$, the gradient is zero on $\mathcal Z_{\bs\theta}$ and nonzero on $\mathcal Z_{\bs\theta}^c$. For the diagonal Hessian entries, for any $k\in\{1,\dotsc,K\}$, the inequality $K-J\le K-J_{\bs\theta}-1<|\mathcal Z_{\bs\theta}^c|$ implies that there exists a subset $S\in\mathcal C_{J,-k}$ containing no zero coordinate. If $k\in\mathcal Z_{\bs\theta}^c$, this subset can be chosen from $\mathcal Z_{\bs\theta}^c\setminus\{k\}$, and if $k\in\mathcal Z_{\bs\theta}$, it can be chosen from $\mathcal Z_{\bs\theta}^c$. Therefore, $H_{kk}^{(J)}(\bs\theta) > 0$  for every $k$. For the off-diagonal Hessian entries, if $J=K$, then $H_{k\ell}^{(J)}(\bs\theta)=0$ for all $k\neq\ell$. When $J<K$, if either $k\in\mathcal Z_{\bs\theta}$ or $\ell\in\mathcal Z_{\bs\theta}$, then the prefactor $\theta_k\theta_\ell$ equals zero, and hence $H_{k\ell}^{(J)}(\bs\theta)=0$. If $k,\ell\in\mathcal Z_{\bs\theta}^c$, then $K-J-1\le K-J_{\bs\theta}-2=|\mathcal Z_{\bs\theta}^c|-2$. Hence there exists at least one subset $S\in\mathcal C_J$ with $k,\ell\in S$ such that $S\setminus\{k,\ell\}\subseteq\mathcal Z_{\bs\theta}^c\setminus\{k,\ell\}$. Therefore, $\sum_{\substack{S\in\mathcal C_J\\ k,\ell\in S}} \prod_{j\in S\setminus\{k,\ell\}}\theta_j^2>0$. Since $\theta_k\theta_\ell\neq0$, this gives $H_{k\ell}^{(J)}(\bs\theta)\neq0$. Thus, when \(J>J_{\bs\theta}\) and \(J<K\), the off-diagonal Hessian entries are zero if at least one index is in \(\mathcal Z_{\bs\theta}\), and are nonzero when both indices are in \(\mathcal Z_{\bs\theta}^c\).

Now suppose that $J\le J_{\bs\theta}$, $K-J+1\ge K-J_{\bs\theta}+1$, so every subset $S\in\mathcal C_J$ must contain at least one index in $\mathcal Z_{\bs\theta}$.  Hence, $\prod_{j\in S}\theta_j^2=0$ for every $S\in\mathcal C_J$, so $h^{(J)}(\bs{\theta})=0$. For the derivative, if $k\in\mathcal Z_{\bs\theta}$, then $\theta_{k}=0$, so $\frac{\partial}{\partial \theta_k}h^{(J)}(\bs{\theta})=0$. If $k \in Z_{\bs\theta}^c$, then since $J \leq J_{\bs\theta}$, every $S\in\mathcal C_{J,-k}$ must still contain at least one index in $\mathcal Z_{\bs\theta}$, so $\frac{\partial}{\partial \theta_k}h^{(J)}(\bs{\theta})=0$. Therefore, $\nabla h^{(J)}(\bs{\theta})=\bs 0$. 
Finally, for the Hessian, if $J < J_{\bs\theta}$, then every subset $S\in\mathcal C_{J,-k}$ contains at least one index in $\mathcal Z_{\bs\theta}$, so $H_{kk}^{(J)}(\bs{\theta})=0$ for every $k$. If $J = J_{\bs\theta}$ and $k\in\mathcal Z_{\bs\theta}^c$, then every subset $S\in\mathcal C_{J,-k}$ contains at least one index in $\mathcal Z_{\bs\theta}$, so again $H_{kk}^{(J)}(\bs{\theta})=0$. If $J = J_{\bs\theta}$ and $k\in\mathcal Z_{\bs\theta}$, then there is exactly one subset in $\mathcal C_{J,-k}$  consisting entirely of indices from $\mathcal Z_{\bs\theta}^c$ and it includes all indices in $\mathcal Z_{\bs\theta}^c$, so $H_{kk}^{(J)}(\bs{\theta}) =2\prod_{j\in \mathcal Z_{\bs\theta}^c}\theta_{j}^2$. 
For the off-diagonal entries, clearly if $\theta_k = 0$ or $\theta_\ell = 0$ then $H_{k\ell}^{(J)}(\bs{\theta}) = 0$. If $\theta_k \neq 0$ and $\theta_\ell \neq 0$, then since $J \leq J_{\bs\theta}$, every subset $S\in\mathcal C_J$ contains at least one index in $\mathcal Z_{\bs\theta}$, so that $\prod_{j\in S\setminus\{k,\ell\}}\theta_{j}^2 = 0$ for all $S\in\mathcal C_J$. Hence, $H_{k\ell}^{(J)}(\bs{\theta}) = 0$ in either case.

Putting it together, if $J < J_{\bs\theta}$, then $\bs H^{(J)}(\bs\theta) =\bs 0$, and if $J=J_{\bs\theta}$, then the only non-zero elements of $\bs H^{(J)}(\bs\theta)$ are diagonal elements with indices in $\mathcal{Z}_{\bs\theta}$, and the derivative for these is  $2 \prod_{j\in \mathcal Z_{\bs\theta}^c}\theta_{j}^2$, which we can write as $\bs H^{(J)}(\bs\theta) = 2 \left[\prod_{j\in \mathcal Z_{\bs\theta}^c}\theta_{j}^2\right] \n{diag}(\bs\gamma)$, where $\gamma_k=1$ if $k\in\mathcal Z_{\bs\theta}$ and $\gamma_k=0$ otherwise.
\end{proof}

\begin{proof}[\bfseries{Proof of \Cref{lem:critical_value_consistency}}]
We recall that $\| \cdot \|_{\n{op}}$ denotes the operator norm of a matrix. We also use $\| \cdot \|_\infty$ as the element-wise supremum norm of a matrix. We first show that $\|\bs A_n^{(J)}-\bs A_P^{(J)}\|_{\mathrm{op}}=\fasterthan(1)$. We have
\begin{align*}
\bs A_n^{(J)}-\bs A_P^{(J)}
&=
\bs\Omega_n^{1/2}
\bs H^{(J)}(\bs\theta_n)
\bs\Omega_n^{1/2}
-
\bs\Omega_P^{1/2}
\bs H^{(J)}(\bs\theta_P)
\bs\Omega_P^{1/2}
\\
&=
\{\bs\Omega_n^{1/2}-\bs\Omega_P^{1/2}\}
\bs H^{(J)}(\bs\theta_n)
\bs\Omega_n^{1/2}+
\bs\Omega_P^{1/2}
\{\bs H^{(J)}(\bs\theta_n)-\bs H^{(J)}(\bs\theta_P)\}
\bs\Omega_n^{1/2} +
\bs\Omega_P^{1/2}
\bs H^{(J)}(\bs\theta_P)
\{\bs\Omega_n^{1/2}-\bs\Omega_P^{1/2}\}.
\end{align*}
Therefore, by the triangle inequality and submultiplicativity of the
operator norm,
\[
\begin{aligned}
\|\bs A_n^{(J)}-\bs A_P^{(J)}\|_{\mathrm{op}}
&\le
\|\bs\Omega_n^{1/2}-\bs\Omega_P^{1/2}\|_{\mathrm{op}}
\|\bs H^{(J)}(\bs\theta_n)\|_{\mathrm{op}}
\|\bs\Omega_n^{1/2}\|_{\mathrm{op}} +
\|\bs\Omega_P^{1/2}\|_{\mathrm{op}}
\|\bs H^{(J)}(\bs\theta_n)-\bs H^{(J)}(\bs\theta_P)\|_{\mathrm{op}}
\|\bs\Omega_n^{1/2}\|_{\mathrm{op}}
\\
&\qquad+
\|\bs\Omega_P^{1/2}\|_{\mathrm{op}}
\|\bs H^{(J)}(\bs\theta_P)\|_{\mathrm{op}}
\|\bs\Omega_n^{1/2}-\bs\Omega_P^{1/2}\|_{\mathrm{op}}.
\end{aligned}
\]
Since $\bs\Sigma_{n} \inprob \bs\Sigma_{P}$, $\bs\Omega_n=\bs D_n^{-1}\bs\Sigma_n\bs D_n^{-1} \inprob \bs\Omega_P=\bs D_P^{-1}\bs\Sigma_P\bs D_P^{-1}$ and thus $\|\bs\Omega_n-\bs\Omega_P\|_\infty = \fasterthan(1)$, which implies that $\|\bs\Omega_n-\bs\Omega_P\|_{\mathrm{op}} = \fasterthan(1)$ as well.
Since $\bs\Omega_n$ and $\bs\Omega_P$ are symmetric positive
semidefinite,  $\|\bs\Omega_n^{1/2}-\bs\Omega_P^{1/2}\|_{\mathrm{op}}
\le
\|\bs\Omega_n-\bs\Omega_P\|_{\mathrm{op}}^{1/2}$ \citep{bhatia2013matrix}.
Hence, $\|\bs\Omega_n^{1/2}-\bs\Omega_P^{1/2}\|_{\mathrm{op}}=\fasterthan(1)$. Since $\bs\theta_n\inprob\bs\theta_P$ and $\bs H^{(J)}$ is continuous, $\|\bs H^{(J)}(\bs\theta_n)-\bs H^{(J)}(\bs\theta_P)\|_{\infty} = \fasterthan(1)$, and hence $\|\bs H^{(J)}(\bs\theta_n)-\bs H^{(J)}(\bs\theta_P)\|_{\mathrm{op}} = \fasterthan(1)$ as well.
Finally, we note that  $\|\bs\Omega_P^{1/2}\|_{\mathrm{op}} <\infty$ and  $\|\bs H^{(J)}(\bs \theta_P)\|_{\mathrm{op}} < \infty$ because all elements of these matrices are finite, which implies that $\|\bs\Omega_n^{1/2}\|_{\mathrm{op}}=\bounded(1)$, and $\|\bs H^{(J)}(\bs\theta_n)\|_{\mathrm{op}}=\bounded(1)$. Hence, each term in the upper bound for
$\|\bs A_n^{(J)}-\bs A_P^{(J)}\|_{\mathrm{op}}$ is $\fasterthan(1)$, so $\|\bs A_n^{(J)}-\bs A_P^{(J)}\|_{\mathrm{op}}=\fasterthan(1)$.

Let $\lambda_{1,n}^{(J)},\dotsc,\lambda_{K,n}^{(J)}$ and
$\lambda_{1,P}^{(J)},\dotsc,\lambda_{K,P}^{(J)}$ be the eigenvalues of
$\bs A_n^{(J)}$ and $\bs A_P^{(J)}$, respectively, ordered in the same way.
By Weyl's perturbation theorem \citep{tropp2022acm},
$\max_{1\le k\le K}
|\lambda_{k,n}^{(J)}-\lambda_{k,P}^{(J)}|
\le
\|\bs A_n^{(J)}-\bs A_P^{(J)}\|_{\mathrm{op}}$.
Therefore, $\lambda_{k,n}^{(J)} \inprob \lambda_{k,P}^{(J)}$ for each $k$, so  $\frac{1}{2}\sum_{k=1}^K \lambda_{k,n}^{(J)}Z_k^2
\inprob
\frac{1}{2}\sum_{k=1}^K \lambda_{k,P}^{(J)}Z_k^2$ as well.
If $\bs\lambda_P^{(J)}\neq\bs 0$, 
then the distribution of $\frac{1}{2}\sum_{k=1}^K \lambda_{k,P}^{(J)}Z_k^2$ is continuous and strictly increasing on the interior of its support, so that $c_{J,n,q}\inprob c_{J,P,q}$ for every fixed $q \in (0,1)$. If $\bs\lambda_P^{(J)}=\bs 0$, then $c_{J,P,q}=0$. Moreover,
$\left|
\frac12\sum_{k=1}^K\lambda_{k,n}^{(J)}Z_k^2
\right|
\leq
\frac12\|\bs\lambda_n^{(J)}\|_\infty
\sum_{k=1}^K Z_k^2$.
Therefore, $-\frac12\|\bs\lambda_n^{(J)}\|_\infty c_{\chi_K^2,1-q}
\leq c_{J,n,q}
\leq
\frac12\|\bs\lambda_n^{(J)}\|_\infty c_{\chi_K^2,q}$,
where $c_{\chi_K^2,u}$ denotes the $u$-quantile of a
$\chi_K^2$ distribution. Since
$\|\bs\lambda_n^{(J)}\|_\infty=o_P(1)$ and both chi-square
quantiles are finite for fixed $q\in(0,1)$, both bounds
converge in probability to zero. Thus,
$c_{J,n,q}\inprob 0=c_{J,P,q}$.

\end{proof}

\begin{proof}[\bfseries{Proof of \Cref{thm:fixed_test_size}}]
Let $\bs D_P:=\mathrm{diag}(\sigma_{1,P},\dotsc,\sigma_{K,P})$ and $\bs D_n:=\mathrm{diag}(\sigma_{1,n},\dotsc,\sigma_{K,n})$ where $\sigma_{k,n}^2:=\Sigma_{n,kk} = \mathbb P_n(\phi_{k,n}^2)$. Let $\theta_{k,P}:=\psi_{k,P}/\sigma_{k,P}$ and $\theta_{k,n}:=\psi_{k,n}/\sigma_{k,n}$. Let $\bs\theta_P=(\theta_{1,P},\dotsc,\theta_{K,P})'= \bs D^{-1}_P\bs\psi_P$ and $\bs\theta_n=(\theta_{1,n},\dotsc,\theta_{K,n})' = \bs D^{-1}_n\bs\psi_n$. Let $\mathcal Z:=\{k:\theta_{k,P}=0\}$ and $\mathcal Z^c := \{k:\theta_{k,P} \neq 0\}$. Then $J_P=|\mathcal Z|$. Define $\bs\Omega_P:=\bs D_P^{-1}\bs\Sigma_P\bs D_P^{-1}$. Since $J \leq J_P$ and $\bs{D}_n^{-1} \bs\psi_P$ has the same zero elements as $\bs\psi_P$, by Lemma~\ref{lem:gradient_Hessian_properties}, $h^{(J)}(\bs{D}_n^{-1} \bs\psi_P)=0$ and $\nabla h^{(J)}(\bs{D}_n^{-1} \bs\psi_P)=\bs 0$.

We now use these facts and asymptotic linearity of $\bs\psi_n$ to derive the asymptotic distribution of $T_n^{(J)}$. By asymptotic linearity of $\bs\psi_n$ and since $P \bs\phi_P = \bs 0$, we have 
\[\bs{D}_n^{-1}[\bs\psi_n - \bs\psi_P] = [\bs{D}_n^{-1} \bs D_P] \bs D_P^{-1} [\bs\psi_n - \bs\psi_P] = [ \bs{I} + \fasterthan(1)] \left[ \bs{D}_P^{-1} \d{P}_n \bs\phi_P + \fasterthan(n^{-1/2}) \right]  =  \bs{D}_P^{-1} \d{P}_n\bs\phi_P + \fasterthan(n^{-1/2}).\]
A second-order Taylor expansion of $h^{(J)}( \bs{D}_n^{-1} \bs\psi_n)$ about $\bs{D}_n^{-1} \bs\psi_P$ now gives
\begin{align*}
     h^{(J)}( \bs{D}_n^{-1} \bs\psi_n) &= h^{(J)}(\bs{D}_n^{-1} \bs\psi_P)
+\nabla h^{(J)}(\bs{D}_n^{-1} \bs\psi_P)'\bs{D}_n^{-1} \left[\bs\psi_n-\bs\psi_P\right]\\
& \qquad +\tfrac{1}{2} \left[\bs\psi_n-\bs\psi_P\right]'  \bs{D}_n^{-1} \bs H^{(J)}(\bs{D}_n^{-1} \bs\psi_P)\bs{D}_n^{-1}\left[\bs\psi_n-\bs\psi_P\right] +R_n\\
&= \tfrac{1}{2} \left[\bs{D}_P^{-1} \d{P}_n \bs\phi_P + \fasterthan(n^{-1/2}) \right]'  \bs H^{(J)}(\bs{D}_n^{-1} \bs\psi_P)\left[\bs{D}_P^{-1} \d{P}_n \bs\phi_P + \fasterthan(n^{-1/2})\right] + R_n \\
&= \tfrac{1}{2} \left[\bs{D}_P^{-1} \d{P}_n \ \bs\phi_P \right]'  \bs H^{(J)}(\bs{D}_n^{-1} \bs\psi_P) \left[\bs{D}_P^{-1} \d{P}_n  \bs\phi_P \right] + R_n + \fasterthan(n^{-1}) \\
&= \tfrac{1}{2} \left[\bs{D}_P^{-1}\d{P}_n  \bs\phi_P \right]'  \bs H^{(J)}(\bs\theta_P) \left[\bs{D}_P^{-1}\d{P}_n  \bs\phi_P \right] + R_n + \fasterthan(n^{-1})
\end{align*}
where $\bs H^{(J)}=\nabla^2h^{(J)}$, and the last equality is obtained by the continuity of $\bs H^{(J)}$. The remainder satisfies $R_n=O_P\left(\|\bs D_n^{-1}\left[\bs\psi_n-\bs\psi_P\right]\|^3\right)$. Since $\bs\psi_n-\bs\psi_P=\bounded(n^{-1/2})$, it follows that $R_n=\fasterthan(n^{-1})$. Therefore,
\[
T_n^{(J)} = nh^{(J)}( \bs{D}_n^{-1} \bs\psi_n)
=
\frac{n}{2} \left[\bs{D}_P^{-1} \d{P}_n  \bs\phi_P \right]'  \bs H^{(J)}(\bs\theta_P) \left[\bs{D}_P^{-1} \d{P}_n  \bs\phi_P \right] 
+\fasterthan(1) =\tfrac{1}{2}\bs Z_n' \bs H^{(J)}(\bs\theta_P) \bs Z_n + \fasterthan(1),
\]
where $\bs Z_n:=n^{1/2}\left[\bs{D}_P^{-1} \d{P}_n \bs\phi_P \right] \indist \bs Z$ for $\bs Z\sim N_K(\bs 0,\bs\Omega_P)$. By the continuous mapping theorem, we now have
\[
T_n^{(J)} = n h^{(J)}(\bs\theta_n)
\indist \tfrac{1}{2}\bs Z' \bs H^{(J)}(\bs\theta_P) \bs Z.
\]
Because $\bs{\Omega}_P$ is symmetric positive semidefinite, there exists a unique positive semidefinite matrix
$\bs{\Omega}_P^{1/2}$ such that $\bs{\Omega}_P^{1/2}\bs{\Omega}_P^{1/2}=\bs{\Omega}_P$.
Write $\bs{Z}= \bs{\Omega}_P^{1/2}\bs{\varepsilon}$ with $\bs{\varepsilon}\sim N_K(\bs{0},\bs{I})$. Then 
\[
\bs{Z}' \bs H^{(J)}(\bs\theta_P) \bs{Z}=
\left[\bs{\Omega}_P^{1/2}\bs{\varepsilon}\right]'  \bs H^{(J)}(\bs\theta_P) \left[\bs{\Omega}_P^{1/2}\bs{\varepsilon}\right]
=\bs{\varepsilon}'\left[\bs{\Omega}_P^{1/2} \bs H^{(J)}(\bs\theta_P)  \bs{\Omega}_P^{1/2}\right]\bs{\varepsilon} = \bs{\varepsilon}' \bs{A}_P^{(J)}\bs{\varepsilon}.
\]
where $\bs{A}_P^{(J)}:=\bs{\Omega}_P^{1/2}\bs H^{(J)}(\bs\theta_P) \bs{\Omega}_P^{1/2}$ is a symmetric matrix.
Let $\bs{A}_P^{(J)}=\bs{P}\bs{\Lambda}\bs{P}'$ be its spectral decomposition,
where $\bs{\Lambda}=\mathrm{diag}(\lambda_{1,P}^{(J)},\dotsc,\lambda_{K,P}^{(J)})$ collects the eigenvalues of $\bs{A}_P^{(J)}$, $\bs{P}$ is an orthonormal matrix such that $\bs{P}'\bs{P}=\bs{I}$, and the columns of $\bs{P}$ are eigenvectors $\bs p_{k,P}$ satisfying $\bs{A}_P^{(J)}\bs p_{k,P}=\lambda_{k,P}^{(J)} \bs p_{k,P}$.
Let $\bs{\eta}:=\bs{P}'\bs{\varepsilon}$.
Since $\bs{P}$ is orthonormal and $\bs{\varepsilon}\sim N_K(\bs{0},\bs{I})$, we still have $\bs{\eta}\sim N_K(\bs{0},\bs{I})$,
and its coordinates $\eta_1,\dotsc,\eta_K$ are independent standard Normals. Thus,
\[
\bs{Z}' \bs H^{(J)}(\bs\theta_P) \bs{Z} = \bs{\varepsilon}' \bs{P}\bs{\Lambda}\bs{P}' \bs{\varepsilon}= \bs{\eta}' \bs{\Lambda}\bs{\eta}
=\sum_{k=1}^K \lambda_{k,P}^{(J)} \eta_k^2 =  \sum_{k=1}^K \lambda_{k,P}^{(J)} \chi_{1,k}^2.
\]
where $\chi_{1,1}^2,\dotsc,\chi_{1,K}^2$ are independent $\chi_1^2$ random variables.

Finally, we show that this limit distribution is non-degenerate, i.e., at least one $\lambda_{k,P}^{(J)} > 0$, if and only if $J = J_P$. 
By Lemma~\ref{lem:gradient_Hessian_properties},  if $J < J_P$, then $\bs H^{(J)}(\bs\theta_P) =\bs 0$,
so $\lambda_{k,P}^{(J)}=0$ for all $k$ and the limiting distribution degenerates at 0. If $J = J_P$, then $\bs H^{(J)}(\bs\theta_P)$ is a diagonal matrix with exactly $J_P$ strictly positive diagonal entries
and all remaining entries zero. Thus,
$\bs H^{(J)}(\bs\theta_P)$ and
$\bs A_P^{(J)}$ are positive semidefinite. Moreover, since
$\Omega_{P,kk}=1$ for every $k$, $\operatorname{tr}\!\left[\bs A_P^{(J)}\right]
=
\operatorname{tr}\!\left[
\bs H^{(J)}(\bs\theta_P)\bs\Omega_P
\right]
=
\operatorname{tr}\!\left[\bs H^{(J)}(\bs\theta_P)\right]
>0$.
Therefore, at least one $\lambda_{k,P}^{(J)}>0$. Since $c_{J,n,1-\alpha} \inprob c_{J,P,1-\alpha}$ by Lemma~\ref{lem:critical_value_consistency}, and the limit distribution is absolutely continuous, it follows that $P \left( T_n^{(J)} > c_{J, n, 1-\alpha} \right) \longrightarrow \alpha.$

\end{proof}

\begin{proof}[\bfseries{Proof of \Cref{thm:fixed_test_power}}]
Since $J_P < J$, by Lemma~\ref{lem:gradient_Hessian_properties}, $h^{(J)}(\bs\theta_P) > 0$. Now since $\psi_{k,n} \inprob \psi_{k,P}$ and $\sigma_{k,n} \inprob \sigma_{k,P} \in (0, \infty)$ by assumption and the continuous mapping theorem,
\[\sum_{S \in \mathcal{C}_J} \prod_{k \in S} \left[\frac{\psi_{k,n}}{\sigma_{k,n}}\right]^2  \inprob \sum_{S \in \mathcal{C}_J} \prod_{k \in S} \left[\frac{\psi_{k,P}}{\sigma_{k,P}}\right]^2 = h^{(J)}(\bs\theta_P) > 0.\]
Therefore, $T_n^{(J)} \inprob +\infty$. Hence, since $c_{J,n,1-\alpha} = \bounded(1)$, $P\left(T_n^{(J)} >c_{J,n,1-\alpha} \right) \longrightarrow 1$.
\end{proof}

\begin{proof}[\bfseries{Proof of \Cref{thm:fixed_local_power}}]
By Lemma 3.11.11 of \cite{van2023weak}, the differentiability in quadratic mean condition implies that $Ph = 0$, $Ph^2 < \infty$, and $P_n^n$ is contiguous to $P^n$. Therefore, statistics that converge in probability under $P$ converge in probability to the same limit under $P_n$ by Le Cam's first lemma. Hence, since $\bs\psi_n - \bs\psi_P= \d{P}_n \bs\phi_P + \fasterthan(n^{-1/2})$ by assumption, $\bs\psi_n - \bs\psi_P= \d{P}_n \bs\phi_P + o_{P_n}(n^{-1/2})$ as well. Hence, by Theorem 3.11.12 of \cite{van2023weak}, since $\sigma_{k,P} < \infty$ for each $k$, $n^{1/2} \left[ \bs\psi_n - \bs\psi_P \right]$ converges in distribution under $P_n$ to $N_K\left( P[ \bs\phi_P h], \bs\Sigma_P \right)$. Since $\sigma_{k,n} \inprob \sigma_{k,P}$ for each $k$ by assumption, $\bs{D}_n^{-1}$ converges in probability under $P_n$ to $\bs{D}_P^{-1}$, so that $n^{1/2} \bs{D}_n^{-1} \left[ \bs\psi_n - \bs\psi_P \right]$ converges in distribution under $P_n$ to $N_K\left( \bs\delta, \bs\Omega_P \right)$.

Since $J =  J_P$, by Lemma~\ref{lem:gradient_Hessian_properties},  we have $h^{(J)}(\bs{D}_n^{-1} \bs\psi_P)=0$ and $\nabla h^{(J)}(\bs{D}_n^{-1} \bs\psi_P)=\bs 0$. A second-order Taylor expansion of $h^{(J)}$ about $\bs{D}_n^{-1} \bs\psi_P$ then gives
\begin{align*}
     h^{(J)}( \bs{D}_n^{-1} \bs\psi_n) &= h^{(J)}(\bs{D}_n^{-1} \bs\psi_P)
+\nabla h^{(J)}(\bs{D}_n^{-1} \bs\psi_P)'\bs{D}_n^{-1} \left[\bs\psi_n-\bs\psi_P\right]\\
& \qquad +\frac{1}{2} \left[\bs\psi_n-\bs\psi_P\right]'  \bs{D}_n^{-1} \bs H^{(J)}(\bs{D}_n^{-1} \bs\psi_P)\bs{D}_n^{-1}\left[\bs\psi_n-\bs\psi_P\right] +R_n,
\end{align*}
where $\bs H^{(J)}=\nabla^2h^{(J)}$ and $R_n$ is a remainder term satisfying $R_n = O_{P_n}\left(\|\bs D_n^{-1}\left[\bs\psi_n-\bs\psi_P\right]\|^3\right)$. Since $\bs D_n^{-1}\left[\bs\psi_n-\bs\psi_P\right]=O_{P_n}(n^{-1/2})$, it follows that $R_n=O_{P_n}(n^{-3/2})$. Hence,
\[ T_n^{(J)} = n h^{(J)}( \bs{D}_n^{-1} \bs\psi_n) = \frac{1}{2} \left\{n^{1/2} \bs{D}_n^{-1} \left[\bs\psi_n-\bs\psi_P\right]\right\}' \bs H^{(J)}(\bs{D}_n^{-1} \bs\psi_P)\left\{n^{1/2} \bs{D}_n^{-1} \left[\bs\psi_n-\bs\psi_P\right]\right\} + o_{P_n}(1).\]
By continuity of $\bs H^{(J)}$, $\bs H^{(J)}(\bs{D}_n^{-1} \bs\psi_P) \inprob \bs H^{(J)}(\bs\theta_P)$, so by contiguity of $P_n$ relative to $P$, $\bs H^{(J)}(\bs{D}_n^{-1} \bs\psi_P)\overset{\rm{P}_n}{\longrightarrow} \bs H^{(J)}(\bs\theta_P)$ as well. 
Hence, $T_n^{(J)}$ converges in distribution under $P_n$ to $\frac{1}{2}\left[\bs Z + \bs \delta\right]'\bs H^{(J)}(\bs\theta_P) \left[\bs Z + \bs \delta \right]$,  where $\bs Z \sim N_K(0, \bs\Omega_P)$.

By Lemma~\ref{lem:gradient_Hessian_properties}, $\bs H^{(J_P)}(\bs\theta_P) = 2 \tau_P \n{diag}(\bs\gamma_P)$, where $\gamma_{k,P} = \mathbf{1}(\psi_{k,P} = 0)$. We let $\bs{Z}_\mathcal{Z}$ and $\bs\delta_\mathcal{Z}$ be the sub-vectors of $\bs{Z}$ and $\bs\delta$, respectively, whose indices are in $\mathcal{Z}$, and we note that $\bs{Z}_\mathcal{Z} \sim N_{J_P}(\bs0,\bs\Omega_{P,\mathcal{Z}\mathcal{Z}})$. We then have
\[
\frac{1}{2}\left[\bs Z + \bs \delta\right]'\bs H^{(J)}(\bs\theta_P) \left[\bs Z + \bs \delta \right] = \frac{1}{2}\left[\bs Z_\mathcal Z+\bs\delta_{\mathcal Z}\right]' \left[2\tau_P\bs I_{J_P}\right] \left[\bs Z_\mathcal Z+\bs\delta_{\mathcal Z}\right]
=
\tau_P\|\bs Z_\mathcal Z+\bs\delta_{\mathcal Z}\|^2.
\]
We note that this analysis with $\bs\delta = \bs{0}$ gives an alternative derivation of the form of the limit distribution of $T_{n}^{(J)}$ under the null when $J = J_P$. 
The limit distribution under the null can be written as  $\tau_P\|\bs Z_\mathcal Z\|^2$. By Lemma~\ref{lem:critical_value_consistency} and contiguity, $c_{J_P,n,1-\alpha}$ converges in probability under $P_n$ to the $[1-\alpha]$ quantile of this limit distribution, $c_{J_P, P, 1-\alpha}$, which satisfies
\[\alpha =  P\left(\tau_P\|\bs Z_\mathcal Z\|^2 >   c_{J_P, P, 1-\alpha} \right). \]
Hence, since $\bs\delta_{\mathcal Z} \neq \bs{0}$,
\begin{align*}
\lim_{n\to\infty} P_n\left(T^{(J_{P})}_{n}>c_{J_P,n,1-\alpha}\right)
&=
P\left(\tau_P\|\bs Z_\mathcal Z+\bs\delta_{\mathcal Z}\|^2 >c_{J_P, P, 1-\alpha}\right) > P\left(\tau_P\|\bs Z_\mathcal Z\|^2 >   c_{J_P, P, 1-\alpha} \right) = \alpha.
\end{align*}
To derive a form of the limit of the local power in terms of weighted non-central chi-squared random variables, let $\bs\Omega_{P,\mathcal Z \mathcal Z}=\bs P_J\bs\eta_J\bs P_J'$ be an eigendecomposition with $\bs P_J$ orthonormal and $\bs\eta_J=\n{diag}(\eta_{1,P},\dotsc,\eta_{J_P,P})$. 
We can then write $\bs Z_\mathcal Z=\bs P_J\bs\eta_J^{1/2}\bs{U}_\mathcal Z$, where $\bs{U}_\mathcal Z \sim N_{J_P}(\bs0,\bs I)$. Let $\bs d:=\bs P_J'\bs\delta_{\mathcal Z}$. Then
\[
\|\bs Z_\mathcal Z+\bs\delta_{\mathcal Z}\|^2
=
\|\bs\eta_J^{1/2}\bs{U}_\mathcal Z+\bs d\|^2
=
\sum_{k=1}^{J_P}\left[\eta_{k,P}^{1/2}U_k+d_k\right]^2.
\]
Since $\bs\Omega_{P,\mathcal Z \mathcal Z}$ is positive definite by assumption, $\eta_{k,P}>0$ for all $k$. Thus,
\[
\left[\eta_{k,P}^{1/2}U_k+d_k\right]^2
=
\eta_{k,P}\left[U_k+\eta_{k,P}^{-1/2}d_k\right]^2
\overset{d}{=}
\eta_{k,P}\chi^2_{1,k}(\kappa_k),
\]
where the noncentrality parameter $\kappa_k$ is $\kappa_k:=d_k^2 / \eta_{k,P}$. If the indices are ordered so that $\mathcal{Z} = (1,2, \dotsc, J_P)$, then it holds that $\eta_{j,P} = \lambda_{j,P}^{(J)} / [2\tau_P]$. Therefore, $T_n^{(J)}$ converges in distribution under $P_n$ to
\[\tau_P\sum_{k=1}^{J_P}\eta_{k,P}\chi^2_{1,k}(\kappa_k) = \tfrac{1}{2}\sum_{k=1}^{J_P}\lambda_{k,P}^{(J)}\chi^2_{1,k}(\kappa_k)\]
for $\kappa_k = 2\tau_P d_k^2 / \lambda_{k,P}^{(J)}$.

\end{proof}

\begin{proof}[\bfseries{Proof of \Cref{lem:order_Tn2}}]

Let $\mathcal Z:=\{k:\psi_{k,P}=0\}$, the set of indices of the zero functionals, and $\mathcal Z^c:=\{k:\psi_{k,P} \neq 0\}$, the set of indices of the non-zero functionals. We note that for each $k \in \mathcal{Z}$, since $n^{1/2}\psi_{k,n}  \indist N(0, \sigma_{k,P}^2)$ and $\sigma_{k,P} > 0$, $\psi_{k,n} \asymp_P n^{-1/2}$. Furthermore, since $\sigma_{k,n} \inprob \sigma_{k,P}$, by Slutsky's theorem, $\frac{\psi_{k,n}}{\sigma_{k,n}} \asymp_P n^{-1/2}$. For each $k \in \mathcal{Z}^c$, we have $\frac{\psi_{k,n}}{\sigma_{k,n}} \asymp_P 1$. 

For any $S \subseteq \{1, \dotsc, K\}$ we write
\begin{align*}
    \prod_{j \in S} \left[\frac{\psi_{j,n}}{\sigma_{j,n}}\right]^2 &=  \prod_{j \in S \cap \mathcal Z} \left[\frac{\psi_{j,n}}{\sigma_{j,n}}\right]^2 \prod_{j \in S \cap \mathcal Z^c} \left[\frac{\psi_{j,n}}{\sigma_{j,n}}\right]^2  \\
    &= n^{-|S \cap \mathcal{Z}|}  \prod_{j \in S \cap \mathcal Z} \left[n^{1/2}\frac{\psi_{j,n}}{\sigma_{j,n}}\right]^2 \prod_{j \in S \cap \mathcal Z^c} \left[\frac{\psi_{j,n}}{\sigma_{j,n}}\right]^2 \\
    &= n^{-|S \cap \mathcal{Z}|}  \prod_{j \in S} X_{j,n}^2,
\end{align*}
where $X_{j,n} = n^{1/2}\frac{\psi_{j,n}}{\sigma_{j,n}}$ if $j \in S \cap \mathcal Z$ and $X_{j,n} = \frac{\psi_{j,n}}{\sigma_{j,n}}$ if $j \in S \cap \mathcal Z^c$. Then, $\bs{X}_{n}$ converges in distribution to a random variable with a multivariate normal component and degenerate non-zero components. By the continuous mapping
theorem, the product converges to a non-degenerate, tight random variable. Hence $\prod_{j \in S} \left[\frac{\psi_{j,n}}{\sigma_{j,n}}\right]^2 \asymp_P n^{-|S \cap \mathcal{Z}|}$.

We consider two cases.

\textbf{Case 1: $J\leq J_P$.} Since there are at least $K-J+1 - [K-J_P] = J_P-J+1$ zero functionals in every $S \in \mathcal{C}_J$ and there is at least one $S \in \mathcal{C}_J$ with $|S \cap \mathcal{Z}| =J_P-J+1$, we then have 
\[\sum_{S \in \mathcal{C}_J} \prod_{j \in S} \left[\frac{\psi_{j,n}}{\sigma_{j,n}}\right]^2 \asymp_P n^{-[J_P-J+1]}.\]

For the gradient, if $\psi_{k,P}=0$, then there are at least $K-J-[K-J_P] = J_P-J$ zero functionals in every $S \in \mathcal{C}_{J,-k}$ and there is at least one $S \in \mathcal{C}_{J,-k}$ with $|S \cap \mathcal{Z}| =J_P-J$. Thus,
\[\sum_{S \in \mathcal{C}_{J,-k}} \prod_{j \in S} \left[\frac{\psi_{j,n}}{\sigma_{j,n}}\right]^2 \asymp_P n^{-[J_P-J]}.\]
If $\psi_{k,P} \neq 0$, then there are at least $J_P-J + 1$ zero functionals in every $S \in \mathcal{C}_{J,-k}$ and there is at least one $S \in \mathcal{C}_{J,-k}$ with $|S \cap \mathcal{Z}| =J_P-J +1$. Thus,
\[\sum_{S \in \mathcal{C}_{J,-k}} \prod_{j \in S} \left[\frac{\psi_{j,n}}{\sigma_{j,n}}\right]^2 \asymp_P n^{-[J_P-J +1]}.\]
Hence, if $\psi_{k,P}=0$, then
\begin{align*}
     \gamma_{k, n}^{(J)}
&=\frac{2 \psi_{k,n}}{\sigma_{k,n}^2} \sum_{S \in \mathcal{C}_{J, -k}} \prod_{j \in S} \left[ \frac{\psi_{j,n}}{\sigma_{j,n}} \right]^2  \asymp_P n^{-[J_P-J+1]+1/2},
\end{align*}
and if $\psi_{k,P} \neq 0$, then
\begin{align*}
     \gamma_{k, n}^{(J)}
&=\frac{2 \psi_{k,n}}{\sigma_{k,n}^2} \sum_{S \in \mathcal{C}_{J, -k}} \prod_{j \in S} \left[ \frac{\psi_{j,n}}{\sigma_{j,n}} \right]^2  \asymp_P n^{-[J_P-J + 1]}.
\end{align*}
Therefore, the components of $\bs{\gamma}_{n}^{(J)}$ with $\psi_{k,P}=0$ dominate its rate of convergence. Since $\bs{\Sigma}_n \inprob \bs{\Sigma}_P$ and $\bs\Sigma_P$ is positive definite, the eigenvalues of $\bs{\Sigma}_n$ are bounded in probability away from 0 and $\infty$, which implies by upper and lower bounds for quadratic forms that
\[
V_{n} = \left\{\left[\bs{\gamma}_{n}^{(J)}\right]' \bs{\Sigma}_n \bs{\gamma}_{n}^{(J)}\right\}^{1/2} \asymp_P n^{-[J_P-J+1]+1/2}  .
\] 
Therefore, 
\[
T_{n,2}^{(J)} = n^{1/2} \frac{\sum_{S \in \mathcal{C}_J}
\prod_{k \in S}\left[\tfrac{\psi_{k,n}}{\sigma_{k,n}}\right]^2}{V_{n}} \asymp_P n^{1/2} \frac{n^{-[J_P-J+1]}}{n^{-[J_P-J+1]+ 1/2}} = 1.
\]

\textbf{Case 2: $J>J_P$.} 
Since $K-J+1<K-J_P+1$, there are $S \in \mathcal{C}_J$ with $\psi_{j,P} \neq 0$ for all $j \in S$. Therefore, 
\[ \sum_{S \in \mathcal{C}_J}
\prod_{k \in S}\left[\tfrac{\psi_{k,n}}{\sigma_{k,n}}\right]^2 \inprob \sum_{S \in \mathcal{C}_J} \prod_{k \in S} \left[\frac{\psi_{k,P}}{\sigma_{k,P}}\right]^2 > 0.\]
Similarly, for $k$ with $\psi_{k,P} \neq 0$, there are $S \in \s{C}_{J, -k}$ with $\psi_{j,P} \neq 0$ for all $j \in S$, which implies that $\gamma_{k,P}^{(J)} \neq 0$. Therefore, $\bs\gamma_{n}^{(J)} \inprob\bs\gamma_{P}^{(J)} \neq \bs{0}$.
Since $\bs\Sigma_n \inprob \bs\Sigma_P$ and $\bs\Sigma_P$ is positive definite, we then have
\[
    V_{n} =\left\{\left[\bs\gamma_{n}^{(J)}\right]' \bs\Sigma_n \bs\gamma_{n}^{(J)}\right\}^{1/2}\inprob \left\{\left[\bs\gamma_{P}^{(J)}\right]' \bs\Sigma_P \bs\gamma_{P}^{(J)}\right\}^{1/2} > 0
    \]
so $V_n \asymp_P 1$. Thus,
\[
T_{n,2}^{(J)} = n^{1/2} \frac{\sum_{S \in \mathcal{C}_J}
\prod_{j \in S}\left[\tfrac{\psi_{j,n}}{\sigma_{j,n}}\right]^2}{V_{n}} \asymp_P n^{1/2}.
\]

\end{proof}

\begin{lemma}[Consistency of $J_n^{\Delta}$]\label{thm:consistent_est}
    If~\eqref{eq:asy_lin} holds for each $k$, $\bs\Sigma_n \inprob \bs\Sigma_P$ where $\bs \Sigma_P$ is positive definite, and $1 \leq J_P<K$, then $P(J_n^{\Delta}=J_P)\longrightarrow 1$. 
\end{lemma}
\begin{proof}[\bfseries{Proof of \Cref{thm:consistent_est}}]
We first establish the asymptotic behavior of $\Delta_n^{(J)}$. If $J < J_P$, then $T_{n,2}^{(J)} \asymp_P 1$ and $T_{n,2}^{(J+1)} \asymp_P 1$ by Lemma~\ref{lem:order_Tn2}. Thus, $|T_{n,2}^{(J)} / T_{n,2}^{(J+1)} | = \bounded(1)$ and $| T_{n,2}^{(J+1)} / T_{n,2}^{(J)} | = \bounded(1)$, which implies that $\log |T_{n,2}^{(J)} / T_{n,2}^{(J+1)} | = \bounded(1)$. Therefore,    $\Delta_n^{(J)} = \bounded(1)$. Similarly, if $J > J_P$, then $T_{n,2}^{(J)} \asymp_P n^{1/2}$ and $T_{n,2}^{(J+1)} \asymp_P n^{1/2}$ by Lemma~\ref{lem:order_Tn2}. Then, we again have $\log |T_{n,2}^{(J)} / T_{n,2}^{(J+1)} | = \bounded(1)$ and   $\Delta_n^{(J)} = \bounded(1)$.

If $J = J_P$,  then $T_{n,2}^{(J)} \asymp_P 1$ and $T_{n,2}^{(J+1)} \asymp_P n^{1/2}$ by Lemma~\ref{lem:order_Tn2}. We then have
    \begin{align*}
        \frac{\log n^{1/2}}{\Delta_n^{(J)}} &= \frac{\log n^{1/2}}{\left| \log \left| T_{n,2}^{(J)}\right| - \log \left| T_{n,2}^{(J+1)} / n^{1/2}\right| - \log n^{1/2}\right|} \\
        &= \frac{1}{\left| \log \left| T_{n,2}^{(J)}\right| /\log n^{1/2} - \log \left| T_{n,2}^{(J+1)} / n^{1/2}\right|/\log n^{1/2} - 1\right|}. 
    \end{align*}
Now $\log \left| T_{n,2}^{(J)}\right| = \bounded(1)$, which implies that $\log \left| T_{n,2}^{(J)}\right| / \log n^{1/2} = \fasterthan(1)$, and similarly $\log \left| T_{n,2}^{(J+1)} / n^{1/2}\right| = \bounded(1)$ so that $\log \left| T_{n,2}^{(J+1)} / n^{1/2}\right|/\log n^{1/2} = \fasterthan(1)$. Therefore, $\Delta_n^{(J_P)} \inprob +\infty$ at least as fast as $\log n$.

We can conclude that $\Delta_n^{(J_P)} \inprob +\infty$ and $\max_{J\neq J_P}\Delta_n^{(J)} = \bounded(1)$, which implies that $\left[\max_{J\neq J_P}\Delta_n^{(J)}\right] / \Delta_n^{(J_P)} = \fasterthan(1)$. It follows that 
\[P(J_n^{\Delta} = J_P) = P \left(\max_{J\neq J_P}\Delta_n^{(J)} < \Delta_n^{(J_P)}  \right) = P\left( \left[\max_{J\neq J_P}\Delta_n^{(J)}\right] / \Delta_n^{(J_P)} < 1\right) \longrightarrow 1.\]

\end{proof}

\begin{lemma}[Properties of the Wald equality test]\label{lem:wald_eq_properties}
\label{lem:wald_eq_consistency}
Suppose $\bs\psi_n\inprob \bs\psi_P$, \eqref{eq:asy_lin} holds for each $k$, $\bs\Sigma_n\inprob \bs\Sigma_P$, and $\bs\Sigma_P$ is positive definite. Under $H_0^{\mathrm{eq}}$, if $\gamma_n = \gamma > 0$ is fixed, then $P\left(W_n>q_{K-1,1-\gamma_n}\right)\longrightarrow \gamma$, and if $\gamma_n \longrightarrow 0$,
then $P\left(W_n>q_{K-1,1-\gamma_n}\right)\longrightarrow 0$. If $H_0^{\mathrm{eq}}$ doesn't hold and $\log(\gamma_n)=o(n)$,
then $P(W_n>q_{K-1,1-\gamma_n})\longrightarrow 1$.
\end{lemma}
\begin{proof}[\bfseries{Proof of \Cref{lem:wald_eq_properties}}]
Since $\bs\psi_n\inprob\bs\psi_P$ and $\bs\Sigma_n\inprob\bs\Sigma_P$, $\bs C\bs\psi_n\inprob \bs C\bs\psi_P$ and $\bs C\bs\Sigma_n\bs C'\inprob \bs C\bs\Sigma_P\bs C'$ by the continuous mapping theorem.
Since $\bs\Sigma_P$ is positive definite and $\bs C$ has full row rank, $\bs C\bs\Sigma_P\bs C'$ is positive definite and therefore nonsingular. Therefore, $\left[\bs C\bs\Sigma_n\bs C'\right]^{-1}\inprob \left[\bs C\bs\Sigma_P\bs C'\right]^{-1}$.

We first consider the behavior under $H_0^{\mathrm{eq}}$. By asymptotic linearity of each $\psi_{k,n}$, $n^{1/2}(\bs\psi_n-\bs\psi_P)
\indist
N_K(\bs 0,\bs\Sigma_P)$.
Multiplying by the fixed contrast matrix $\bs C$ gives
$
n^{1/2}\bs C(\bs\psi_n-\bs\psi_P)
\indist
N_{K-1}(\bs 0,\bs C\bs\Sigma_P \bs C').
$
Under $H_0^{\mathrm{eq}}$, $\bs C\bs\psi_P=\bs 0$, and hence
$
n^{1/2}\bs C\bs\psi_n
\indist
N_{K-1}(\bs 0,\bs C\bs\Sigma_P \bs C').
$
By Slutsky's theorem and the continuous mapping theorem,
\[
W_n
=
\left[n^{1/2}\bs C\bs\psi_n\right]'
\left[\bs C\bs\Sigma_n \bs C'\right]^{-1}
\left[n^{1/2}\bs C\bs\psi_n\right]
\indist
\bs Z'\left[\bs C\bs\Sigma_P \bs C'\right]^{-1} \bs Z,
\]
where $\bs Z\sim N_{K-1}(\bs 0,\bs C\bs\Sigma_P \bs C')$.
Thus,
$
W_n\indist \chi^2_{K-1}.
$
If $\gamma_n = \gamma$ is fixed, then $P\left(W_n>q_{K-1,1-\gamma}\right)\longrightarrow P(\chi^2_{K-1} > q_{K-1,1-\gamma})=\gamma$. If $\gamma_n \longrightarrow 0$, then $q_{K-1,1-\gamma_n} \longrightarrow \infty$, so $P\left(W_n>q_{K-1,1-\gamma_n}\right)\longrightarrow 0$.

We next consider the behavior when $H_0^{\mathrm{eq}}$ is false, so that $\bs C\bs\psi_P\neq \bs 0$. By the continuous mapping theorem,
\[
n^{-1} W_n = [\bs C\bs\psi_n]'\left[\bs C\bs\Sigma_n\bs C'\right]^{-1}[\bs C\bs\psi_n]
\inprob
\left[\bs C\bs\psi_P\right]'\left[\bs C\bs\Sigma_P\bs C'\right]^{-1}\left[\bs C\bs\psi_P\right]
=:
\kappa_P.
\]
Since $\bs C\bs\psi_P \neq \bs 0$ and $\bs C\bs\Sigma_P\bs C'$ is positive definite, $\kappa_P>0$, so that  $n^{-1} W_n \inprob \kappa_P>0$. We can then write $P(W_n>q_{K-1,1-\gamma_n}) = P\left(n^{-1} W_n > n^{-1}  q_{K-1,1-\gamma_n}\right)$. If  $n^{-1}  q_{K-1,1-\gamma_n} \inprob 0$, then this probability goes to 1 and the proof is complete. 
Since the chi-squared distribution has sub-exponential tails, there exist constants $a, b > 0$ such that 
$1 - p \leq a \exp(-bq_{K-1, p})$ for all $p \in (0,1)$, which implies that $q_{K-1, 1-\gamma_n} \leq b^{-1} \log(a / \gamma_n)$. Hence, $n^{-1}q_{K-1, 1-\gamma_n} \leq  [nb]^{-1} \log(a/\gamma_n)$, which goes to zero since $\log(\gamma_n)=o(n)$.

\end{proof}

We next record a simple but useful lemma that we will use in the proofs of Theorems~\ref{thm:adaptive_selector} and~\ref{thm:adaptive_size}.
\begin{lemma}\label{lem:auxD}
Let $E_n$ and $A_n$ be events with $\lim_{n\to\infty} P(E_n) = c$ and $P(A_n)\longrightarrow 1$. Then $\lim_{n\to\infty} P(E_n \cap A_n) = c$.
\end{lemma}
\begin{proof}[\bfseries{Proof of \Cref{lem:auxD}}]
    Since $E_n\cap A_n\subseteq E_n$, $0\le P(E_n)-P(E_n\cap A_n)=P(E_n\cap A_n^c)\le P(A_n^c) \longrightarrow 0$. Therefore, $P(E_n)-P(E_n\cap A_n) \longrightarrow 0$.
\end{proof}
In the following proofs, we define $R_{\n{eq}}$ as the event that $W_{n} > q_{K-1,1-\gamma_n}$, $R_{(J)}$ as the event that $T_{n}^{(J)} > c_{J,n,1-\alpha}$, $R_{(J_n^{\Delta})}$ as the event that $T_{n}^{(J_n^{\Delta})} > c_{J_n^{\Delta},n,1-\alpha}$, and $R_{(J_n^*)}$ as the event that $T_{n}^{(J_n^*)} > c_{J_n^*,n,1-\alpha}$.

\begin{proof}[\bfseries{Proof of \Cref{thm:adaptive_selector}}]
We can write  $J_n^* = K \bs{1}_{R_{\n{eq}}^c} + J_n^\Delta \bs{1}_{R_{\n{eq}}}.$ If $1\leq J_P<K$, then $J_n^*=J_P$ if and only if $R_{\n{eq}}$ occurs and $J_n^{\Delta}=J_P$, so $P(J_n^* = J_P) = P(R_{\n{eq}}\cap \{J_n^{\Delta} = J_P\}).$ By Lemma~\ref{lem:wald_eq_properties}, $\lim_{n \to \infty} P(R_{eq}) = 1$ if $\log(\gamma_n)=o(n)$, and by Lemma~\ref{thm:consistent_est}, $\lim_{n \to \infty} P(J_n^{\Delta} = J_P) = 1$. Hence, by Lemma~\ref{lem:auxD}, $\lim_{n \to \infty}P(J_n^* = J_P) = 1$. If $J_P = K$, then $J_n^*=K$ if and only if $R_{\n{eq}}^c$ occurs, so that $P(J_n^* = K) = P(R_{eq}^c)$. By Lemma~\ref{lem:wald_eq_properties}, if $\gamma_n = \gamma > 0$, then $P(R_{\n{eq}}^c) \longrightarrow 1-\gamma$, so $\lim_{n \to \infty}P(J_n^* = K) =  1 -\gamma$, and if $\gamma_n \longrightarrow 0$, then $P(R_{\n{eq}}^c) \longrightarrow 1$, so $\lim_{n \to \infty}P(J_n^* = K) =  1$.
\end{proof}

\begin{proof}[\bfseries{Proof of \Cref{thm:adaptive_size}}]
The adaptive test rejects if and only if 
\[ R_{(J_n^*)} = \left[R_{\text{eq}} \cap R_{J_n^{\Delta}}\right] \cup \left[R_{\text{eq}}^c \cap R_{(K)}\right].\]
Hence the rejection probability is
\begin{align*}
P(R_{(J_n^*)}) &= P(R_{\text{eq}} \cap R_{J_n^{\Delta}}) + P(R_{\text{eq}}^c \cap R_{(K)}). 
\end{align*}
If $1\leq J_P < K$, then $\lim_{n \to \infty} P(R_{\text{eq}}) = 1$ if $\log(\gamma_n)=o(n)$ by Lemma~\ref{lem:wald_eq_properties}. Hence, $P(R_{\text{eq}}^c \cap R_{(K)}) \leq P(R_{\text{eq}}^c) \longrightarrow 0$. Since $J_n^\Delta \in \{1, \dotsc, K-1\}$ by definition,
\[ P(R_{\text{eq}} \cap R_{J_n^{\Delta}}) = \sum_{j=1}^{K-1} P(R_{\text{eq}} \cap R_{J_n^{\Delta}} \cap \{J_{n}^{\Delta} = j\}) = P(R_{\text{eq}} \cap R_{(J_P)} \cap \{J_{n}^{\Delta} = J_P\}) + \sum_{\stackrel{1 \leq j \leq K-1}{j\neq J_P}}P(R_{\text{eq}} \cap R_{j} \cap \{J_{n}^{\Delta} = j\}).\]
Since $\lim_{n \to \infty} P(J_n^{\Delta} = J_P) = 1$ by Lemma~\ref{thm:consistent_est}, $\lim_{n \to \infty} P(R_{\text{eq}}) = 1$, and $\lim_{n\to\infty}P(R_{(J_P)})=\alpha$ by Theorem~\ref{thm:fixed_test_size}, $\lim_{n\to\infty} P(R_{\text{eq}} \cap R_{(J_P)} \cap \{J_{n}^{\Delta} = J_P\}) = \alpha$ by Lemma~\ref{lem:auxD}. In addition, for $j \neq J_P$,
\[ P(R_{\text{eq}} \cap R_{j} \cap \{J_{n}^{\Delta} = j\}) \leq P(J_{n}^{\Delta} \neq J_P),\] 
which converges to zero again by Lemma~\ref{thm:consistent_est}. Hence, if $1\leq J_P < K$, then $\lim_{n\to\infty} P(R_{(J_n^*)}) = \alpha$.

If $J_P = K$, then $P(R_{\text{eq}}^c \cap R_{(K)}) \leq P(R_{(K)}) \longrightarrow \alpha$ by Theorem~\ref{thm:fixed_test_size} and $P(R_{\text{eq}} \cap R_{J_n^{\Delta}}) \leq P(R_{\text{eq}}) = \gamma_n + \fasterthandet(1)$ by assumption. Therefore, \[P(R_{(J_n^*)}) \leq P(R_{\text{eq}})+ P(R_{(K)}) = \gamma_n + \alpha + \fasterthandet(1).\]
If $\gamma_n \longrightarrow 0$, then $P(R_{\text{eq}}) \longrightarrow 0$ and $P(R_{\text{eq}}^c) \longrightarrow 1$. Hence, $P(R_{\text{eq}} \cap R_{J_n^{\Delta}}) \leq P(R_{\text{eq}}) \longrightarrow 0$ and $\lim_{n\to\infty} P(R_{\text{eq}}^c \cap R_{(K)}) = \lim_{n\to\infty}  P(R_{(K)})$ by Lemma~\ref{lem:auxD}. Thus, $\lim_{n\to\infty} P(R_{(J_n^*)}) = \lim_{n\to\infty} P(R_{(K)}) \longrightarrow \alpha.$
\end{proof}

\begin{proof}[\bfseries{Proof of \Cref{thm:adaptive_power}}]
We note that $\psi_{k,P} \neq 0$ for each $k$ implies that $J_P = 0$. 
Since $J_n^*$ takes exactly one value in $\{1,\dotsc,K\}$ by definition,
\[ P(R_{(J_n^*)}^c) = \sum_{J = 1}^{K} P\left(J_n^* = J, R_{(J)}^c \right) \leq \sum_{J = 1}^{K} P\left(R_{(J)}^c \right).\]
Since $J_P = 0$, $P(R_{(J)}^c)\longrightarrow 0$ for every $J\in\{1,\dotsc,K\}$ by Theorem~\ref{thm:fixed_test_power}. Hence, $P(R_{(J_n^*)}^c) \longrightarrow 0$.

\end{proof}

\begin{proof}[\bfseries{Proof of \Cref{thm:adaptive_local_power}}]
By Theorem~\ref{thm:adaptive_selector}, $P(J_n^* = J_P) \longrightarrow 1$. Hence, since $P_n$ is contiguous to $P$, $P_n(J_n^* = J_P) \longrightarrow 1$ as well. We can write
\[P_{n}\left(T_{n}^{(J_n^*)} > c_{J_n^*, n, 1-\alpha}\right) = \sum_{J = 1}^K P_{n}\left(\left\{T_{n}^{(J)} > c_{J, n, 1-\alpha}\right\} \cap \left\{ J_n^* = J\right\}\right).\]
For $J \neq J_P$, 
\[P_{n}\left(\left\{T_{n}^{(J)} > c_{J, n, 1-\alpha}\right\} \cap \left\{ J_n^* = J\right\}\right) \leq P_{n}\left(J_n^* = J\right) \longrightarrow 0.\]
Since $P_n(J_n^* = J_P) \longrightarrow 1$, by a modification of Lemma~\ref{lem:auxD} with $P_n$ in place of $P$, we then have 
\[ \lim_{n\to\infty}P_{n}\left(T_{n}^{(J_n^*)} > c_{J_n^*, n, 1-\alpha}\right) =  \lim_{n\to\infty} P_{n}\left(\left\{T_{n}^{(J_P)} > c_{J_P, n, 1-\alpha}\right\} \cap \left\{ J_n^* = J_P\right\}\right) = \lim_{n\to\infty} P_{n}\left(T_{n}^{(J_P)} > c_{J_P, n, 1-\alpha}\right),\]
which is $> \alpha$ by Theorem~\ref{thm:fixed_local_power}.
\end{proof}

\newpage
\section{Local power comparison of the fixed-$J=J_P$ and oracle tests}\label{proof:compare_single_oracle}

\begin{prop}\label{prop:compare_local_power}
Let $\bs\lambda_P^{(J_P)}$, $\bs\kappa_P^{(J_P)}$, and $\delta_1$ be as defined above. For any $j$ such that $\lambda_{j,P}^{(J_P)}=0$,
set $\kappa_{j,P}^{(J_P)}=0$. Let $\pi_1\left(\delta_1, \alpha\right)$ be the local asymptotic power of a level-$\alpha$ test with $K = J = J_P = 1$, and  let $\pi_{J_P}\left(\bs\lambda_P^{(J_P)}, \bs\kappa_P^{(J_P)}, \alpha\right)$ be the local asymptotic power of a level-$\alpha$ test with $K > 1$ and $J = J_P > 1$. Let $\bar\kappa^2 = \sum_{j=1}^K \lambda_{j,P}^{(J_P)} \kappa_{j,P}^{(J_P)}$, $\rho = \bar\kappa^2 / [\sqrt{2}  \| \bs\lambda_P^{(J_P)}\|_2]$,  $\tau_\lambda =\|\bs\lambda_P^{(J_P)}\|_\infty /  \| \bs\lambda_P^{(J_P)}\|_2$, and
\[ \nu(\rho, \tau_\lambda, \alpha) = \frac{\left[ \rho  -  \sqrt{2\log(1/\alpha)} - \sqrt{2}\tau_\lambda \log(1/\alpha) \right]^2}{1 + 2\sqrt{2} \tau_\lambda \rho }.\]
If $\rho \geq \sqrt{2\log(1/\alpha)} + \sqrt{2}\tau_\lambda \log(1/\alpha)$ and $|\delta_1| \leq z_{1-\alpha/2} - \Phi^{-1}\left(\exp\left\{ -\tfrac{1}{2} \nu(\rho, \tau_\lambda, \alpha)   \right\} + \alpha / 2\right)$ with $0 < \exp\left\{-\tfrac12\nu(\rho,\tau_\lambda,\alpha)\right\} + \alpha/2 < 1$, then $\pi_1\left(\delta_1, \alpha\right) \leq \pi_{J_P}\left(\bs\lambda_P^{(J_P)}, \bs\kappa_P^{(J_P)}, \alpha\right)$.
\end{prop}

The quantity $\rho$ can be interpreted as the signal-to-noise ratio of the local asymptotic power of the fixed-$J=J_P$ test. The first condition in the proposition requires this signal-to-noise ratio to be sufficiently large. The second condition requires that the local signal of the single oracle test $|\delta_1|$ be bounded by a function of the signal-to-noise ratio of the fixed-$J=J_P$ test. The parameter $\tau_\lambda$ measures how concentrated the eigenvalue weights are. When the weights are more balanced, $\tau_\lambda$ is smaller, and the aggregate statistic benefits more from combining information across models. When one eigenvalue dominates, the fixed $J=J_P$ statistic behaves more like a one-dimensional statistic, and the advantage over a single-oracle test is correspondingly weaker. Hence, Proposition~\ref{prop:compare_local_power} shows that if the local signals of the correctly specified causal models are large enough relative to the local signal of the single oracle model, then including multiple causal models can actually increase the local asymptotic power. 

We also note that Proposition~\ref{prop:compare_local_power} provides a set of conservative sufficient conditions rather than a sharp characterization of the power ordering. The proof relies on concentration inequalities, including an upper bound for the right tail of weighted central chi-square mixtures and a lower bound for the right tail of weighted noncentral chi-square mixtures. The lower bound in particular can be loose. The proposition is mainly intended to demonstrate rigorously that the fixed $J=J_P$ test can have higher local asymptotic power than a single-oracle test, in addition to offering robustness against uncertainty about which causal model is correctly specified. In simulations, we have observed power gains in situations where the conditions of Proposition~\ref{prop:compare_local_power} do not hold.

 \begin{proof}[\bfseries{Proof of \Cref{prop:compare_local_power}}]
Write $\bs\lambda=\bs\lambda_P^{(J_P)}$ and
$\bs\kappa=\bs\kappa_P^{(J_P)}$. Define $F(x, \bs\lambda, \bs\kappa) = P( \bs Z^T \bs\Lambda \bs Z \leq x)$ for $\bs Z \sim N_K(\sqrt{\bs \kappa}, \bs I_K)$, where the square root is taken componentwise and $\bs \Lambda = \n{diag}(\bs \lambda)$. Define $F^{-1}$ as the inverse of $F$ with respect to its first argument, i.e., the quantile function of $\bs Z^T \bs\Lambda \bs Z$. Define $\pi(\bs\lambda, \bs\kappa, \alpha) := 1-F( F^{-1}(1-\alpha, \bs\lambda, \bs 0), \bs\lambda, \bs \kappa)$. Then $\pi(\bs\lambda, \bs\kappa, \alpha) = \pi_{J_P}\left(\bs\lambda, \bs\kappa, \alpha\right)$  is the local asymptotic power of the fixed $J = J_P$ level-$\alpha$ test, where $\bs\lambda$ and $\bs\kappa$ are functions of $\bs\delta$ and $\bs\Omega_P$. We can assume without loss of generality that $\bs\lambda$ lies in the $K$ dimensional simplex because the probability and quantile can be normalized by $\sum_j \lambda_j$.
Define
$F_1(x,\delta_1)=P(V^2\leq x)$
for $V\sim N(\delta_1,1)$, and let $F_1^{-1}$ denote
the corresponding quantile function.
Then $\pi_1(\delta_1,\alpha)
=
1-F_1\left(
F_1^{-1}(1-\alpha,0),\delta_1
\right)$
is the local asymptotic power of the single-model oracle test.

We want to provide conditions under which $\pi(\bs\lambda, \bs\kappa, \alpha) \geq \pi_1(\delta_1, \alpha)$. 
We first note that for $x\geq 0$,
\begin{align*}
    F_1(x,  \delta_1) &= P( V^2 \leq x) = P(-\sqrt{x} \leq V \leq \sqrt{x}) \\
    &= P(-\sqrt{x}-\delta_1 \leq U   \leq \sqrt{x} - \delta_1)\\
    &= \Phi(\sqrt{x}- \delta_1) - \Phi(-\sqrt{x} - \delta_1) \\
    &= \Phi(\sqrt{x} + |\delta_1|) + \Phi(\sqrt{x} - |\delta_1|) - 1,
\end{align*} 
where $U \sim N(0,1)$. Hence, $F_1(x, 0) = 2\Phi(\sqrt{x}) - 1$, so $F_1^{-1}(1-\alpha, 0)= [\Phi^{-1}(1 - \alpha / 2)]^2 = z_{1-\alpha/2}^2$. Therefore,
\begin{align*}
    F_1( F_1^{-1}(1-\alpha, 0),  \delta_1) &= \Phi(z_{1-\alpha/2} - |\delta_1|) + \Phi(z_{1-\alpha/2} + |\delta_1|) - 1, \text{ and} \\
    \pi_1(\delta_1, \alpha) &= \Phi(- z_{1-\alpha/2} + |\delta_1|) + \Phi(-z_{1-\alpha/2} - |\delta_1|).
\end{align*} 
By monotonicity of $\Phi$ and since $\Phi(z_{1-\alpha/2}) = 1-\alpha/2$, we have $\Phi(z_{1-\alpha/2} + |\delta_1|) \geq  1 - \alpha / 2$. Equivalently, $\Phi(-z_{1-\alpha/2} - |\delta_1|) \leq \alpha / 2$. Hence,
\begin{align*}
 F_1( F_1^{-1}(1-\alpha, 0), \delta_1) &\geq \Phi(z_{1-\alpha/2} - |\delta_1|) - \alpha / 2, \text{ and} \\
 \pi_1(\delta_1, \alpha)  &\leq \Phi(- z_{1-\alpha/2} + |\delta_1|) + \alpha/2.
\end{align*} 
We now turn to identifying bounds for $F^{-1}(1- \alpha, \bs\lambda, \bs 0)$ and $F(x, \bs\lambda, \bs \kappa)$. We define $\bar\lambda = \| \bs\lambda\|_2$, $\lambda_{\infty} = \|\bs\lambda\|_\infty$, and $\bar\kappa^2 = \sum_{j=1}^K \lambda_j \kappa_j$.
By Lemma 1 of \cite{laurent2000adaptive},
\[ F^{-1}(1- \alpha, \bs\lambda, \bs 0) \leq 1 + 2 \bar\lambda \sqrt{\log(1/\alpha)} + 2\lambda_\infty \log(1/\alpha).\]
We now derive an upper bound for $F(x, \bs\lambda, \bs\kappa)$. Let $W = \bs Z^T \bs\Lambda \bs Z = \sum_{j=1}^K \lambda_j Z_j^2$. Let $\mu = E(W) = 1 + \bar\kappa^2$ and $u = \mu - x$. The standard Chernoff lower tail gives
\begin{align*}
     F(x, \bs \lambda, \bs\kappa) &= P(W \leq x) = P(\mu-W\geq u)  = P\left(e^{t[\mu-W]} \ge e^{tu} \right) \le e^{-tu}  E\left[e^{t[\mu-W] }\right]
\end{align*}
for every $u \geq 0$ (i.e., $x \leq 1 + \bar\kappa^2$) and $t>0$. The resulting upper bound also holds at $t=0$.
\[F(x, \bs \lambda, \bs\kappa) \leq \inf_{t \geq 0}\left( e^{-tu}  E\left[e^{t[\mu-W] }\right]\right) =\inf_{t \geq 0} \exp \left(-tu + \log  E\left[e^{t[\mu-W] }\right]\right). \]
The MGF of the non-central chi-squared is 
\[E\left[ e^{tZ_j^2} \right] =  \exp\left( \frac{\kappa_j t}{1-2t} - \frac{1}{2} \log(1-2t)\right)\] 
for $t < 1/2$. Thus, by independence of $Z_1, \dotsc, Z_K$, for all $t \geq 0$,
\begin{align*}
    \log  E\left[e^{t[\mu-W] }\right] &= t\mu + \log E\left[e^{-\sum_{j=1}^K t\lambda_j Z_j^2} \right] \\
    &= t\mu + \sum_{j=1}^K \log E\left[e^{-t\lambda_j Z_j^2} \right] \\
    &= t\mu + \sum_{j=1}^K \left[ -\frac{ \lambda_j \kappa_j t}{1+2\lambda_j t} -\frac{1}{2} \log(1 + 2\lambda_j t) \right] \\
    &=  \sum_{j=1}^K \left[ \lambda_j t + \lambda_j \kappa_j t -\frac{\lambda_j \kappa_j t}{1+2\lambda_j t} -\frac{1}{2} \log(1 + 2\lambda_j t) \right] \\
    &=  \sum_{j=1}^K \left[  \frac{2\lambda_j^2 \kappa_j t^2}{1+2\lambda_j t} +\frac{1}{2} \left\{2\lambda_j t - \log(1 + 2\lambda_j t)\right\} \right].
\end{align*}
Now $v - \log(1 + v) \leq  v^2 / 2$ for all $v \geq 0$ and $\frac{2\lambda_j^2 \kappa_j t^2}{1+2\lambda_j t}  \leq 2\lambda_j^2 \kappa_j t^2$, so with $v = 2\lambda_j t$ we have
\[\log  E\left[e^{t[\mu-W] }\right] \leq\sum_{j=1}^K \lambda_j^2 t^2 \left[ 2 \kappa_j  + 1 \right] \leq \left[\bar\lambda^2 + 2\lambda_\infty\bar\kappa^2\right] t^2\]
for all $t \geq 0$. Therefore, if $x \leq 1 + \bar\kappa^2$, then 
\[F(x, \bs \lambda, \bs\kappa) \leq \inf_{t \geq 0} \exp \left(-tu + \left[\bar\lambda^2 + 2\lambda_\infty\bar\kappa^2\right] t^2\right). \]
The function $t\mapsto -tu + \left[\bar\lambda^2 + 2\lambda_\infty\bar\kappa^2\right] t^2$ is minimized at $t = u / \left[2\bar\lambda^2 + 4\lambda_\infty\bar\kappa^2\right]$, and since $u = 1 + \bar\kappa^2 - x \geq0$, we then have
\[F(x, \bs \lambda, \bs\kappa) \leq \exp \left(-\frac{\left[1 + \bar\kappa^2 - x\right]^2}{4\bar\lambda^2 + 8\lambda_\infty\bar\kappa^2} \right). \]
for all $x \leq 1 + \bar\kappa^2$.

Combining the inequalities for $F$ and $F^{-1}$, if $\bar\kappa^2 \geq 2 \bar\lambda \sqrt{\log(1/\alpha)} + 2\lambda_\infty \log(1/\alpha)$, then 
\begin{align*}
    F( F^{-1}(1-\alpha, \bs\lambda, \bs 0), \bs\lambda, \bs \kappa)  &\leq \exp\left( -\frac{\left[ \bar\kappa^2 - 2\bar\lambda \sqrt{\log(1/\alpha)} - 2\lambda_\infty \log(1/\alpha) \right]^2}{4\bar\lambda^2 + 8 \lambda_\infty \bar\kappa^2} \right) \\
    &=  \exp\left\{ -\tfrac{1}{2} \nu(\rho, \tau_\lambda, \alpha)   \right\}
\end{align*}
where
\[ \nu(\rho, \tau_\lambda, \alpha) = \frac{\left[ \rho  -  \sqrt{2\log(1/\alpha)} - \sqrt{2}\tau_\lambda \log(1/\alpha) \right]^2}{1 + 2\sqrt{2} \tau_\lambda \rho }\]
for $\rho = \bar\kappa^2 / [\sqrt{2} \bar\lambda]$ and $\tau_\lambda = \lambda_\infty / \bar\lambda$. Using the bounds for $F( F^{-1}(1-\alpha, \bs\lambda, \bs 0), \bs\lambda, \bs \kappa)$ and $F_1( F_1^{-1}(1-\alpha,  0), \delta_1)$, we can now say that if $\bar\kappa^2 \geq 2 \bar\lambda \sqrt{\log(1/\alpha)} + 2\lambda_\infty \log(1/\alpha)$ and 
\begin{align*}
     \exp\left\{ -\tfrac{1}{2} \nu(\rho, \tau_\lambda, \alpha)   \right\} \leq \Phi(z_{1-\alpha/2} - |\delta_1|) - \alpha/2
\end{align*}
then $\pi_{1}(\delta_1, \alpha) \leq \pi_{J_P}(\bs\lambda, \bs \kappa, \alpha)$. The second condition implies $0 < \exp\left\{-\tfrac12\nu(\rho,\tau_\lambda,\alpha)\right\} + \alpha/2 < 1$.
The two conditions are equivalent to $\rho \geq \sqrt{2\log(1/\alpha)} + \sqrt{2}\tau_\lambda \log(1/\alpha)$ and
\begin{align*}
    |\delta_1| \leq z_{1-\alpha/2} - \Phi^{-1}\left(\exp\left\{ -\tfrac{1}{2} \nu(\rho, \tau_\lambda, \alpha)   \right\} + \alpha / 2\right).
\end{align*}

\end{proof}

\clearpage

\section{Details for Backdoor, Front-door, and IV Model Simulations}\label{appendix:dgp_bfi}

\subsection{Causal models and estimators}\label{bfi_model_estimator}

Here we provide details for the data-generating processes for the simulation studies presented in Section~\ref{sec:sim_back_front_iv}.  We let $A$ be a binary treatment or exposure and $Y(A = 0)$ and $Y(A = 1)$ be potential outcomes under different assignments of treatment. We let $\theta^c := E[Y(A = 1) - Y(A = 0)]$ be the average treatment effect (ATE). We are interested in testing the weak causal null hypothesis $H_0 : \theta^c = 0$.

Causal model $\s{M}_1$ is the backdoor model. We let $C$ be a collection of observed covariates and $Y$ be the observed outcome. In addition to consistency and the stable unit treatment value assumption (SUTVA) \citep{rubin1980randomization}, the assumptions of $\s{M}_1$ are:  (i) $Y(A = a) \ci A \mid C$ for $a \in \{0,1\}$ (conditional ignorability), and (ii) $0 < \pi_P(C) < 1$ almost surely for $\pi_P(c) := P(A = 1 \mid C=c)$ (positivity). Under these conditions, $\theta^c = \psi_{1,P} := E_P\left[ \mu(1, C) - \mu(0,C) \right]$, where $\mu_P(a, c) := E_P[Y \mid A = a, C =c ]$. The nonparametric efficient influence function of $\psi_{1,P}$ is $\phi_{1,P} = \phi_{1,P}^\circ - \psi_{1,P}$, where
\begin{align*}
\phi_{1,P}^\circ(y,a,c) := \left\{ y - \mu_P(a,c)\right\}\left\{ \frac{a - \pi_P(c)}{\pi_P(c)[1-\pi_P(c)]} \right\} +\left\{\mu_P(1,c) - \mu_P(0,c)\right\}.
\end{align*}
We let $\psi_{1,n}$ be the AIPW estimator  of $\psi_{1,P}$ \citep{bang2005doubly}. This estimator is asymptotically linear with influence function $\phi_{1,P}$ if the product of the rates of convergence of estimators $\mu_n$ and $\pi_n$ of $\mu_P$ and $\pi_P$, respectively, is faster than $n^{-1/2}$, there exists $\delta > 0$ such that $\delta \leq \pi_n \leq 1- \delta$ with probability tending to one, and $\mu_n$ and $\pi_n$ fall in $P$-Donsker classes \citep{kennedy2016semiparametric}. The Donsker condition could be removed by cross-fitting the nuisance estimators. In our simulations we use generalized additive models \citep{hastie1986generalized} for $\mu_n$ and $\pi_n$. 

Causal model $\s{M}_2$ is the front-door model. We let $M \in \{0,1\}$ be a candidate mediator. We let $Y(A = a, M =m)$ be the potential outcome under joint assignment of $A$ and $M$, $Y(M = m)$ be the potential outcome under assignment of $M$, and $M(A =a)$ be the potential mediator under assignment of $A$. In addition to consistency and SUTVA, the assumptions of $\s{M}_2$ are: (i) $Y(A=a, M=m)= Y(M=m)$ for all $a, m \in \{0,1\}$ (no direct effect of treatment on the outcome); (ii) $Y(M = m) \ci M(A = a) \mid C$ for all $a, m \in \{0,1\}$ (conditional ignorability of the mediator-outcome relationship); (iii) $M(A=a) \ci A \mid C$ for all $a \in \{0,1\}$ (conditional ignorability of the treatment-mediator relationship); (iv) $Y(M = m) \ci M \mid A, C$; and (v) $0 < P(A = a, M = m \mid C) < 1$ almost surely for each $a, m \in\{0,1\}$  (positivity). Unobserved confounding between $A$ and $Y$ is permitted. Under these conditions, $\theta^c = \psi_{2,P}$ for 
\begin{align*}
\psi_{2,P} &:=E_P \left\{ E_P \left[ \gamma_P(M, C) \mid A = 1, C\right] \right.   - \left.E_P \left[ \gamma_P(M, C) \mid A = 0, C\right] \right\},
\end{align*}
where $\gamma_P(m, c) :=  E_P[ \mu_P(m, A, c)  \mid C = c]$  for $\mu_P(m,a,c) := E_P(Y \mid M = m, A=a, C = c)$ \citep{pearl1995causal}. The nonparametric efficient influence function of $\psi_{2,P}$ is $\phi_{2,P} := \phi_{2,P}^\circ - \psi_{2,P}$, where
\begin{align*}
\phi_{2,P}^\circ(y,m,a,c) &:= \frac{\alpha_P(m \mid 1, c) - \alpha_P(m \mid 0, c)}{\alpha_P(m \mid a, c)} \left\{y - \mu_P(m,a,c)\right\} + \left\{\frac{a - \pi_P(c)}{\pi_P(c)[1-\pi_P(c)]} \right\} \left\{ \gamma_P(m,c) - \tau_P(a,c)\right\} \\
&\qquad + \left\{ \eta_P(1, a, c) - \eta_P(0,a,c) \right\}, 
\end{align*}
where $\alpha_P(m \mid a, c) := P(M = m \mid A=a ,C =c)$,  $\eta_P(a_0, a, c) :=  E_P[\mu_P(M, a,c) \mid A = a_0, C =c]$, and $\tau_P(a,c) := E_P[\eta_P(a, A, c) \mid C = c ]$. We let $\psi_{2,n}$ be the augmented primal IPW estimator of $\psi_{2,P}$ \citep{fulcher2020robust, bhattacharya2022semiparametric}. This estimator is asymptotically linear with influence function $\phi_{2,P}$ if $\pi_n$, $\mu_n$, and $\alpha_n$ have rates of convergence faster than $n^{-1/4}$, in addition to positivity and Donsker conditions. We note that estimators $\eta_n$ and $\tau_n$ can be derived from $\pi_n$, $\mu_n$, and $\alpha_n$. We again use generalized additive models for $\pi_n$, $\mu_n$, and $\alpha_n$.  

Finally, causal model $\s{M}_3$ is an IV model. We let $Z$ be a candidate instrumental variable. We let $Y(A = a, Z =z)$ be the potential outcome under joint assignment of $A$ and $Z$, $Y(Z= z)$ be the potential outcome under assignment of $Z$, and $A(Z=z)$ be the potential treatment under assignment of $Z$. In addition to consistency and SUTVA, the assumptions of $\s{M}_3$ are: (i) 
$Z \ci
\left\{Y(A=a),A(Z=z)\right\}$ for $a,z\in\{0,1\}$
(randomized instrument); (ii)  $Y(Z =z, A = a) = Y(A = a)$ for each $a,z \in \{0,1\}$ 
(no direct effect of the instrument on the outcome); (iii) $P(A(Z=0)=1, A(Z=1)=0)=0$ (monotonicity); (iv) $E[A(Z=1) - A(Z=0)] \neq 0$ (non-null effect of the instrument on treatment); (v) $Y(A=1)-Y(A=0)
\ci \mathbf{1}\{A(Z=1)>A(Z=0)\}$
(independence of the treatment effect and complier status);
and (vi) $0 < P(Z = 1) < 1$ (positivity). Unobserved confounding of the treatment-outcome relationship is again permitted. 
Under these conditions, $\theta^c = \psi_{3,P}$ for \begin{align*}
    \psi_{3,P} &= \frac{E_P(Y\mid Z=1) - E_P(Y\mid Z=0)}{E_P(A\mid Z=1) - E_P(A\mid Z=0)}.
\end{align*}
Without assumption (v), the remaining assumptions identify
$\psi_{3,P}$ with the average treatment effect among compliers.
Assumption (v) ensures that this effect equals the 
ATE, $\theta^c$, while allowing individual treatment effects to vary.
We also note that we could adjust for covariates in this identification. The nonparametric efficient influence function of $\psi_{3,P}$ is
\begin{align*}
 \phi_{3,P}(y,a,z) := &\frac{\left[\left\{y - \mu_P(z)\right\} \left\{\pi_P(1) - \pi_P(0)\right\} - \left\{ a - \pi_P(z)\right\} \left\{ \mu_P(1) - \mu_P(0)\right\} \right] \left[z - \zeta_P \right]}{\{\pi_P(1) - \pi_P(0)\}^2\zeta_P\{1-\zeta_P\}},
\end{align*}
where (with some abuse of notation) $\mu_P(z) := E_P(Y \mid Z = z)$, $\pi_P(z) := P(A = 1 \mid Z = z)$, and $\zeta_P := P(Z = 1)$. We construct $\psi_{3,n}$ by replacing the conditional expectations in the definition of $\psi_{3,P}$ with empirical conditional expectations. This is an asymptotically linear estimator of $\psi_{3,P}$ with influence function $\phi_{3,P}$ by the delta method.

\subsection{Simulation study details}

We now provide details on the data-generating processes for the simulation study combining the backdoor, front-door, and IV models.  We define $\n{expit}(x) := 1 / [1 + \exp(-x)]$ for $x \in \d{R}$. Throughout, $\n{Bern}(p)$ is shorthand for the Bernoulli distribution with probability $p$, $\n{Unif}(a,b)$ is shorthand for the continuous uniform distribution on the interval $[a,b]$, and $N(\mu, \sigma^2)$ is shorthand for the normal distribution with mean $\mu$ and variance $\sigma^2$. 

There are seven different simulation settings corresponding to the seven non-empty panels of each of the three plots in Figure~\ref{plot:bfi_simulations}. The settings vary based on which of the three causal models $\s{M}_1$ (backdoor), $\s{M}_2$ (front-door), and $\s{M}_3$ (IV) are true. Figure~\ref{fig:back-front-door-iv-dgp} shows the causal DAGs for each of these simulation settings. We describe the precise data-generating mechanism for each setting below. The coefficient $\beta$ was set to 0 under the null and $-3$ under fixed alternatives, except  in the case where only the backdoor model is invalid, in which case $\beta$ was set to $-6$ under the fixed alternative. The coefficient $\beta$ was set to a sequence of values between $0$ and $60/\sqrt{n}$ for the local alternatives.

\begin{figure*}[hbt!]
\centering
\begin{subfigure}[b]{0.32\linewidth}
\centering
\scalebox{0.8}{
\begin{tikzpicture}[>=stealth, node distance=2cm]
\tikzstyle{square} = [draw, thick, minimum size=1.0mm, inner sep=3pt]

				\begin{scope}[]   
					\path[->, very thick]
                        node[] (z) {$Z$}
					node[right of=z] (a) {$A$}
					node[right of=a] (m) {$M$}
					node[right of=m] (y) {$Y$}
                        node[above right of=m, xshift=-1.4cm] (c) {$C$} 
                        node[above right of=y, xshift=-1.4cm] (u) {$U$}
                        node[below of=z, yshift=.9cm] () {}
               
				  (z) edge[blue] (a)	
                    (a) edge[blue] (m)
                    (m) edge[blue] (y)
                    (c) edge[blue] (a)
                    (c) edge[blue] (m)
                    (c) edge[blue] (y)
                    (u) edge[blue] (y)
					;
				\end{scope}
            \end{tikzpicture}
        }
        \caption{}
        \label{subf:allcorrect}
\end{subfigure}         
\begin{subfigure}[b]{0.32\linewidth}
\centering
        \scalebox{0.8}{
			\begin{tikzpicture}[>=stealth, node distance=2cm]
				\tikzstyle{square} = [draw, thick, minimum size=1.0mm, inner sep=3pt]
                \begin{scope}[xshift=7.25cm]
                \path[->, very thick]
					node[] (z) {$Z$}
					node[right of=z] (a) {$A$}
					node[right of=a] (m) {$M$}
					node[right of=m] (y) {$Y$}
                        node[above right of=m, xshift=-1.4cm] (c) {$C$} 
                        node[above right of=y, xshift=-1.4cm] (u) {$U$}
                        node[below of=z, yshift=.9cm] () {}

                    (z) edge[blue] (a)
                    (a) edge[blue] (m)
                    (m) edge[blue] (y)
                    (c) edge[blue] (a)
                    (c) edge[blue] (m)
                    (c) edge[blue] (y)
                    (u) edge[blue] (y)
                    (z) edge[black, bend right=25] (y)
					;
					
				\end{scope} 
            \end{tikzpicture}
        }
    \caption{}
     \label{subf:ivwrong-exclusion}
     \end{subfigure} 
\begin{subfigure}[b]{0.32\linewidth}
 \centering
                \scalebox{0.8}{
			\begin{tikzpicture}[>=stealth, node distance=2cm]
				\tikzstyle{square} = [draw, thick, minimum size=1.0mm, inner sep=3pt]
                \begin{scope}[]
				   \path[->, very thick]
					node[] (z) {$Z$}
					node[right of=z] (a) {$A$}
					node[right of=a] (m) {$M$}
					node[right of=m] (y) {$Y$}
                        node[above right of=m, xshift=-1.4cm] (c) {$C$} 
                        node[above right of=y, xshift=-1.4cm] (u) {$U$}
                        node[below of=z, yshift=.9cm] () {}
                        
				  (z) edge[blue] (a)	
                    (a) edge[blue] (m)
                    (m) edge[blue] (y)
                    (c) edge[blue] (a)
                    (c) edge[blue] (m)
                    (c) edge[blue] (y)
                    (u) edge[blue] (y)
				  (u) edge[black] (m)	
					;	
				\end{scope}
            \end{tikzpicture}
 }
 \caption{}
 \label{subf:fdoorwrong-path}
\end{subfigure}  
 
   \quad
   
\begin{subfigure}[b]{0.32\linewidth}
 \centering
        \scalebox{0.8}{
			\begin{tikzpicture}[>=stealth, node distance=2cm]
				\tikzstyle{square} = [draw, thick, minimum size=1.0mm, inner sep=3pt]
                \begin{scope}[]
                \path[->, very thick]
					node[] (z) {$Z$}
					node[right of=z] (a) {$A$}
					node[right of=a] (m) {$M$}
					node[right of=m] (y) {$Y$}
                        node[above right of=m, xshift=-1.4cm] (c) {$C$} 
                        node[above right of=y, xshift=-1.4cm] (u) {$U$}
                        node[below of=z, yshift=.9cm] () {}

                    (z) edge[blue] (a)
                    (a) edge[blue] (m)
                    (m) edge[blue] (y)
                    (c) edge[blue] (a)
                    (c) edge[blue] (m)
                    (c) edge[blue] (y)
                    (u) edge[blue] (y)
				  (u) edge[black] (a)
					;						
				\end{scope}
 \end{tikzpicture}
 }
\caption{}
\label{subf:bdoorwrong}
\end{subfigure}
\begin{subfigure}[b]{0.32\linewidth}
 \centering
        \scalebox{0.8}{
			\begin{tikzpicture}[>=stealth, node distance=2cm]
				\tikzstyle{square} = [draw, thick, minimum size=1.0mm, inner sep=3pt]
                \begin{scope}[xshift=7.25cm]
                        \path[->, very thick]
					node[] (z) {$Z$}
					node[right of=z] (a) {$A$}
					node[right of=a] (m) {$M$}
					node[right of=m] (y) {$Y$}
                        node[above right of=m, xshift=-1.4cm] (c) {$C$} 
                        node[above right of=y, xshift=-1.4cm] (u) {$U$}
                        node[below of=z, yshift=.9cm] () {}
                        
				  (z) edge[blue] (a)	
                    (a) edge[blue] (m)
                    (m) edge[blue] (y)
                    (c) edge[blue] (a)
                    (c) edge[blue] (m)
                    (c) edge[blue] (y)
                    (u) edge[blue] (y)
				  (u) edge[black] (m)
                    (z) edge[black, bend right=25] (y)
					;
					
				\end{scope}
 \end{tikzpicture}
}

\caption{}
\label{subf:fdoorwrongivwrong}
\end{subfigure}
\begin{subfigure}[b]{0.32\linewidth}
\centering
\scalebox{0.8}{
\begin{tikzpicture}[>=stealth, node distance=2cm]
\tikzstyle{square} = [draw, thick, minimum size=1.0mm, inner sep=3pt]
\begin{scope}[xshift=14.5cm]
\path[->, very thick]
node[] (z) {$Z$}
node[right of=z] (a) {$A$}
node[right of=a] (m) {$M$}
node[right of=m] (y) {$Y$}
node[above right of=m, xshift=-1.4cm] (c) {$C$}
node[above right of=y, xshift=-1.4cm] (u) {$U$}
node[above right of=a, xshift=-1.4cm] (u1) {$V$}
node[below of=z, yshift=.9cm] () {}

				  (z) edge[blue] (a)	
                    (a) edge[blue] (m)
                    (m) edge[blue] (y)
                    (c) edge[blue] (a)
                    (c) edge[blue] (m)
                    (c) edge[blue] (y)
                    (u) edge[black] (z)
                    (u) edge[blue] (y)
                    (u1) edge[black] (a)
                    (u1) edge[black] (y)
					;
					
				\end{scope}
				\end{tikzpicture}
 }
 \caption{}
 \label{subf:bdoorwrongivwrong}
\end{subfigure}

  \quad 

 \begin{subfigure}[b]{0.32\linewidth}
 \centering
        \scalebox{0.8}{
			\begin{tikzpicture}[>=stealth, node distance=2cm]
				\tikzstyle{square} = [draw, thick, minimum size=1.0mm, inner sep=3pt]
                \begin{scope}[xshift=7.25cm]
                        \path[->, very thick]
					node[] (z) {$Z$}
					node[right of=z] (a) {$A$}
					node[right of=a] (m) {$M$}
					node[right of=m] (y) {$Y$}
                        node[above right of=m, xshift=-1.4cm] (c) {$C$} 
                        node[above right of=a, xshift=-1.4cm] (v) {$V$}
                        node[above right of=y, xshift=-1.4cm] (u) {$U$}
                        node[below of=z, yshift=.5cm] () {}
                        
				  (z) edge[blue] (a)	
                    (a) edge[blue] (m)
                    (m) edge[blue] (y)
                    (c) edge[blue] (m)
                    (c) edge[blue] (y)
                    (v) edge[black] (a)
                    (v) edge[black] (m)
                    (v) edge[black] (y)
                    (u) edge[black] (m)
                    (u) edge[black] (y)
					;					
				\end{scope}
 \end{tikzpicture}
 }
\caption{}
\label{subf:fdoorwrongbdoorwrong}
\end{subfigure} 

\caption{Causal DAGs for the data-generating distribution for the simulation with backdoor, front-door, and IV models. Violation of assumptions is shown via solid black edges.}
\label{fig:back-front-door-iv-dgp}

\end{figure*}
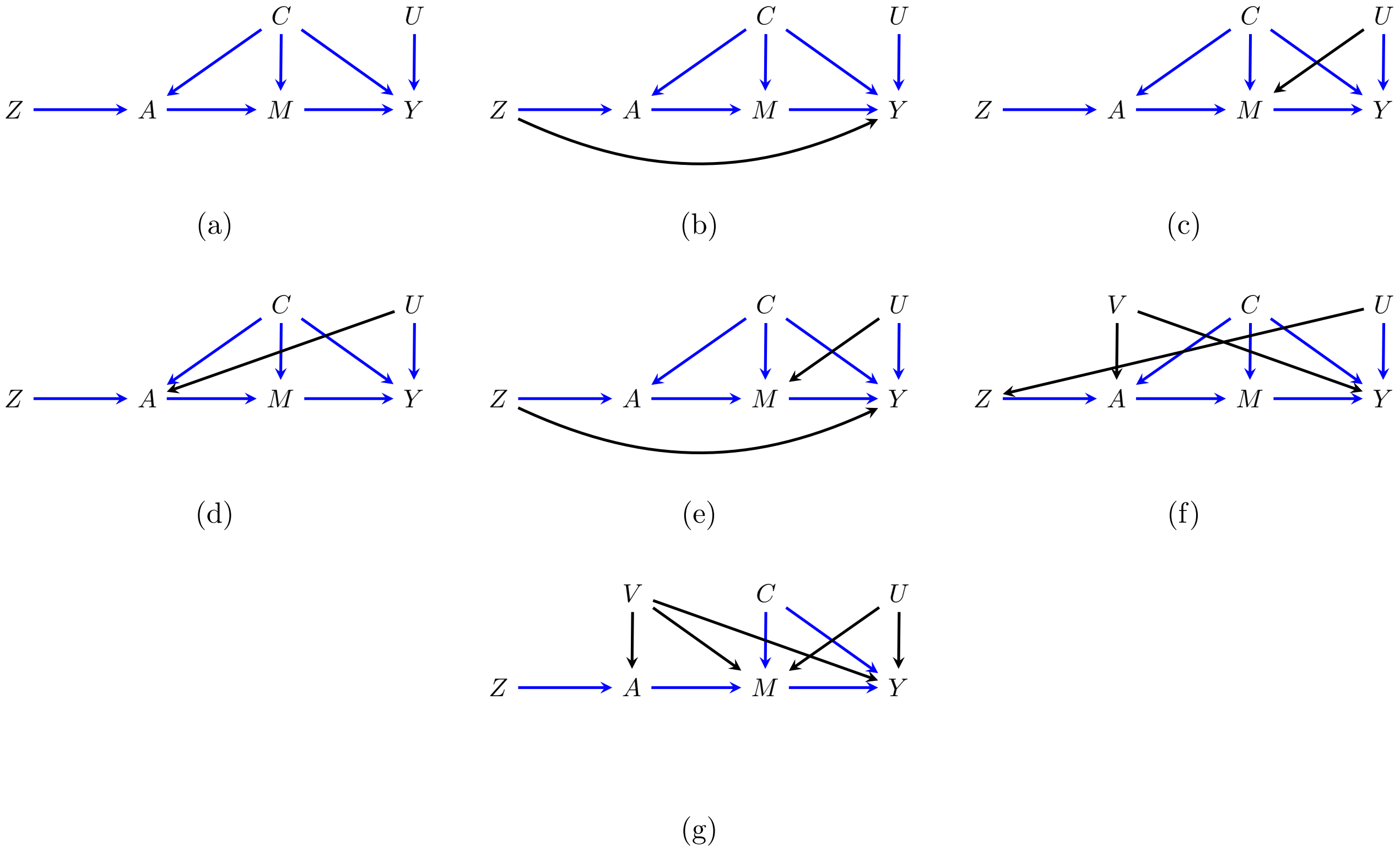

\paragraph{All three models are valid.}
 Figure~\ref{subf:allcorrect} shows the causal DAG in the setting where all three models are valid. The precise data-generating process for this setting is as follows. We first generate
\begin{align*}
U  &\sim \n{Unif}(-1,1) \\
C_i &\sim \n{Unif}(-1,1), \text{ for } i = 1,2,3,4 \\
Z &\sim \n{Bern}(0.5).
\end{align*}
We also define $\eta(c_1,c_2,c_3)=c_1+\n{expit}(c_2)+\sin(c_3)$,
\[
p_z(c_1,c_2,c_3)
=
\n{expit}\left\{-1+0.5[\eta(c_1,c_2,c_3)-0.5]+1.5(2z-1)\right\}.
\]
We then simulate $E_A\sim\n{Unif}(0,1)$ and set
\[
A(z) = \mathbf{1}\{E_A \leq p_z(C_1,C_2,C_3)\}, \text{ for } z=0,1.
\]
Since $p_1(c_1,c_2,c_3)> p_0(c_1,c_2,c_3)$, it follows that $A(1)\geq A(0)$, so the monotonicity assumption holds for the IV model. The observed treatment is then defined as $A=A(Z)$. Finally, we set
\begin{align*}
M &\sim \n{Bern}\left(\n{expit}\{3A - 1 + 0.5C_4\} \right), \text{ and}\\
Y &\sim N\left( \beta M + 0.5U + 0.5\sqrt{|C_1|} + 0.5\sin(C_4), 1\right).
\end{align*}
Compliance type is determined by $C_1$, $C_2$, $C_3$, and $E_A$, whereas the treatment effect is governed by $C_4$ and the exogenous randomness in the mediator equation. Because these quantities are independent, the treatment effect is independent of compliance type, and the ATE is the same among compliers, always-takers, and never-takers.

\paragraph{Backdoor and front-door are valid, IV is invalid.} Figure~\ref{subf:ivwrong-exclusion} shows the causal DAG in the setting where the backdoor and front-door models are valid, but the IV model is invalid due to a direct effect of $Z$ on $Y$. The data-generating process for this setting is the same as that described for (a) above, but we change $U\sim \n{Unif}(-2,2)$, $C_i \sim \n{Unif}(-2,2)$ for $i=1,2,3,4$,
\begin{align*}p_z(c_1,c_2,c_3)
&=
\n{expit}\left\{\eta(c_1,c_2,c_3)+1.25(2z-1)\right\}\\
M &\sim \n{Bern}\left(\n{expit}\{5A - 1 + C_4\} \right)\\
Y &\sim N\left( \beta M + U + 2\sqrt{|C_1|} + \sin(C_4) + 2Z, 1\right).
\end{align*}
Since $Z$ now has a direct effect on $Y$, the IV model is invalid. We note that $Z$ is included in the adjustment set for the backdoor and front-door functionals in this setting, since otherwise there would be an unblocked path from $A$ to $Y$ through $Z$. As in the preceding setting, compliance type is determined by $C_1$, $C_2$, $C_3$, and $E_A$, whereas the treatment effect is governed by $C_4$ and the mediator-generating randomness. The direct effect of $Z$ and the other additive terms in the outcome equation cancel from $Y(1)-Y(0)$. Consequently, the treatment effect is independent of compliance type, and the ATE is the same in all three compliance strata.

\paragraph{Backdoor and IV are valid, front-door is invalid.} Figure~\ref{subf:fdoorwrong-path} shows the causal DAG in the setting where the backdoor and IV models are valid, but the front-door model is invalid due to an unblocked path from $M$ to $Y$ through $U$. The data-generating process for this setting is the same as that described for (a) above, but we change the equations for $A$, $M$, and $Y$ to
\begin{align*}
p_z(c_1,c_2,c_3)
&=
\n{expit}\left\{0.5[\eta(c_1,c_2,c_3)-0.5]+2.5[2z-1]\right\}.\\
M &\sim \n{Bern}\left(\n{expit}\{3.5A-0.75+0.5C_4+2.8U\}\right)\\
Y &\sim N\left( \beta M+2.2U+0.5\sqrt{|C_1|}+0.5\sin(C_4),0.5^2\right).
\end{align*}
Since $U$ now has an effect on both $M$ and $Y$ but is not in the adjustment set for the front-door model, the front-door model is invalid. Compliance type is determined by $C_1$, $C_2$, $C_3$, and $E_A$, whereas the treatment effect is governed by $C_4$, $U$, and the mediator-generating randomness. Because $C_4$ and $U$ are independent of $C_1$, $C_2$, $C_3$, and $E_A$, the treatment effect is independent of compliance type. Thus, compliers, always-takers, and never-takers have the same average treatment effect.

\paragraph{Front-door and IV are valid, backdoor is invalid.} Figure~\ref{subf:bdoorwrong} shows the causal DAG in the setting where the front-door and IV models are valid, but the backdoor model is invalid due to an unblocked path from $A$ to $Y$ through $U$. The data-generating process for this setting is the same as that described for (a) above, but we change $U\sim\n{Unif}(-2,2)$,  $C_i\sim\n{Unif}(-2,2)$ for $i=1,2,3,4$,
\begin{align*}
p_z(c_1,c_2,c_3,u) &= \n{expit}\left\{\eta(c_1,c_2,c_3)+2.5u+(2z-1)\right\}\\
M &\sim \n{Bern}\left(\n{expit}\{5A - 1 + C_4\} \right)\\
Y &\sim N\left(\beta M+3U+0.5{\sqrt{|C_1|}+0.5\sin(C_4)}, 0.5^2\right).
\end{align*}
Since $U$ has an effect on both $A$ and $Y$, but is not included in the adjustment set for the backdoor model, the backdoor model is invalid. Compliance type is determined by $C_1$, $C_2$, $C_3$, $U$, and $E_A$. However, $U$ enters the outcome equation only additively and does not affect the mediator, so it cancels from $Y(1)-Y(0)$. The treatment effect is therefore governed only by $C_4$ and the mediator-generating randomness, which are independent of the variables determining compliance type. Hence, the average treatment effect is the same across all three compliance strata.

\paragraph{Backdoor is valid, front-door and IV are invalid.} Figure~\ref{subf:fdoorwrongivwrong} shows the causal DAG in the setting where the backdoor model is valid, but the front-door model is invalid due to an unblocked path from $M$ to $Y$ through $U$ and the IV model is invalid due to a direct effect of $Z$ on $Y$. The data-generating process for this setting is the same as that described for (a) above, but we change the data generating processes for $A$, $M$, and $Y$ to
\begin{align*}
p_z(c_1,c_2,c_3) &= \n{expit}\left\{0.6\eta(c_1,c_2,c_3)+(2z-1)\right\}\\
M &\sim \n{Bern}\left(\n{expit}\{2.5A-1+0.6C_4+3U\}\right)\\
Y &\sim N\left( \beta M+1.5U+0.5\sqrt{|C_1|}+0.5\sin(C_4)+1.5Z, 0.5^2\right).
\end{align*}
Since $U$ has an effect on both $M$ and $Y$ but is not in the adjustment set for the front-door model, the front-door model is invalid. Since $Z$ has a direct effect on $Y$, the IV model is invalid. We note that $Z$ is included in the adjustment set for the backdoor model in this setting. Compliance type is determined by $C_1$, $C_2$, $C_3$, and $E_A$, whereas the treatment effect is governed by $C_4$, $U$, and the mediator-generating randomness. The direct effect of $Z$, as well as the additive effect of $U$ on $Y$, cancels from the treatment contrast. Because the determinants of the treatment effect are independent of those determining compliance type, the ATE is the same among compliers, always-takers, and never-takers.

\paragraph{Front-door is valid, backdoor and IV are invalid.} Figure~\ref{subf:bdoorwrongivwrong} shows the causal DAG in the setting where the front-door model is valid, but the backdoor model is invalid due to an unblocked path from $A$ to $Y$ through $V$ and the IV model is invalid due to an unblocked path from $Z$ to $Y$ through $U$. The data-generating process for this setting is the same as that described for (a) above, but we add $V\sim\n{Unif}(-2,2)$ and change the data generating processes  for $U$, $Z$, $A$, $M$, and $Y$ to
\begin{align*}
U &\sim\n{Unif}(-2,2)\\
C_i &\sim\n{Unif}(-2,2) \text{ for } i=1,2,3,4,\\
Z &\sim \n{Bern}\left(\n{expit}\{2U\}\right)\\
p_z(c_1,c_2,c_3,v) &= \n{expit}\left\{\eta(c_1,c_2,c_3)+2v+1.25(2z-1)\right\}\\
M &\sim\n{Bern}\left(\n{expit}\{2A-1+C_4\}\right)\\
Y &\sim N \left( \beta M+2U+V+2\sqrt{|C_1|}+\sin(C_4),1\right).
\end{align*}
Since $V$ has an effect on both $A$ and $Y$ but is not in the adjustment set for the backdoor model, the backdoor model is invalid. Since $U$ has an effect on both $Z$ and $Y$, but is not in the adjustment set for the IV model, the IV model is invalid. Compliance type is determined by $C_1$, $C_2$, $C_3$, $V$, and $E_A$, whereas the treatment effect is governed by $C_4$ and the mediator-generating randomness. Although $U$ and $V$ affect the outcome, their effects are additive and cancel from $Y(1)-Y(0)$. Because the remaining determinants of the treatment effect are independent of the determinants of compliance type, the ATE is the same across all three compliance strata.

\paragraph{IV is valid, backdoor and front-door are invalid.} Figure~\ref{subf:fdoorwrongbdoorwrong} shows the causal DAG in the setting where the IV model is valid, but the backdoor model is invalid due to an unblocked path from $A$ to $Y$ through $V$ and the front-door model is invalid due to unblocked paths involving the mediator. We generate $C$ and $Z$ the same as described for (a) above, but change $V \sim \n{Bern}(0.5)$ and $U \sim \n{Bern}(0.5)$.
Here $V$ denotes the unmeasured variable that affects both $A$ and $Y$, and $U$ denotes the unmeasured variable that affects both $M$ and $Y$. We define
\[
p_0(V)=
\begin{cases}
0.50, & V=1,\\
0.01, & V=0,
\end{cases}
\qquad
p_1(V)=
\begin{cases}
0.995, & V=1,\\
0.505, & V=0,
\end{cases}
\]
We simulate $E_A\sim\n{Unif}(0,1)$ and set $A(z)=\mathbf{1}\{E_A\le p_z(V)\}$ for $z=0,1$. Since $p_1(V)\ge p_0(V)$ for both values of $V$, monotonicity holds by construction. The observed treatment is $A=A(Z)$. Next, define $\eta_M(a,v,u,c_2)=-5+6a+4v+4u+0.1c_2$.
We simulate $E_M\sim\n{Unif}(0,1)$ and set $M(a)=\mathbf{1}\{E_M\le \n{expit}(\eta_M(a,V,U,C_2))\}$ for $a=0,1$.
The observed mediator is $M=M(A)$. Finally, we define
\[Y \sim N \left(-1 + \beta M+V+U+0.1C_4, 0.25^2\right).\]
Since $V$ affects both $A$ and $Y$, the backdoor model is invalid. Since $V$ affects both $A$ and $M$, and $U$ affects both $M$ and $Y$, the front-door model is invalid. However, $Z$ is randomized, affects $Y$ only through $A$ and $M$, satisfies monotonicity, and has a nonzero first stage, so the IV model is valid. In this setting, $p_1(V)-p_0(V)=0.495$ for both values of $V$. Therefore, $P\{A(1)>A(0)\mid V\}=0.495$,
so complier membership is independent of $V$. It is also independent of $U$, $C_2$, and the mediator-generating randomness. Although the treatment effect depends on these variables through $M(1)-M(0)$, its distribution among compliers is therefore the same as in the overall population, implying that the CACE equals the ATE.

\subsection{Additional simulation results}

Figures~\ref{plot:bfi_sim_conf_sets_null} and~\ref{plot:bfi_sim_conf_sets_alt} display 95\% confidence intervals for the three individual estimators and 95\% confidence sets of the fixed-$J=1$ and adaptive tests for a single simulation in each setting with $n = 1000$. Under the null, the confidence intervals from the correct models contain zero, while the confidence interval from the wrong model does not contain zero. If the wrong confidence interval is distinct from the other intervals, the confidence sets from the joint tests consist of disjoint intervals, each corresponding to a region where there is at least one model estimate. The intervals from the fixed-$J=1$ test in the region of the two correct models are substantially wider than those from the adaptive test since the adaptive test leverages joint information from multiple models. The pattern is similar under the fixed alternative, but centered at a non-zero true effect. When all individual point estimates agree on the direction of the effect, the adaptive confidence set is all on a single side of zero, but when the estimates disagree, the adaptive set has intervals on both sides of zero.

Figure~\ref{fig:bfi_local_alt_small_n} shows the local power of the adaptive test in the simulation study with backdoor, front-door, and IV models at sample sizes $n=250, 500, 750$.

\begin{figure}[p]
    \centering
    \includegraphics[
        width=\textwidth,
        height=0.9\textheight,
        keepaspectratio
    ]{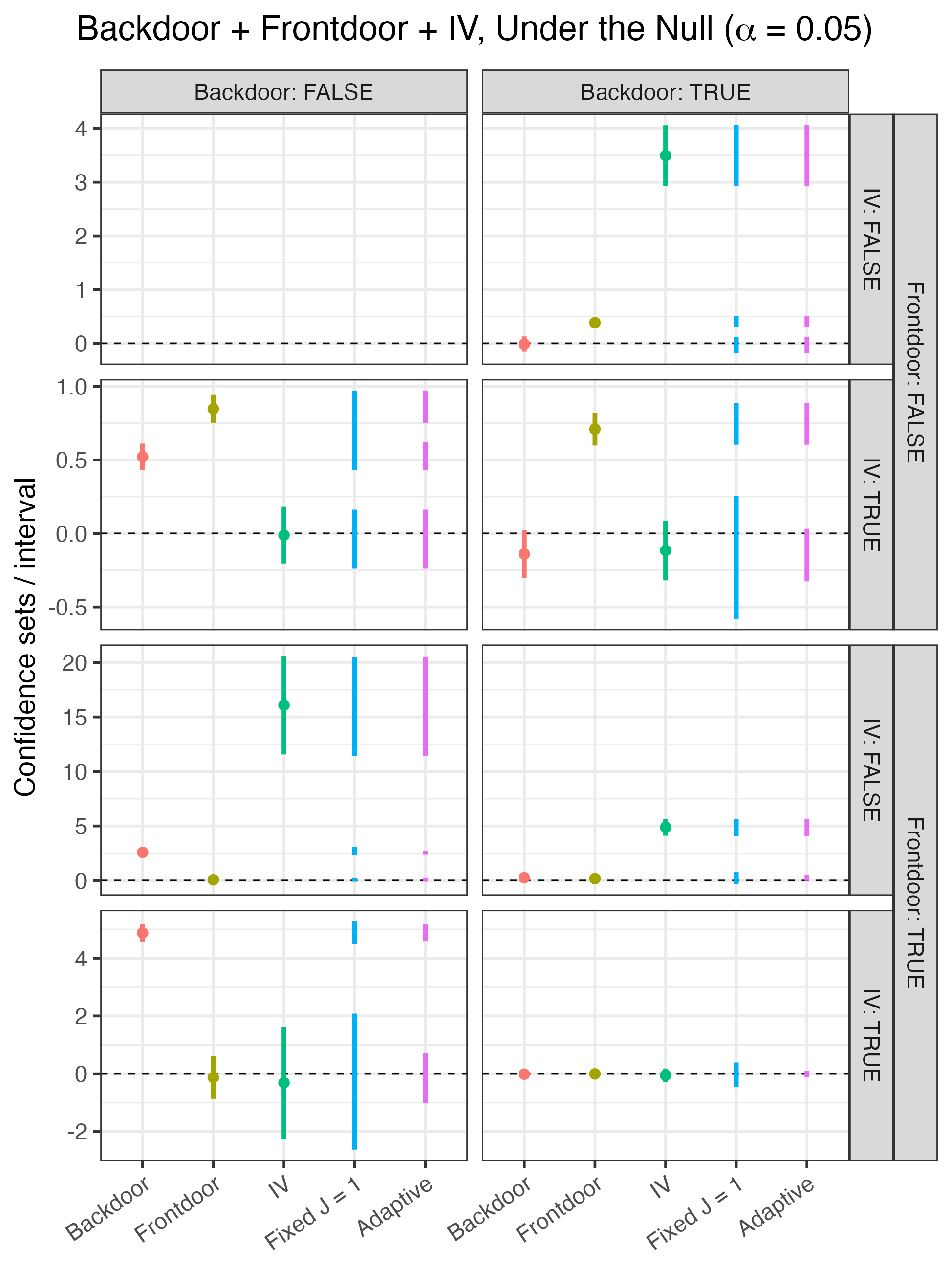}
    \caption{
        Confidence sets for a single simulated dataset in each setting under the null for the backdoor, front-door, and IV simulations. The confidence sets are obtained from one simulation with
        $n=1000$ using the individual backdoor, front-door, and IV estimators
        and the inverted confidence sets from the fixed-$J=1$ and adaptive
        tests. Panel labels indicate which models are correct (TRUE) and
        incorrect (FALSE).
    }
    \label{plot:bfi_sim_conf_sets_null}
\end{figure}

\begin{figure}[p]
    \centering
    \includegraphics[
        width=\textwidth,
        height=0.9\textheight,
        keepaspectratio
    ]{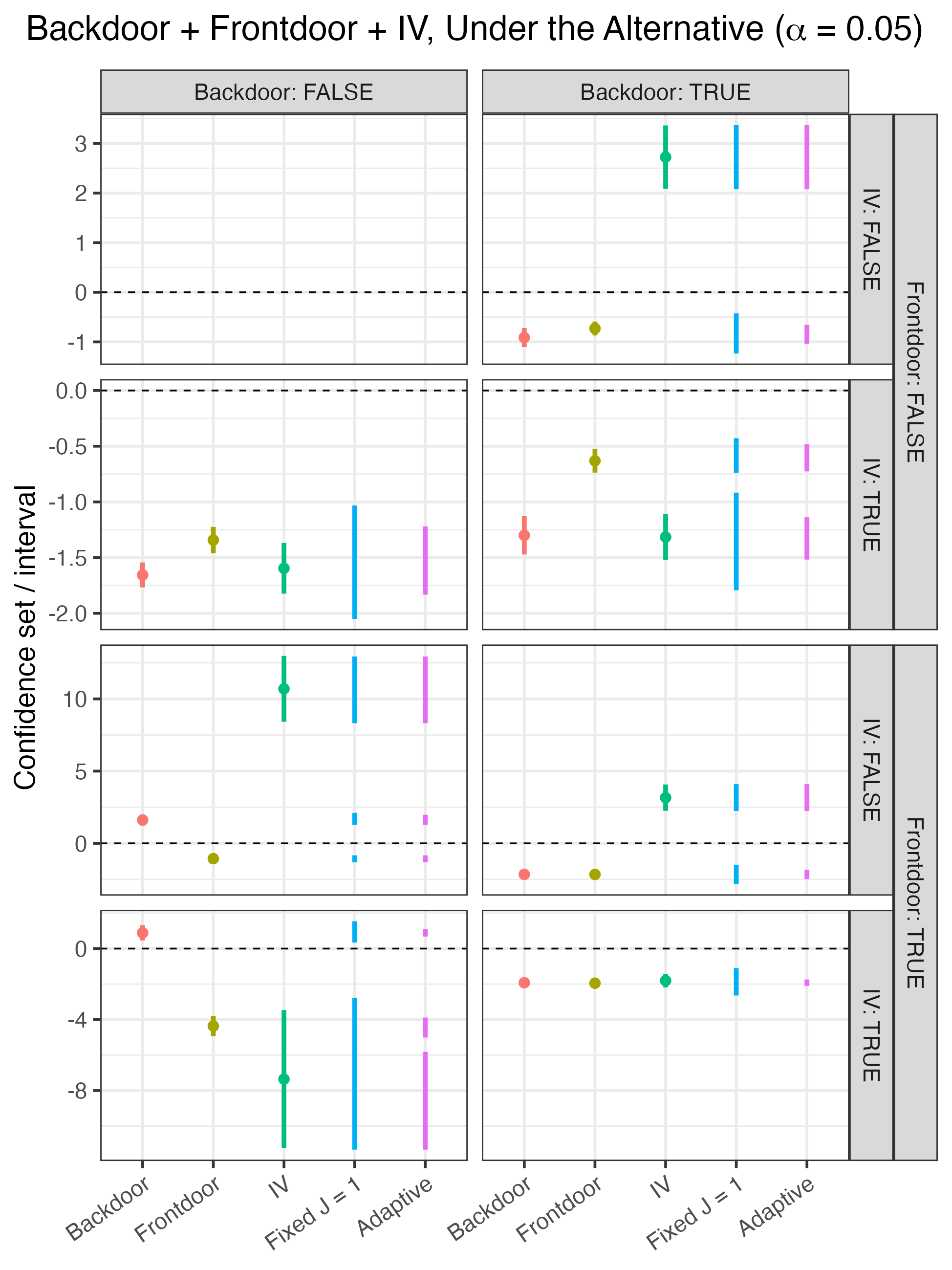}
    \caption{
        Confidence sets for a single simulated dataset in each setting under fixed alternatives for the backdoor, front-door, and IV simulations. The confidence sets are obtained from one simulation with
        $n=1000$ using the individual backdoor, front-door, and IV estimators
        and the inverted confidence sets from the fixed-$J=1$ and adaptive
        tests. Panel labels indicate which models are correct (TRUE) and
        incorrect (FALSE).
    }
    \label{plot:bfi_sim_conf_sets_alt}
\end{figure}

\begin{figure}[t!]
  \centering
   \includegraphics[width=0.95\linewidth]{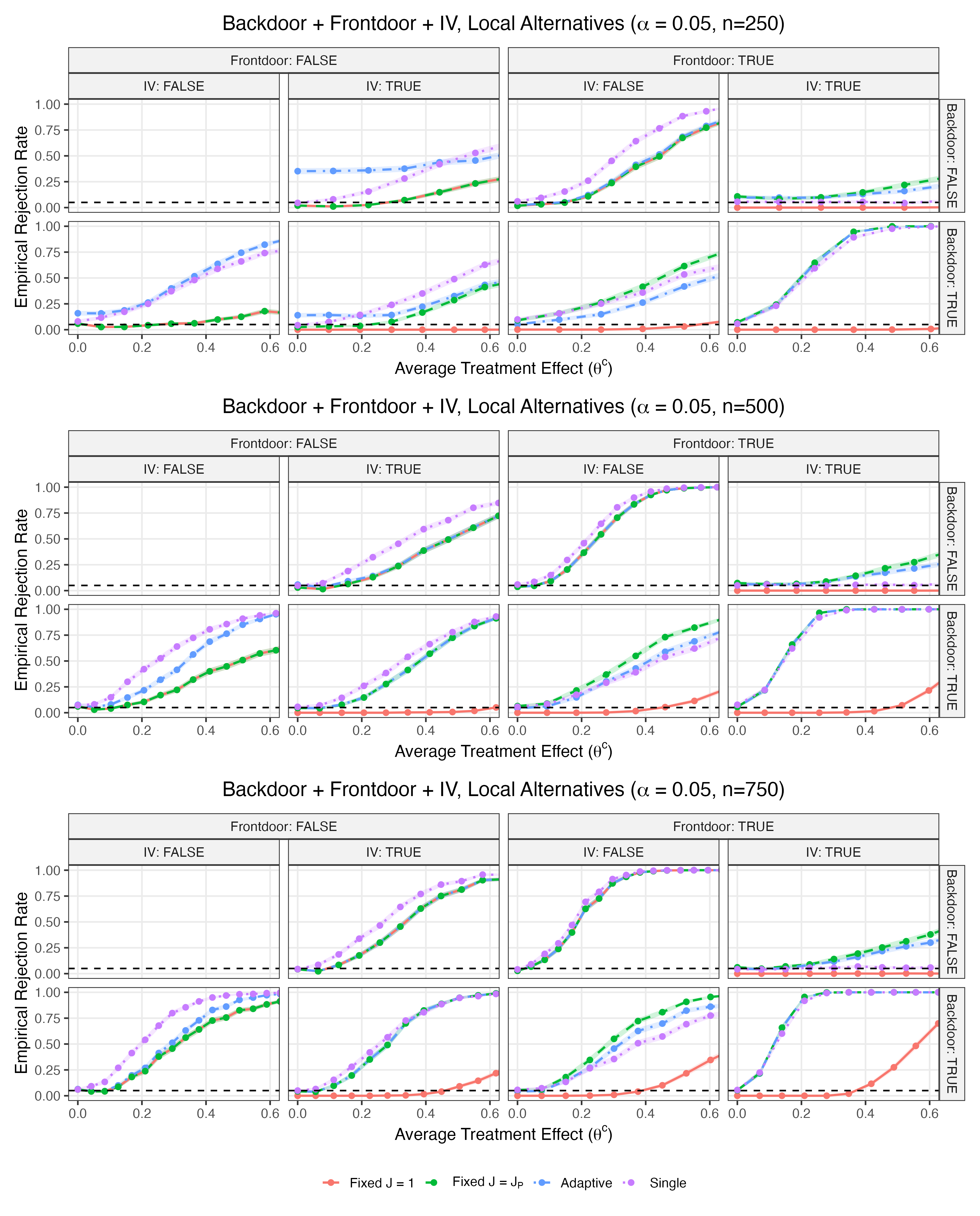}
  \caption{Empirical rejection rate of the test as a function of effect size when sample size $n=250, 500, 750$.}
  \label{fig:bfi_local_alt_small_n}
\end{figure}

\clearpage
\section{Details for Multiple IV Model Simulations}\label{appendix:multiple_iv}

\subsection{Simulation study details}

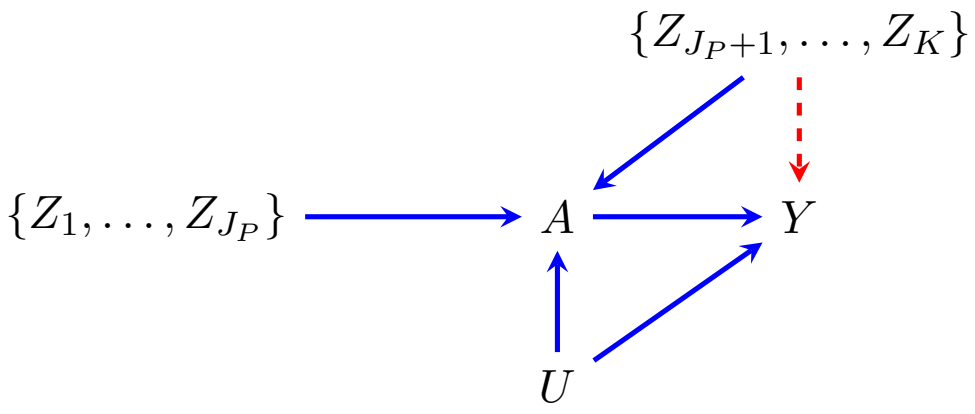
\begin{figure}[!htbp]
    \centering
    \scalebox{0.8}{
        \begin{tikzpicture}[>=stealth, node distance=2cm]
            \tikzstyle{square} = [draw, thick, minimum size=1.0mm, inner sep=3pt]

            \begin{scope}[]
                \path[->, very thick]
                    node[] (a) {$A$}
                    node[right of=a] (y) {$Y$}
                    node[left of=a, xshift=-14mm] (Zv)
                        {$\{Z_1,\dotsc,Z_{J_P}\}$}
                    node[above of=y, yshift=-5mm] (Zi)
                        {$\{Z_{J_P+1},\dotsc,Z_K\}$}
                    node[below of=a, yshift=6mm] (u) {$U$}

                    (a)  edge[blue] (y)
                    (u)  edge[blue] (a)
                    (u)  edge[blue] (y)
                    (Zv) edge[blue] (a)
                    (Zi) edge[blue] (a)
                    (Zi) edge[red, dashed] (y)
                ;
            \end{scope}
        \end{tikzpicture}
    }
    \caption{DAG for the data-generating mechanism in the multiple-IV simulation study. Candidate IVs
    $Z_1,\dotsc,Z_{J_P}$ are valid, whereas
    $Z_{J_P+1},\dotsc,Z_K$ are invalid because they directly affect $Y$ (red dashed arrow).
    When $J_P=K$, the set of invalid IVs is empty.}
    \label{fig:multi-iv-dag}
\end{figure}
We simulate data according to the DAG in
 Figure~\ref{fig:multi-iv-dag}. 
For a generic collection of $K$ IVs, the precise data-generating process is as follows. We first generate the minor allele frequencies
\[
F_j \sim \n{Unif}(0.05,0.5) \text{ for } j=1,\ldots,K.
\]
Conditional on $F_j$, we generate a binary instrument indicating whether an
individual carries at least one minor allele:
\[
    Z_j\sim\operatorname{Bernoulli}\{1-(1-F_j)^2\}\text{ for } j=1,\dotsc,K.
\]
We independently generate an error pair $(\epsilon_A, \epsilon_Y)$ for each individual from a bivariate normal distribution with mean zero, variance 1, and correlation $\rho$.
We then set 
\begin{align*}
A &= \sum_{j=1}^K \gamma_j Z_j + \epsilon_A, \text{ and}\\
Y &= \beta A + \sum_{j=1}^K \pi_j Z_j + \epsilon_Y.
\end{align*}
This simulation uses a linear structural IV model with a continuous
treatment. The first-stage equation is linear in the instruments, and the
outcome equation is linear in the treatment and instruments, implying a
constant causal effect of treatment. These are assumptions of the simulation
data-generating process. The testing procedure is applied to the
instrument-specific Wald functionals and their influence functions, and does
not require fitting these linear structural equations. The correlation between $\epsilon_A$ and $\epsilon_Y$ induces unobserved
confounding between $A$ and $Y$. 
Under an intervention setting $A=a$, the
potential outcome is
\[
Y(a)=\beta a+\sum_{j=1}^K \pi_j Z_{j}+\epsilon_{Y}.
\]
The average
treatment effect for a one-unit increase in treatment is $\theta^c
=
\mathbb{E}\{Y(a+1)-Y(a)\}
=
\beta$.
For each instrument $Z_j$,
\[
\psi_{j,P}
=
\frac{\mathbb{E}(Y\mid Z_j=1)-\mathbb{E}(Y\mid Z_j=0)}
     {\mathbb{E}(A\mid Z_j=1)-\mathbb{E}(A\mid Z_j=0)}
=
\beta+\frac{\pi_j}{\gamma_j}.
\]
For the instruments with $\pi_j=0$,
exclusion holds, so the linear, constant-effect model implies
$\psi_{j,P}=\theta^c=\beta$. This interpretation is specific
to the simulated model. With a continuous treatment and nonlinear or
heterogeneous effects, valid-instrument Wald functionals need not all equal
one common average treatment effect. When $\pi_j\neq 0$, the exclusion restriction is violated and the $j$th IV functional differs from the true causal effect $\beta$.

We consider $K = 4$ and $J_P\in\{1,2,3,4\}$, $K=7$ and $J_P\in\{1,3,5,7\}$, and $K=10$ and $J_P\in\{1,3,6,10\}$.
The first $J_P$ IVs are valid and the remaining $K-J_P$ IVs are invalid.
We set $\rho=0.2$ and
\[
    \gamma_j=
    \begin{cases}
        -1, & j\leq J_P,\\
         1, & j>J_P,
    \end{cases}
    \qquad
    \pi_j=
    \begin{cases}
        0, & j\leq J_P,\\
        \gamma_j b_j, & j>J_P,
    \end{cases}
\]
where the $b_j$ values for the invalid IVs are distinct and evenly spaced
between 3 and 5. Therefore, the first $J_P$ IV functionals equal
$\beta$, whereas the remaining functionals equal $\beta+b_j$ and are distinct.
When $J_P=K$, there are no invalid IVs.

For each candidate instrument $Z_j$, we estimate the
functional $\psi_{j,P}$ using the sample plug-in estimator:
\[
{\psi}_{j,n}
=
\frac{\bar{Y}_{j,1}-\bar{Y}_{j,0}}
     {\bar{A}_{j,1}-\bar{A}_{j,0}},
\]
where $\bar{Y}_{j,z}$ and $\bar{A}_{j,z}$ are the sample means among
individuals with $Z_j=z$. The $\psi_{j,n}$ equals the 2SLS coefficient with a single binary $Z_j$. The estimated
influence functions for these single-instrument estimators are used to
estimate their covariance matrix for the multiple-IV tests.

For each simulation, we generate two independent samples of equal size, $n_1=n_2=n$, conditional on a common realization of the minor-allele frequencies, so that both samples represent the same underlying genetic population. We consider the null hypothesis $\beta=0$, the fixed alternative $\beta=2$, and local alternatives of the form $\beta=a/\sqrt{n_2}$, where $a\in\{0,2,4,6,8,10\}$. For each scenario and $n\in\{250,500,1000,2500,5000\}$, we conduct 1000 replications and report the empirical rejection rate of each test at level $\alpha=0.05$. The local-alternative panels display results for $n_1=n_2=5000$.

For the split adaptive test, Sample 1 is used to estimate $J_n^*$ with
equality-test level $\gamma_n=1/n_1$ and to identify the
$J_n^*$ functionals to be projected to zero for the Hessian estimator. Sample 2 is used to calculate the
test statistic and estimate its null reference distribution. Consequently, the
data used to select $J_n^*$ and the projected-zero indices are independent of
the data used for testing. For the fixed-$J=J_P$ benchmark, $J_P$ is supplied,
but the identities of the $J_P$ projected-zero functionals are estimated from
Sample 1.

For the split adaptive and fixed-$J=J_P$ tests, the selected coordinates are
set to zero only when the Hessian is evaluated using Sample 2; the test
statistic itself is calculated from the original, unprojected Sample-2
estimates. This projected-Hessian construction targets the true null
configuration and reduces the finite-sample inflation of the estimated
reference distribution caused by nonzero estimation errors in functionals that
are zero under the null. We additionally consider the 
fixed-$J=1$ test, a single-IV oracle test based on $Z_1$, and MR-SPI. For MR-SPI,
the SNP--exposure associations are estimated from Sample 1 and the SNP--outcome
associations are estimated from Sample 2. If MR-SPI returns multiple confidence
intervals, we reject the null only when none of them contains zero.

\subsection{Additional simulation results}\label{app:multiple_iv_additional_results}

Figure~\ref{fig:multiple_iv_Jstar_distribution} displays the empirical selection probabilities $P(J_n^*=j)$, with orange outlines marking the cells corresponding to the true value $j=J_P$. The selector is accurate across sample sizes when $K=4$ or $J_P=K$, and its accuracy improves rapidly with $n$ when $J_P=1$. For larger $K$ with $1<J_P<K$, however, the probability $P(J_n^*=J_P)$ approaches one more slowly.

\begin{figure}[t]
    \centering
    \includegraphics[width=0.98\linewidth]
    {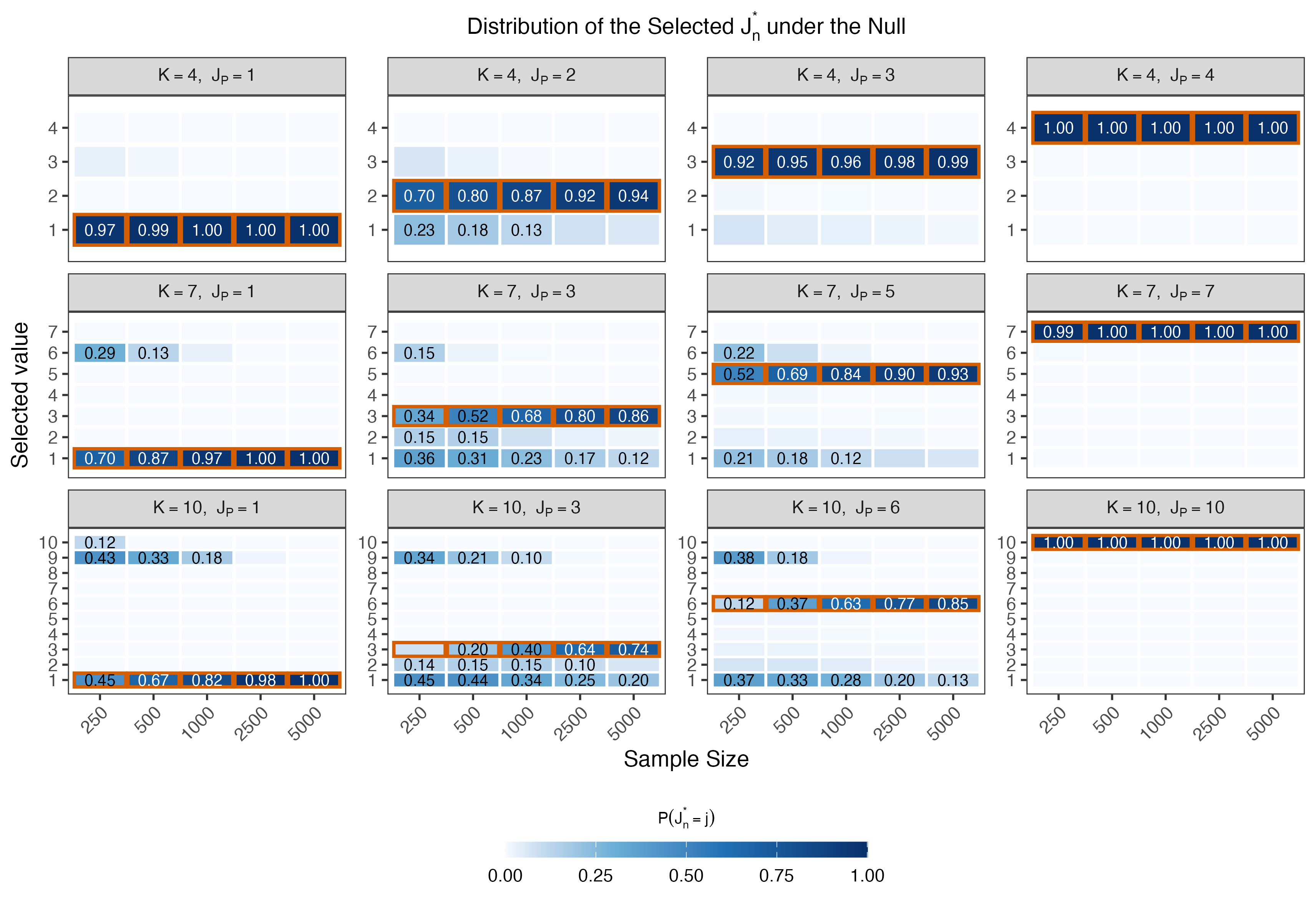}
    \caption{The distribution of $J_n^*$ as a function of sample size for each combination of $K$ and $J_P$. Each cell displays the estimate of $P(J_n^*=j)$, and the outlined cells correspond to the true value $j=J_P$. Results are based on 1000 simulations.}
    \label{fig:multiple_iv_Jstar_distribution}
\end{figure}

\section{ATT estimators for the JTPA application}\label{app:jtpa_att}

We let $A$ be a binary treatment or exposure and $Y(A = 0)$ and $Y(A = 1)$ be potential outcomes under different assignments of treatment. We let $\theta^c := E[Y(A = 1) - Y(A = 0) \mid A = 1]$ be the average treatment effect on the treated (ATT). We are interested in testing the weak causal null hypothesis $H_0 : \theta^c = 0$. Throughout, we let $\pi_P(c) := P(A = 1 \mid C = c)$ and $\bar{\pi}_P := P(A = 1)$, where $C$ is a collection of observed covariates.

Causal model $\s{M}_1$ is the backdoor model. We let $Y$ be the observed outcome. In addition to consistency and the stable unit treatment value assumption (SUTVA) \citep{rubin1980randomization}, the assumptions of $\s{M}_1$ are: (i) $Y(A = 0) \ci A \mid C$ (conditional ignorability for the control potential outcome), and (ii) $\bar{\pi}_P > 0$ and $\pi_P(C) < 1$ almost surely (one-sided positivity, which also implies $\bar{\pi}_P < 1$). Under these conditions, $\theta^c = \psi_{1,P} := E_P\left[ \mu_P(1, C) - \mu_P(0, C) \mid A = 1 \right] = E_P\left[ Y - \mu_P(0, C) \mid A = 1 \right]$, where $\mu_P(a, c) := E_P[Y \mid A = a, C = c]$. The nonparametric efficient influence function of $\psi_{1,P}$ is $\phi_{1,P}(y,a,c) := \phi_{1,P}^\circ(y,a,c) - \frac{a}{\bar{\pi}_P}\psi_{1,P}$, where
\begin{align*}
\phi_{1,P}^\circ(y,a,c) := \frac{1}{\bar{\pi}_P}\left\{ y - \mu_P(0,c) \right\}\left\{ \frac{a - \pi_P(c)}{1 - \pi_P(c)} \right\}.
\end{align*}
Note that $\frac{a - \pi_P(c)}{1 - \pi_P(c)} = a - (1 - a)\frac{\pi_P(c)}{1 - \pi_P(c)}$, so $\phi_{1,P}^\circ$ directly weights treated units by $1$ and control units by $-\frac{\pi_P(c)}{1 - \pi_P(c)}$. We let $\psi_{1,n}$ be the ATT analogue of the AIPW estimator of $\psi_{1,P}$ \citep{bang2005doubly}, constructed as the empirical average of $\phi_{1,P}^\circ$ after substituting estimators $\mu_n(0, \cdot)$, $\pi_n$, and $\bar{\pi}_n := n^{-1}\sum_{i=1}^n A_i$ for $\mu_P(0, \cdot)$, $\pi_P$, and $\bar{\pi}_P$, respectively. This estimator is asymptotically linear with influence function $\phi_{1,P}$ if $\mu_n(0, \cdot)$ and $\pi_n$ are consistent with the product of their rates of convergence faster than $n^{-1/2}$, there exists $\delta > 0$ such that $\pi_n \leq 1 - \delta$ with probability tending to one, and $\mu_n(0, \cdot)$ and $\pi_n$ fall in $P$-Donsker classes \citep{kennedy2016semiparametric}. The Donsker condition could be removed by cross-fitting the nuisance estimators. In our JTPA application, we use generalized additive models \citep{hastie1986generalized} for $\mu_n$ and $\pi_n$.

Causal model $\s{M}_2$ is the front-door model. We let $M \in \{0,1\}$ be a candidate mediator. We let $Y(A = a, M = m)$ be the potential outcome under joint assignment of $A$ and $M$, $Y(M = m)$ be the potential outcome under assignment of $M$, and $M(A = a)$ be the potential mediator under assignment of $A$. In addition to consistency and SUTVA, the assumptions of $\s{M}_2$ are: (i) $Y(A = a, M = m) = Y(M = m)$ for all $a, m \in \{0,1\}$ (no direct effect of treatment on the outcome); (ii) $Y(M = m) \ci M(A = 0) \mid A = 1, C$ for all $m \in \{0,1\}$ (conditional ignorability of the mediator--outcome relationship among the treated); (iii) $M(A = 0) \ci A \mid C$ (conditional ignorability of the treatment--mediator relationship under control); (iv) $Y(M = m) \ci M \mid A = 1, C$ for all $m \in \{0,1\}$ (conditional ignorability of the mediator--outcome relationship among the treated); and (v) $\bar{\pi}_P > 0$, $\pi_P(C) < 1$ almost surely, and for each $m \in \{0,1\}$, $\alpha_P(m \mid 0, C) > 0$ implies $\alpha_P(m \mid 1, C) > 0$ almost surely on the support of $C \mid A = 1$, where $\alpha_P(m \mid a, c) := P(M = m \mid A = a, C = c)$ (positivity). Unobserved confounding between $A$ and $Y$ is permitted. Under these conditions, $\theta^c = \psi_{2,P}$ for
\begin{align*}
\psi_{2,P} &:= E_P \left\{ E_P \left[ \mu_P(M, 1, C) \mid A = 1, C \right] - E_P \left[ \mu_P(M, 1, C) \mid A = 0, C \right] \;\middle|\; A = 1 \right\} \\
&\phantom{:}= E_P \left\{ Y - \eta_P(0, 1, C) \mid A = 1 \right\},
\end{align*}
where $\mu_P(m, a, c) := E_P(Y \mid M = m, A = a, C = c)$ and $\eta_P(a_0, a, c) := E_P[\mu_P(M, a, c) \mid A = a_0, C = c] = \sum_{m \in \{0,1\}} \alpha_P(m \mid a_0, c)\mu_P(m, a, c)$ \citep{pearl1995causal}. The nonparametric efficient influence function of $\psi_{2,P}$ is $\phi_{2,P}(y,m,a,c) := \phi_{2,P}^\circ(y,m,a,c) - \frac{a}{\bar{\pi}_P}\psi_{2,P}$, where
\begin{align*}
\phi_{2,P}^\circ(y,m,a,c) &:= -\frac{a}{\bar{\pi}_P}\frac{\alpha_P(m \mid 0, c)}{\alpha_P(m \mid 1, c)} \left\{ y - \mu_P(m, 1, c) \right\} - \frac{(1 - a)\pi_P(c)}{\bar{\pi}_P[1 - \pi_P(c)]} \left\{ \mu_P(m, 1, c) - \eta_P(0, 1, c) \right\} \\
&\qquad + \frac{a}{\bar{\pi}_P} \left\{ y - \eta_P(0, 1, c) \right\}.
\end{align*}
We let $\psi_{2,n}$ be the ATT analogue of the augmented primal IPW estimator of $\psi_{2,P}$ \citep{fulcher2020robust, bhattacharya2022semiparametric}, constructed as the empirical average of $\phi_{2,P}^\circ$ after substituting $\bar{\pi}_n := n^{-1}\sum_{i=1}^n A_i$, $\pi_n$, $\mu_n$, $\alpha_n$, and the induced estimator $\eta_n(0, 1, c) := \sum_{m \in \{0,1\}} \alpha_n(m \mid 0, c)\mu_n(m, 1, c)$ for their population counterparts. This estimator is asymptotically linear with influence function $\phi_{2,P}$ if $\pi_n$, $\mu_n(\cdot, 1, \cdot)$, and $\alpha_n$ are consistent and have rates of convergence faster than $n^{-1/4}$, there exists $\delta > 0$ such that $\pi_n \leq 1 - \delta$ and $\alpha_n(m \mid 1, \cdot) \geq \delta$ whenever $\alpha_n(m \mid 0, \cdot) > 0$ (for $m \in \{0,1\}$) with probability tending to one, and the nuisance estimators fall in $P$-Donsker classes (or are cross-fitted). We again use generalized additive models for $\pi_n$, $\mu_n$, and $\alpha_n$.

When one-sided mediator access holds and is known---that is, $\alpha_P(1 \mid 0, C) = 0$ almost surely so that $M = 0$ whenever $A = 0$---we have $\alpha_P(0 \mid 0, c) = 1$ and $\eta_P(0, 1, c) = \mu_P(0, 1, c)$. Identification then requires $\alpha_P(0 \mid 1, C) > 0$ almost surely on the support of $C \mid A = 1$ (and neither $\pi_P(C) < 1$ nor modeling of $\pi_P$ is needed). Under this restriction, the second term in $\phi_{2,P}^\circ$ vanishes identically, and the efficient influence function simplifies to $\phi_{2,P}(y,m,a,c) = \phi_{2,P}^\circ(y,m,a,c) - \frac{a}{\bar{\pi}_P}\psi_{2,P}$ with
\begin{align*}
\phi_{2,P}^\circ(y,m,a,c) := \frac{a}{\bar{\pi}_P}\left\{ y - \mu_P(0, 1, c) \right\}\left\{ 1 - \frac{\mathbf{1}\{m = 0\}}{\alpha_P(0 \mid 1, c)} \right\} = \frac{a}{\bar{\pi}_P}\left\{ y - \mu_P(0, 1, c) \right\}\left\{ \frac{m - \alpha_P(1 \mid 1, c)}{1 - \alpha_P(1 \mid 1, c)} \right\}.
\end{align*}
The resulting estimator $\psi_{2,n}$ is asymptotically linear with influence function $\phi_{2,P}$ if $\mu_n(0, 1, \cdot)$ and $\alpha_n(0 \mid 1, \cdot)$ are consistent with the product of their rates of convergence faster than $n^{-1/2}$, $\alpha_n(0 \mid 1, \cdot) \geq \delta$ with probability tending to one for some $\delta > 0$, and the nuisance estimators fall in $P$-Donsker classes (or are cross-fitted).

\newpage

\end{appendixformat}
\bibliography{references}
\end{document}